# A Spin-Transduced Photonic Interface for Atomic Motion

Piotr T. Grochowski,[1,2,*] Natalia Bruno,[3,4,†] Stephan Welte,[5,‡] Radim Filip,[1,§] and Emanuele Distante[6,3,¶]

[1] *Department of Optics, Palacký University, 17. listopadu 1192/12, 771 46 Olomouc, Czech Republic*
[2] *Center for Quantum-Enabled Computing, Center for Theoretical Physics, Polish Academy of Sciences, Aleja Lotników 32/46, 02-668 Warsaw, Poland*
[3] *LENS - European Laboratory for Non-Linear Spectroscopy, Sesto Fiorentino (FI), Italy*
[4] *CNR - Istituto Nazionale di Ottica (CNR-INO), Firenze, Italy*
[5] *5. Physikalisches Institut and Center for Integrated Quantum Science and Technology, Universität Stuttgart, Pfaffenwaldring 57, 70569 Stuttgart, Germany*
[6] *Dipartimento di Fisica e Astronomia, Università degli Studi di Firenze, Via Sansone 1, 50019 Sesto Fiorentino (Firenze), Italy*

The quantized motion of a trapped atom can be utilized for quantum technologies, but connecting atomic oscillators with light can disturb their quantum states. We propose an interface in which an internal atomic qubit mediates between a traveling photon and motion. Cavity reflection couples the photon polarization to the internal atomic state, while encoding information in a motional mode transverse to the cavity axis reduces the interaction's detrimental sensitivity to that motion. Subsequent detection of the reflected photon heralds optical survival, with spontaneous emission into uncollected modes and unwanted cavity losses reducing the success probability. Next, a separately driven sideband pulse transfers the internal qubit into motion without requiring the cavity to resolve motional sidebands. Measuring the photon before this pulse stores its qubit, while retaining it creates photon–motion entanglement. Two such nodes can distribute motional Bell states through a two-photon measurement or sequential reflection of one photon. We describe a ytterbium-based implementation using a clock transition, sideband control, and a telecom-band cavity transition.

*Introduction*—Quantum networks rely on coherent interfaces between localized registers and flying photons [1–5]. These interfaces are well established for internal atomic states, but atomic motion has remained largely local. Nonetheless, its high-dimensional Hilbert space supports qudits, non-Gaussian states, and bosonic error-correcting encodings [6–8], while its force sensitivity enables quantum-enhanced sensing [9, 10]. Motional control, long established in trapped ions [6, 7], now extends to neutral-atom tweezers, with near-ground-state preparation [11, 12], long coherence [12], and control of non-classical motional states [13–17]. Proposals for quantum processing and bosonic-state engineering build on these capabilities [18–24]. Moreover, experiments with trapped ions [25] and neutral atoms [12, 26] generated motional entanglement within a single apparatus. Motional entanglement has also been demonstrated in microoscillators [27–29] and proposed for remote levitated particles [30]. Extending these capabilities to independent atomic network nodes, however, requires a practical interface between motion and flying photons.

Earlier proposals use optical sidebands to couple atomic motion to light [31–35]. In these schemes, an atom or ion is trapped inside an optical cavity, and its motion couples to the cavity field through coherent momentum exchange with the light. For coherent exchange of quanta, however, the motional sidebands must be resolved, which requires both the cavity linewidth and the motion–cavity coupling rate to be well below the trap frequency [32]. Achieving such a narrow linewidth in a compact cavity calls for highly reflective mirrors. At the same time, photons must leave mainly through the output mirror, so internal cavity losses must be much smaller than the output mirror's already low transmission, a technically demanding combination. This sideband-resolution constraint is avoided if the photon does not interact directly with motion. Internal-state mapping, proposed for ionic teleportation [36], achieves this by separating local motional control from the optical link. That optical step must still avoid disturbing the register through scattering or position-dependent coupling [37–40]. We therefore seek a heralded photon–spin interaction that approximately preserves motion, followed by a separately controlled transfer into it.

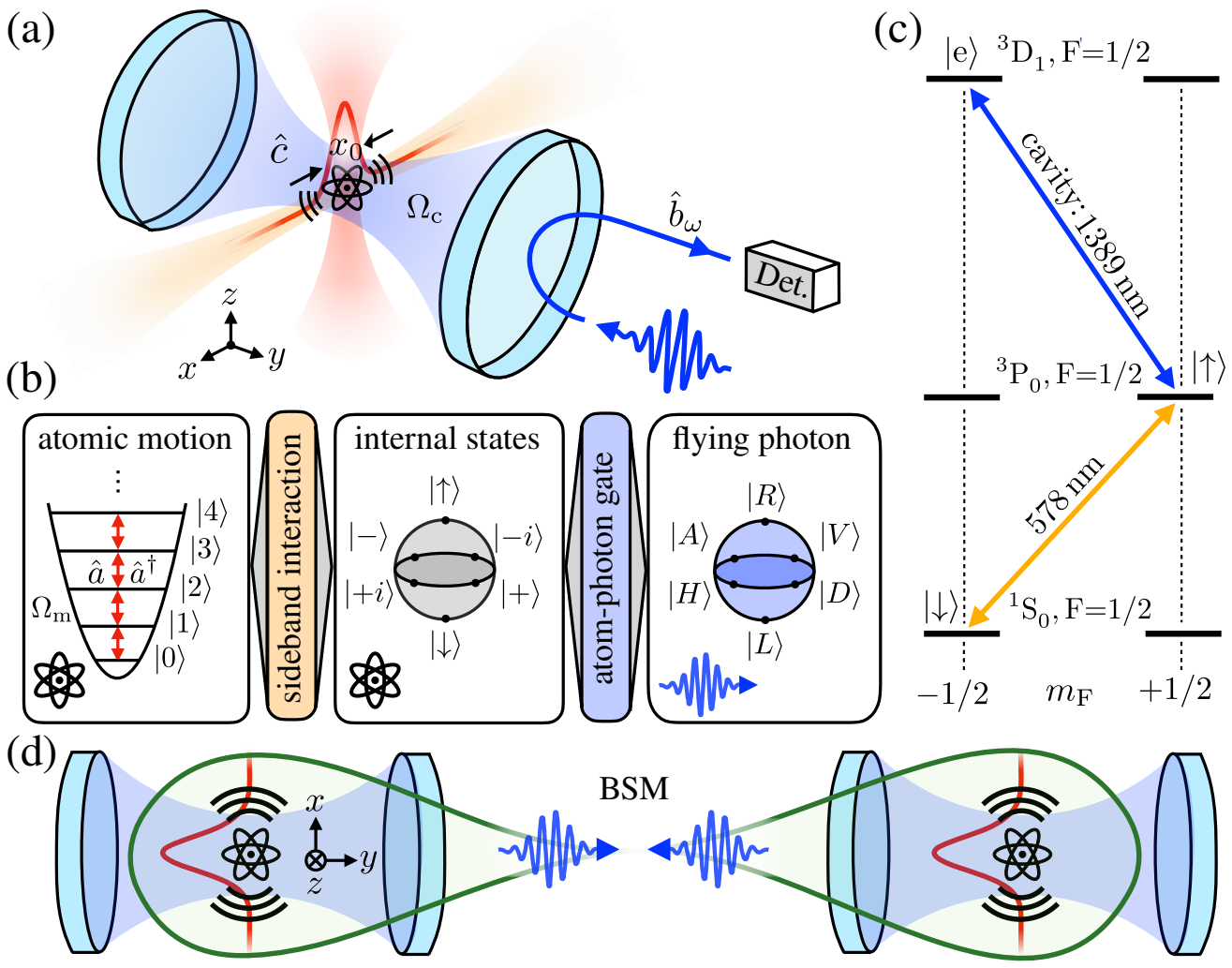

Fig. 1. *Hybrid quantum node.* (a) An atom trapped in a tweezer along the $z$ direction at a cavity antinode has a transverse motional register along the $x$ direction. The cavity axis is $y$, $c$ is the cavity mode, $b_\omega$ the traveling field, $x_0$ the motional extent, and $\Omega_c$ the clock-drive Rabi frequency. $\kappa_{\mathrm{ex}}$ is the cavity field-amplitude decay rate through the open mirror. (b) The spin connects motion and polarization. Orange and blue links denote sideband control and the optical gate, matching the transitions in (c). $a$ acts on motion, and $\Omega_m$ is the sideband Rabi frequency. (c) The 578-nm clock transition connects $|\downarrow\rangle = {}^1S_0, m_F = -1/2$ and $|\uparrow\rangle = {}^3P_0, m_F = +1/2$. The 1389-nm cavity addresses ${}^3P_0 \leftrightarrow {}^3D_1(F' = 1/2)$. (d) Remote motional entanglement through a central Bell-state measurement (BSM), with blue arrows showing photon propagation.

Here we propose the hybrid node shown in Fig. 1(a,b), where the internal spin of a single atom mediates the transfer of quantum information between a traveling photon and the atom's motion. In our scheme, state-dependent cavity reflection couples photon polarization to the spin [41–44]. A local sideband pulse then transfers the spin state, and with it the entanglement, to motion [12, 45], so only this drive, not the cavity, must resolve the motional sidebands. Measuring the photon and applying a spin rotation conditional on the measurement outcome instead stores the photonic state in motion. The detection of the reflected photon heralds the operation, so that photon loss lowers the success rate while leaving the fidelity largely unaffected. Unequal reflection amplitudes, however, can still distort the heralded state [42, 43]. The motional qubit is encoded in a mode transverse to the cavity axis, suppressing position-dependent coupling and approximately preserving its state when the photon survives [46]. We show how sideband control generates photon–spin–motion entanglement [47–49], and how two nodes can distribute motional Bell pairs through sequential reflection [50–52] or a joint two-photon measurement. We analyze an implementation with $^{171}\mathrm{Yb}$ combining clock-transition control with a 1389-nm cavity interface for low-loss fiber transmission [53–57].

*The hybrid node*—The optical and motional operations use different transitions of the same atom. A single $^{171}\mathrm{Yb}$ atom held in an optical tweezer at the antinode of an effectively single-sided cavity provides the internal states $|\downarrow\rangle = {}^1S_0$ and $|\uparrow\rangle = {}^3P_0$ [Fig. 1(c)], where the 578-nm clock transition between them drives the local sidebands. The transverse harmonic register has annihilation operator $a$, frequency $\omega_x$, and logical Fock states $|0\rangle, |1\rangle$.

Photon states $|\mathrm{R}\rangle, |\mathrm{L}\rangle$ are orthogonal circular polarizations relative to the cavity-axis quantization direction. Only $|\mathrm{L}\uparrow\rangle$ couples resonantly, with strength $g$, while the other three spin–polarization combinations see an empty cavity to leading order. With both cavity polarization modes and the photon carrier tuned to the selected atomic transition, the reflection amplitudes in the narrowband limit are [42, 43, 58]

$$r_0 \approx 1 - 2\chi, \qquad r_1 \approx 1 - \frac{2\chi}{1 + 2C}, \tag{1}$$

where $r_0, r_1$ are the empty and coupled responses, $\chi = \kappa_{\mathrm{ex}}/\kappa$ is the escape efficiency, and $C = g^2/(2\kappa\gamma)$ is the cooperativity, with atomic optical-coherence decay rate $\gamma$. The field-amplitude decay rate is $\kappa = \kappa_{\mathrm{ex}} + \kappa_{\mathrm{i}}$, with $\kappa_{\mathrm{ex}}$ through the open mirror and $\kappa_{\mathrm{i}}$ through all unwanted ports and losses. For $\chi \to 1$ and $C \gg 1$, $(r_0, r_1) \to (-1, +1)$, implementing a photon–spin controlled phase. The figures also include the off-resonant excited hyperfine manifold, with amplitudes in App. A and selection rules derived in the Supplemental Material (SM) [49].

The choice of motional axis determines how strongly reflection perturbs the register. The coupling varies as $g\cos(k_y y)e^{-(x^2+z^2)/w_c^2}$, with $g$ its value at the trap center, $y$ along the cavity, $x, z$ transverse, $k_y$ the cavity wavenumber, and $w_c$ the mode waist. Both variations begin quadratically at the center, but their characteristic lengths are $1/k_y$ along the cavity and the much larger waist $w_c$ transverse to it. The corresponding small parameters are the cavity-axis Lamb–Dicke parameter $\eta_y = k_y y_{\mathrm{zpf}}$ and the ratio $x_{\mathrm{zpf}}/w_c$ of the transverse zero-point extent to the cavity-mode waist. Here $x_{\mathrm{zpf}} = \sqrt{\hbar/(2m\omega_x)}$ is the zero-point extent for atomic mass $m$, with $y_{\mathrm{zpf}}$ defined analogously at axial frequency $\omega_y$. In the geometry of Fig. 1(a), $x_{\mathrm{zpf}}/w_c \ll \eta_y$, so the reflection amplitudes are much less sensitive to transverse than to axial motion. The transverse register can therefore remain nearly unchanged even when the photon becomes correlated with the axial mode [46], which we call a spectator because it does not encode the qubit. During this optical step, we assume a pulse short compared with trap motion and spectrally narrow enough to use the carrier reflection amplitudes (1). We describe this reflection channel and its bandwidth conditions in App. A, and test register preservation and finite optical pulses in the SM [46, 49].

After photon reflection, a laser driving the clock transition [Fig. 1(a)] can transfer the spin state to motion. In the ideal red-sideband limit, it couples $|\uparrow\rangle|0\rangle$ to $|\downarrow\rangle|1\rangle$ while leaving $|\downarrow\rangle|0\rangle$ unchanged. For motion initially in its ground state, a $\pi$ pulse implements $(\alpha|\downarrow\rangle + \beta|\uparrow\rangle)|0\rangle \longmapsto |\downarrow\rangle(\alpha|0\rangle + \beta|1\rangle)$, where $\alpha, \beta$ are complex amplitudes with $|\alpha|^2 + |\beta|^2 = 1$, and a known relative phase has been corrected [12, 45]. The spin returns to a fixed state and can be used again. Because this exchange is driven locally after reflection, the drive must resolve the sideband but the cavity need not. We evaluate deviations from this ideal transfer using the full Hamiltonian in App. B.

*Local operations*—Combining reflection with photon measurement and sideband control stores an unknown photonic qubit in motion [Fig. 2(a)]. The spin starts in $|+\rangle_s = (|\downarrow\rangle + |\uparrow\rangle)/\sqrt{2}$, and the photon in $|\psi\rangle_p = \alpha|\mathrm{R}\rangle + \beta|\mathrm{L}\rangle$. We measure the reflected photon in the basis $(|\mathrm{R}\rangle \pm |\mathrm{L}\rangle)/\sqrt{2}$ and accept either outcome. The corresponding spin rotation ideally recovers $\alpha|\downarrow\rangle + \beta|\uparrow\rangle$ [44], which the sideband pulse writes as $|\psi\rangle_m = \alpha|0\rangle + \beta|1\rangle$. A separately calibrated inverse pulse can return the qubit to the spin. Reflection and sideband control also support the other protocols in Fig. 2: photon–motion entanglement (b), a photon–spin–motion state (c), and remote motional entanglement through a central Bell-state measurement (BSM) in (d) or sequential reflection in (e). We describe the tripartite protocol in the SM [49].

*Single-node performance*—For an unknown photonic qubit $|\psi\rangle_p$, we combine position-dependent reflection with the full pulse evolution to obtain the unnormalized motional output $\widetilde{\rho}_m(\psi)$, summed over both corrected photon outcomes with the spin and axial spectator traced out. Fig. 3 plots $1 - \overline{\mathcal{F}}_{\mathrm{W}}$, where the average fidelity conditioned on photon survival is

$$\overline{\mathcal{F}}_{\mathrm{W}} = \frac{\int \mathrm{d}\psi\, \langle\psi|_m\, \widetilde{\rho}_m(\psi)\, |\psi\rangle_m}{\int \mathrm{d}\psi\, \operatorname{Tr} \widetilde{\rho}_m(\psi)}. \tag{2}$$

Here $\mathrm{d}\psi$ averages uniformly over the Bloch sphere

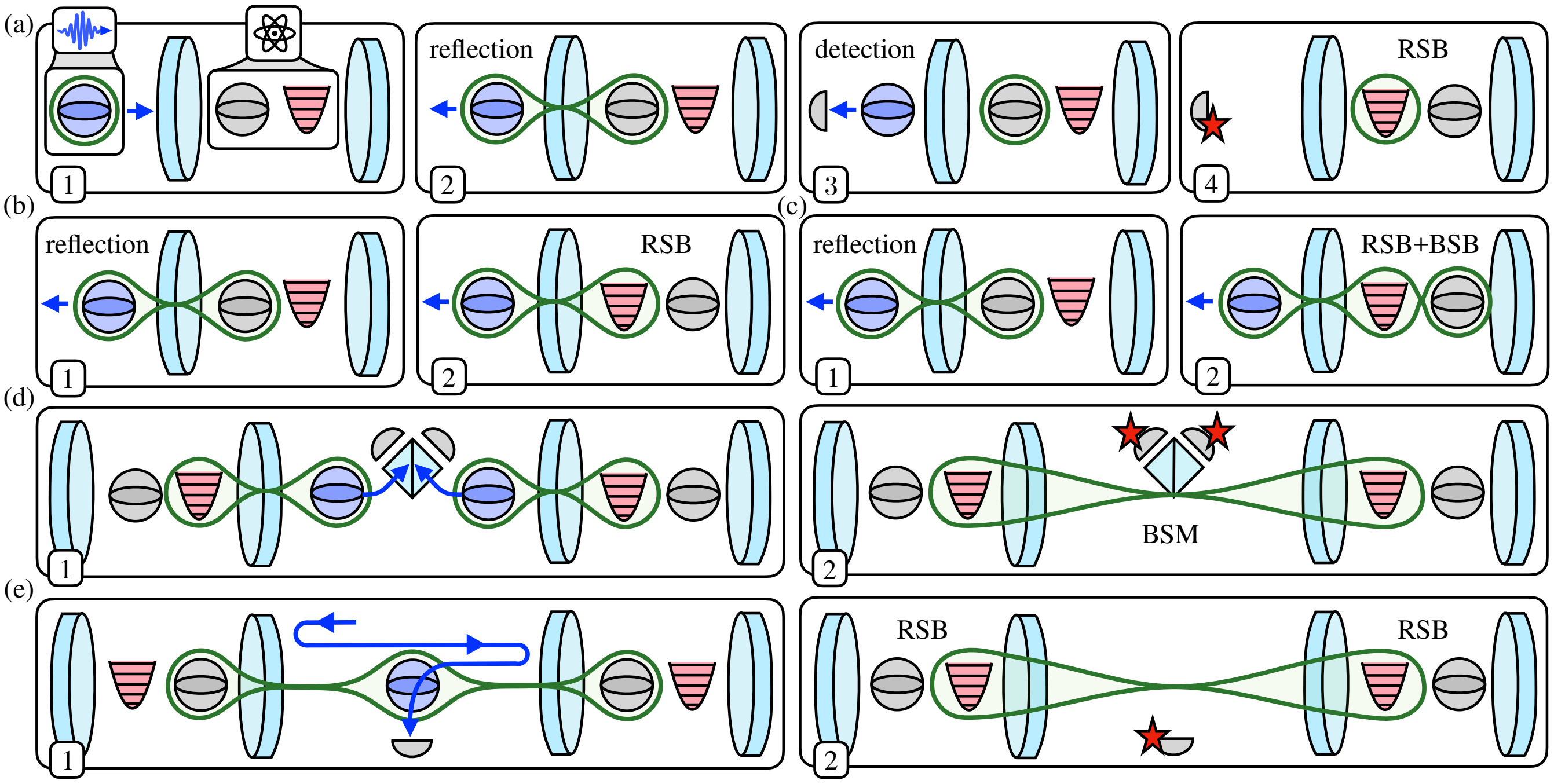

Fig. 2. *Protocols from reflection and local control.* Blue and gray Bloch spheres denote photon and spin qubits, and red parabolas denote motion. Green outlines mark the information-bearing degrees of freedom, with connections denoting entanglement. Gray D-shaped symbols represent photon detectors and a red star denotes successful photon detection. (a) Photon measurement and spin correction, followed by a red-sideband (RSB) transfer, store a photonic qubit in motion. (b) Retaining the photon creates photon–motion entanglement. (c) Red and blue sideband (BSB) drives create a photon–spin–motion state. (d) A central BSM connects two photon–motion pairs. (e) One photon reflected sequentially from two nodes heralds spin entanglement, subsequently transferred to motion.

(App. A) [59, 60]. The denominator $p_r$ is the mean photon-survival probability before collection and detection. Input states that yield reflected photons more often contribute more to the fidelity average. We use one phase correction for all inputs and count population outside $|0\rangle, |1\rangle$ as leakage.

The low-infidelity region in Fig. 3(a) comes from balancing reflection amplitudes. In Eq. (1), $\chi = (2C+1)/(2C+2)$ gives $r_1 = -r_0$ and ideal conditional photon-to-spin transfer even at finite $C$, and survival is $p_r = C^2/(C+1)^2$. Increasing $C$ at fixed $\chi$ beyond balance $r_1 = -r_0$ can improve survival while worsening fidelity. The axes compare cavity designs, since changing the output coupling at fixed $g$ and intrinsic loss raises $\chi$ but lowers $C$. The plotted writing infidelity remains nonzero because axial motion samples different couplings and the sideband transfer is imperfect. The encoded mode starts in a thermal state of mean occupation $\bar{n}_x$. Excited Fock states have total weight $\bar{n}_x/(1+\bar{n}_x)$ and different sideband couplings, reducing the fidelity of the ground-state-calibrated pulse. In Fig. 3(b), $\chi$ is fixed. Reducing $\bar{n}_x$ improves the transfer fidelity but leaves $p_r$ unchanged at a given $C$, because we neglect the effect of transverse motion on reflection. This gives the horizontal probability contours.

The sideband pulse can introduce errors even when the motion starts in $|0\rangle$. A stronger laser drive shortens the pulse but can flip the spin without changing the motion or excite other sidebands. A weaker drive gives noise more time to act. We balance these errors to choose the drive strength, then adjust the laser frequency and pulse duration to maximize transfer fidelity from $|0\rangle$. We calculate the fidelity from the full pulse evolution and model noise as events at an assumed rate $\Gamma_{\mathrm{err}}$ that replace the motional output with an equal mixture of $|0\rangle$ and $|1\rangle$ (App. B). The SM derives the pulse settings and shows how they depend on trap frequency and noise [49].

At the marked design point $(C, \chi) = (2.0, 0.85)$, the scalar amplitudes $(-0.70, 0.66)$ are close to balance, and we obtain $\overline{\mathcal{F}}_{\mathrm{W}} = 0.9894$ at $p_r = 0.4759$. These cavity parameters are comparable to those of reflection-gate and cavity–tweezer experiments [43, 61], while Yb cavity developments motivate the telecom implementation [55, 57]. Our calculation includes thermal axial motion and weak off-resonant Yb coupling, while neglecting the much weaker transverse variation. Writing into spin alone gives infidelity $4.5 \times 10^{-4}$, so cooling and local control include most of the motional error.

*Remote motional entanglement*—If the photon is left unmeasured after reflection, the sideband pulse converts photon–spin into photon–motion entanglement [Fig. 2(b)]. With the photon and spin initially in equal superpositions, position-independent reflection and ideal sideband transfer give the unnormalized state

$$|\tilde{\psi}_{\mathrm{pm}}\rangle = \frac{1}{2}\big[r_0\,|\mathrm{R}\rangle\,(|0\rangle + |1\rangle) + |\mathrm{L}\rangle\,(r_0\,|0\rangle + r_1\,|1\rangle)\big], \quad (3)$$

with the spin in $|{\downarrow}\rangle$. For $(r_0, r_1) = (-1, +1)$, its normalized state is $|B_{\mathrm{pm}}\rangle = (|\mathrm{R}\rangle\,|+\rangle_m + |\mathrm{L}\rangle\,|-\rangle_m)/\sqrt{2}$, up to a global

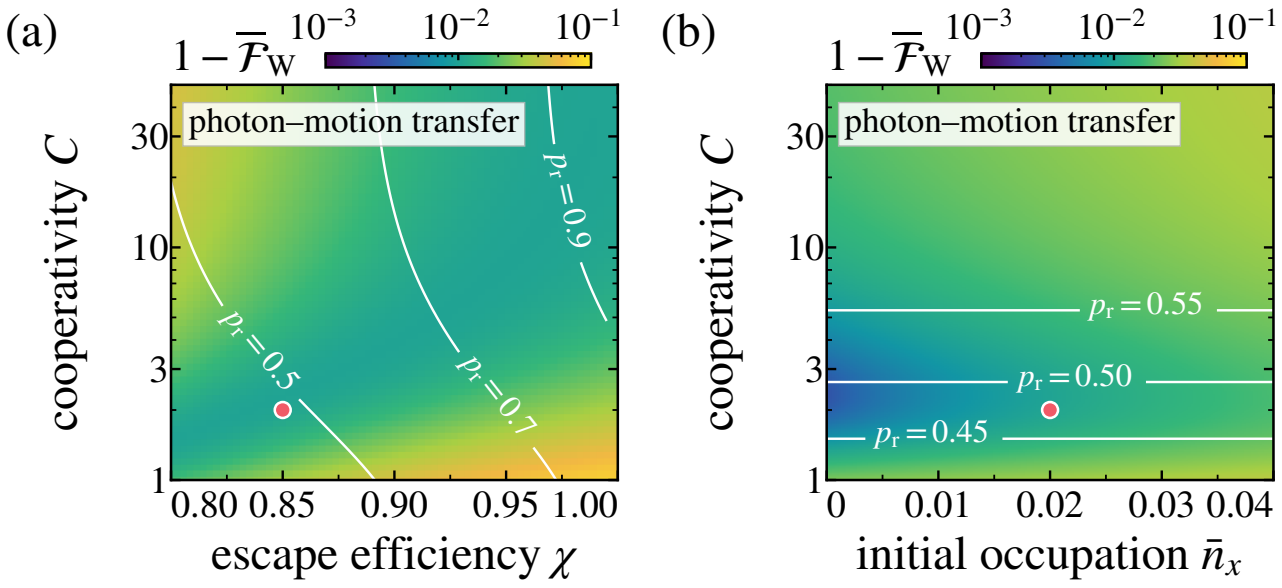

Fig. 3. *Photon-to-motion writing.* Average conditional infidelity $1-\overline{\mathcal{F}}_{\mathrm{W}}$ for storing an unknown photonic qubit. (a) Cooperativity $C$ and escape efficiency $\chi$, with encoded occupation $\bar{n}_x = 0.02$. White curves give survival $p_r = 0.5, 0.7, 0.9$. (b) Cooperativity and occupation $\bar{n}_x$ at $\chi = 0.85$, with $p_r = 0.45, 0.50, 0.55$. The red dots mark $(C, \chi, \bar{n}_x) = (2.0, 0.85, 0.02)$. Parameters are $(\omega_x, \omega_y)/2\pi = (100, 143)$ kHz, $\eta_{\mathrm{dr}} = 0.187$, $\eta_y = 0.065$, $\bar{n}_y = 0.10$ and $\Gamma_{\mathrm{err}} = 10\ \mathrm{s}^{-1}$. The pulse is the same for both maps, with settings in App. B. Both photon outcomes and their spin corrections are included.

phase, with $|\pm\rangle_m = (|0\rangle \pm |1\rangle)/\sqrt{2}$. The photon remains part of the pair until a later measurement, which also confirms optical survival. We calculate the nonideal pair by combining reflection with finite-pulse evolution in App. B.

Two such pairs can connect distant oscillators via an optical fiber. To this end, a first method uses a central Bell-state measurement (BSM) [Fig. 2(d)], which can project the photons onto either of the states $|\Psi^{\pm}\rangle_p = (|\mathrm{R}_A\mathrm{L}_B\rangle \pm |\mathrm{L}_A\mathrm{R}_B\rangle)/\sqrt{2}$, where $A, B$ label the nodes. For ideal local pairs, each outcome heralds a motional Bell state. We focus on $|\Psi^-\rangle_p$, for which the motional target is $|\Psi^-\rangle_m = (|0_A 1_B\rangle - |1_A 0_B\rangle)/\sqrt{2}$. The minus sign combines the two polarization alternatives antisymmetrically, canceling common local errors under the conditions below.

To see this cancellation, let us consider two identical pure photon–motion pairs before the BSM, one at each node in Fig. 2(d). After ideal sideband transfer, the spin at each node factors out in $|\downarrow\rangle$, leaving each pair in the unnormalized state $\sum_{q,n} M_{nq} |q\rangle_p |n\rangle_m$, with $q = \mathrm{R}, \mathrm{L}$ and $n = 0, 1$. We define $M$ so that $M |q\rangle_p = \sum_n M_{nq} |n\rangle_m$ is the motional component paired with photon polarization $q$. Projecting the two photons onto $|\Psi^-\rangle_p$ gives the unnormalized motional state

$$(M \otimes M) \left|\Psi^-\right\rangle_p = \det(M) \left|\Psi^-\right\rangle_m . \tag{4}$$

Thus, for nonzero $\det M$, this outcome prepares the ideal motional singlet with intrinsic herald probability $|\det M|^2$. The reflection amplitudes depend on the axial position at each node. Averaging over the two independent axial positions therefore includes contributions with different coefficient matrices at the two nodes, for which the cancellation need not hold. For ideal transfer and a model retaining only the resonant optical transition, the axial infidelity scales as $\eta_y^4/C^2$ for small $\eta_y$ and large $C$, as derived in App. D. Leakage and imperfect photon indistinguishability also reduce the fidelity, while the symmetric $\Psi^+$ outcome remains sensitive to amplitude imbalance.

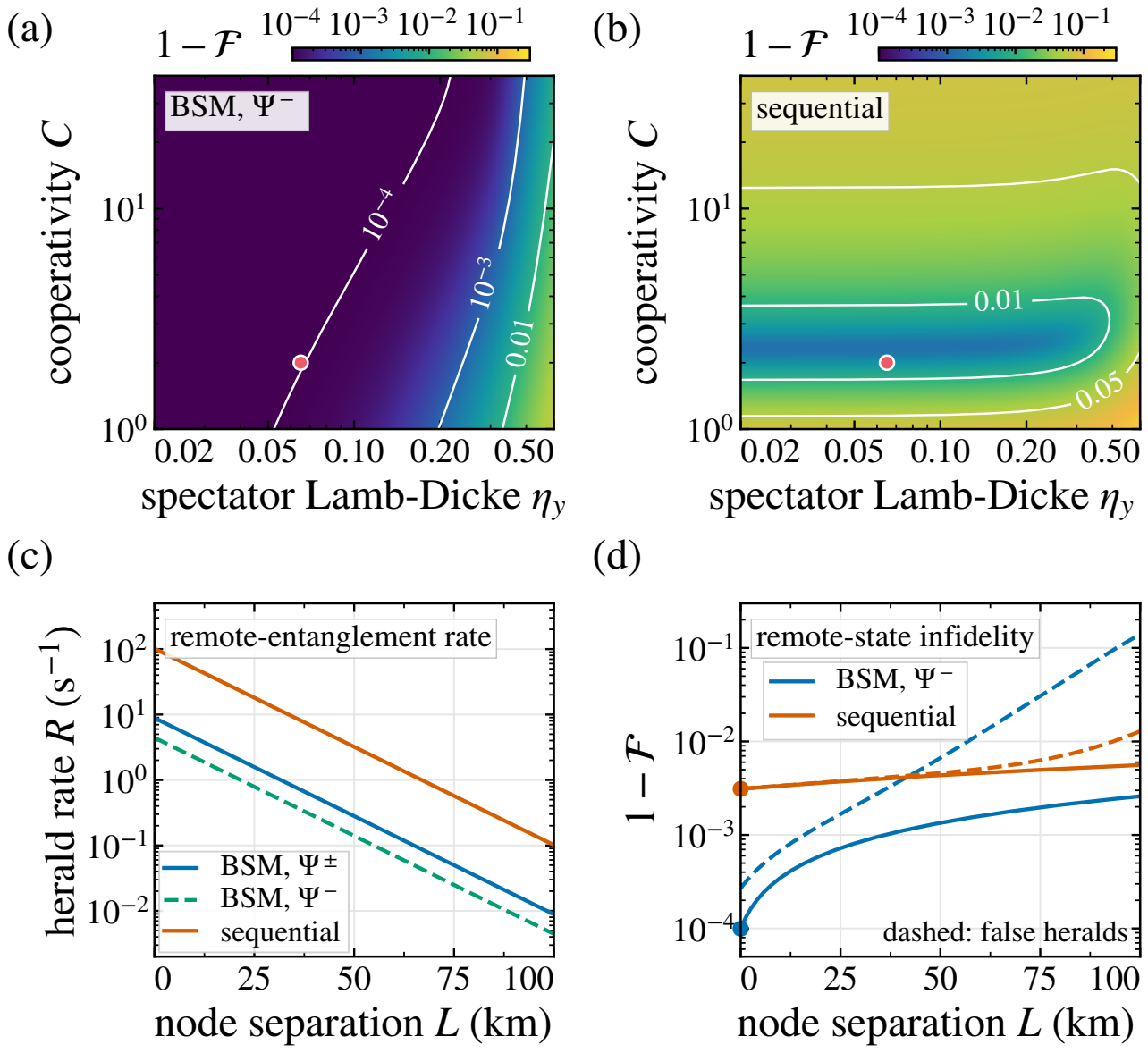

Fig. 4. *Remote motional Bell states.* (a,b) Conditional Bell infidelity for the antisymmetric BSM and sequential schemes. White curves mark constant infidelity. All panels use $\chi = 0.85$, $\bar{n}_y = 0.10$, ground-state motion of the encoded modes, no pulse randomization, unit two-photon visibility and a 289.4 $\mu$s pulse. Dots mark $(C, \eta_y) = (2.0, 0.065)$, used in (c,d). (c) Genuine-signal rates for both BSM outcomes, only $\Psi^-$, and sequential reflection. The both-outcomes rate includes the unprotected $\Psi^+$ state. (d) Solid curves include storage dephasing with assumed two-node Bell-coherence lifetime $T_{2,m} = 0.10$ s. Dashed curves add assumed false-herald probability $10^{-6}$ per attempt for each protocol. App. C defines the link efficiencies and noise.

A second method [Fig. 2(e)] uses a single photon reflected sequentially from both nodes [50–52] and then measured in the basis $(|\mathrm{R}\rangle \pm |\mathrm{L}\rangle)/\sqrt{2}$. For either outcome, a spin correction followed by two sideband pulses targets $|\Phi^+\rangle_m = (|0_A 0_B\rangle + |1_A 1_B\rangle)/\sqrt{2}$. A further rotation of either spin before transfer can select another Bell target. An imbalance in reflection amplitudes generally gives the two Bell components unequal weights, unlike in the $\Psi^-$ projection.

Fig. 4(a,b) compares the schemes with both transverse modes initially in their ground states and no stochastic pulse noise, while retaining thermal axial motion, off-resonant Yb coupling, and coherent errors from the finite pulses. The panels show $1 - F$, where $F = \langle B| \rho_m |B\rangle$ and the target $|B\rangle$ is $|\Psi^-\rangle_m$ in (a) and $|\Phi^+\rangle_m$ in (b). We correct the relative Bell phase of $\rho_m$ and normalize over all output levels, including those outside the logical subspace. Cancellation accounts for the broad low-infidelity region in (a), where sideband transfer limits fidelity near the marked point. Increasing $\eta_y$ by varying only axial confinement makes the atoms sample more of the standing-wave coupling $g\cos(k_y y)$, increasing the typical mismatch in reflection amplitudes and weakening cancellation. The sequential valley lies near amplitude

balance, $C = (2\chi - 1)/[2(1 - \chi)] = 7/3$ at $\chi = 0.85$. At the benchmark, adding the imperfections of Fig. 3 gives fidelities 0.980 and 0.978, respectively, before link errors [49].

The $\Psi^-$ heralding rate is lower than for sequential reflection [Fig. 4(c)]. Both schemes involve two reflections and the same total fiber transmission, so their signal rates have the same distance dependence. The BSM, however, requires two detections of indistinguishable photons, often selected by temporal filtering [62, 63], whereas sequential reflection requires only one. Accepting $\Psi^+$ raises the rate, but those events remain sensitive to amplitude imbalance. At $100$ km with a $1$ kHz attempt rate, sequential reflection gives $0.10\ \text{s}^{-1}$ and $\Psi^-$ alone gives $0.0044\ \text{s}^{-1}$ (App. C).

Fiber loss alone lowers the heralding rate, not the conditional fidelity. For the solid curves in Fig. 4(d), we dephase the states in (a,b) over the herald delay. The dashed curves also include a fixed false-herald probability per attempt. As transmission falls, false detections account for a larger fraction of heralds, especially for the lower-rate BSM. The crossover therefore depends on the assumed background and coherence lifetime, not an intrinsic distance limit. App. C specifies the link model, and the SM includes imperfect cooling and pulse noise [49].

*Conclusion and outlook*—We have proposed a spin-mediated interface that can write photonic qubits into motion for storage and further processing, and connect independent atomic oscillators through light. In this scheme, transverse encoding reduces position-dependent reflection, while local sideband control removes the need for a sideband-resolved cavity. Near amplitude balance, moderate cooperativity permits high conditional writing fidelity, with cooling and local control setting the main error at the chosen point. Looking ahead, individually addressed atoms sharing a cavity [61, 64–66] could distribute several motional Bell pairs between the same nodes, provided stored pairs are protected during attempts, failures, and resets. Extending local control [12, 17, 45] beyond writing into vacuum could also enable local and remote motional gates, while transfer at only one endpoint gives hybrid spin–motion entanglement. Beyond two Fock states, bosonic encodings [7, 8, 17, 19–21, 67] could enlarge each node's register, while its force sensitivity motivates distributed sensing [68–72].

*Acknowledgments*—P.T.G. was supported by project CZ.02.01.01/00/22_010/0013054 (C-MONS) within Programme JAC MSCA Fellowships at Palacký University Olomouc IV. S.W. acknowledges support from the Center for Integrated Quantum Science and Technology (IQST), the German Research Foundation through Emmy Noether Grant No. WE 7554/1-1, and the Carl-Zeiss-Stiftung Center for Quantum Photonics (QPhoton). E.D. acknowledges support from the Rita Levi Montalcini program Grant No. PGR21Q3ERW. N.B. acknowledges ASI and CNR under the Joint Project “Laboratori congiunti ASI-CNR nel settore delle Quantum Technologies (QASINO)” (Accordo Attuativo n. 2023-47-HH.0). R.F. acknowledges the EU Horizon Programme under Grant Agreement No. 101257526 (SUPERSPIN), project LUC25006 from the MEYS of the Czech Republic and the project CZ.02.01.01/00/22_008/0004649 (QUEENTEC) of the EU and the Czech Ministry of Education, Youth and Sport. The Center for Quantum-Enabled Computing project is carried out within the International Research Agendas programme of the Foundation for Polish Science co-financed by the European Union under the European Funds for Smart Economy 2021-2027 (FENG). The authors made limited use of OpenAI ChatGPT models (5.6 Sol, 6.2 Sol, 6.3 Astra) to assist with manuscript revision and selected analytical, numerical-code, and figure-preparation checks. Its use was directed by the authors, and all outputs were independently verified. The numerical data and code are available on Zenodo [73].

---

[*] piotr@cft.edu.pl
[†] bruno@lens.unifi.it
[‡] stephan.welte@pi5.uni-stuttgart.de
[§] filip@optics.upol.cz
[¶] emanuele.distante@unifi.it

# End Matter

*Appendix A: Reflection and photon writing*—For Fig. 3, we first find the reflected photon–spin state [42]. Photon measurement and spin correction give the spin output, which the pulse in App. B transfers to motion. From $|\uparrow\rangle$ ($m_F = +1/2$), L drives the resonant ${}^3D_1(F' = 1/2)$ transition to $m_{F'} = -1/2$, while R requires the absent $m_{F'} = +3/2$ state. Both couple to $F' = 3/2$, with strengths $g/\sqrt{2}$ and $\sqrt{3/2}\,g$, respectively. With $f_y = \cos^2(\eta_y Y)$, $Y = y/y_{\mathrm{zpf}}$, and $d_{\mathrm{hf}} = (1 - i\delta_{\mathrm{hf}}/\gamma)^{-1}$, the carrier amplitudes in Figs. 3 and 4 are

$$
\begin{aligned}
r_{\mathrm{R}\downarrow} = r_{\mathrm{L}\downarrow} &= r_0, \\
r_{\mathrm{R}\uparrow}(Y) &= 1 - \frac{2\chi}{1 + 3C f_y d_{\mathrm{hf}}}, \\
r_{\mathrm{L}\uparrow}(Y) &= 1 - \frac{2\chi}{1 + 2C f_y + C f_y d_{\mathrm{hf}}},
\end{aligned}
\tag{A1}
$$

Here $\delta_{\mathrm{hf}} = \omega_{F'=1/2} - \omega_{F'=3/2} > 0$, with $\delta_{\mathrm{hf}}/(2\pi) = 3057.45$ MHz and $\gamma/(2\pi) = 0.2395$ MHz for both lines [79].

Reflection multiplies each photon–spin component $i = (p, s)$ by $r_i(Y)$. Tracing out the axial mode averages amplitude products over $P_y(Y)$, a centered thermal Gaussian of variance $2\bar{n}_y + 1$. The unnormalized state is [80]

$$
\begin{aligned}
[\mathcal{R}(\rho)]_{ij} &= G_{ij}\rho_{ij}, \\
G_{ij} &= \int \mathrm{d}Y\, P_y(Y) r_i(Y) r_j^*(Y).
\end{aligned}
\tag{A2}
$$

Its trace is the reflection probability. We neglect transverse variation. For a transform-limited pulse, the window $\max(\omega_x, \omega_y) \ll \sigma_\omega \ll \Delta_{\mathrm{refl}}$ allows us to freeze motion and use the carrier amplitudes. Here $\sigma_\omega$ is the rms angular bandwidth and $\Delta_{\mathrm{refl}}$ the frequency scale of amplitude variation. The SM derives the response and tests these approximations [46, 49].

To write the photon qubit, we start the spin in $|+\rangle_s$ and measure the reflected photon in $|m\rangle_p = (|\mathrm{R}\rangle + m|\mathrm{L}\rangle)/\sqrt{2}$, $m = \pm 1$. For a photon input term $|p\rangle\langle p'|$, the spin matrix for outcome $m$, before correction, is

$$
[\sigma_m^{pp'}]_{ss'} = \frac{1}{2}\langle m|p\rangle\langle p'|m\rangle G_{ps,p's'}, \tag{A3}
$$

where $p, p' = \mathrm{R}, \mathrm{L}$ and $s, s' = \downarrow, \uparrow$. The corrections $C_+ = H_s$ and $C_- = Z_s H_s$ use the Hadamard $H_s$ and Pauli $Z_s$ in the basis $(|\downarrow\rangle, |\uparrow\rangle)$. Summing the corrected outputs gives the spin map $\mathcal{O}$, followed by $\mathcal{S}_\Gamma$ for writing:

$$
\mathcal{O}(|p\rangle\langle p'|) = \sum_m C_m \sigma_m^{pp'} C_m^\dagger, \qquad \mathcal{W} = \mathcal{S}_\Gamma \circ \mathcal{O}. \tag{A4}
$$

In the position-independent, single-transition limit, balancing the amplitudes ($r_1 = -r_0$) gives ideal spin transfer with combined probability $|r_0|^2$. Changing only the output coupling keeps $C/(1 - \chi) = g^2/(2\gamma\kappa_{\mathrm{i}})$ fixed.

In fidelity expressions, each map $\mathcal{E} = \mathcal{O}, \mathcal{S}_\Gamma, \mathcal{W}$ includes a relative phase correction common to all inputs, chosen so that $z = \langle v_0|\mathcal{E}(|i_0\rangle\langle i_1|)|v_1\rangle$ is real and nonnegative [49]. This replaces the coherence contribution $z = \langle v_0|\mathcal{E}(|i_0\rangle\langle i_1|)|v_1\rangle$ by its modulus $|z|$ in the fidelity expression.

In Eq. (2), $\widetilde{\rho}_m(\psi) = \mathcal{W}(|\psi\rangle_p\langle\psi|)$ after phase correction, and $\mathrm{d}\psi = \sin\theta\,\mathrm{d}\theta\,\mathrm{d}\phi/(4\pi)$ is the uniform Bloch-sphere measure. For targets $|v_{\mathrm{R}}\rangle = |0\rangle$ and $|v_{\mathrm{L}}\rangle = |1\rangle$, logical projector $P = |0\rangle\langle 0| + |1\rangle\langle 1|$, and input identity $\mathbb{I}_2$, the average gives [59, 60]

$$
\begin{aligned}
T &= \operatorname{Tr}\mathcal{W}(\mathbb{I}_2), \quad W = \operatorname{Tr}[P\mathcal{W}(\mathbb{I}_2)], \\
Q &= \sum_{i,j=\mathrm{R,L}} \langle v_i|\mathcal{W}(|i\rangle\langle j|)|v_j\rangle, \\
\overline{\mathcal{F}}_{\mathrm{W}} &= \frac{W + Q}{3T}, \qquad p_r = T/2.
\end{aligned}
\tag{A5}
$$

Only logical levels contribute to the numerator, but the denominator counts every reflected photon. For spin writing we use $\mathcal{O}$, with targets $|\downarrow\rangle, |\uparrow\rangle$ and $P$ the spin identity.

*Appendix B: Sideband transfer and local pairs*—For a square clock pulse and identical harmonic confinement of both spin states, the Hamiltonian in the laser frame is

$$
\frac{H_{\mathrm{sb}}}{\hbar} = \omega_x a^\dagger a - \Delta_L \Pi_\uparrow + \frac{\Omega}{2}(\sigma_+ e^{i\eta_{\mathrm{dr}} X} + \mathrm{H.c.}), \tag{B1}
$$

Here $X = a + a^\dagger$ is the dimensionless transverse position, $\Pi_\uparrow = |\uparrow\rangle\langle\uparrow|$, and $\sigma_+ = |\uparrow\rangle\langle\downarrow|$. The drive Lamb–Dicke parameter is $\eta_{\mathrm{dr}} = k_x x_{\mathrm{zpf}}$, with $k_x$ the laser wave-vector component along $x$. The laser at $\omega_L$ has carrier Rabi frequency $\Omega$ and detuning $\Delta_L = \omega_L - \omega_{10}$ from the clock line. We drive near the red sideband $\Delta_L = -\omega_x$ but retain the full exponential.

For a spin operator $O$, $\mathcal{S}(O) = \operatorname{Tr}_s[U_c(O \otimes \rho_x)U_c^\dagger]$, where $U_c$ is the pulse propagator $U = e^{-iH_{\mathrm{sb}}t/\hbar}$ preceded by a calibrated spin phase rotation [49]. We retain ten Fock levels throughout, with initial thermal weights $[\bar{n}_x/(1 + \bar{n}_x)]^n$ normalized over them. To model pulse noise, we replace the output by an equal mixture of $|0\rangle$ and $|1\rangle$ with probability $q = 1 - e^{-\Gamma_{\mathrm{err}}t}$:

$$
\mathcal{S}_\Gamma(O) = (1 - q)\mathcal{S}(O) + q\operatorname{Tr}(O)P/2, \tag{B2}
$$

Here $P$ is the logical projector and $\Gamma_{\mathrm{err}}$ the assumed event rate. The trace factor preserves the probability of the preceding reflection.

To choose the pulse strength, we first adjust detuning and duration at several trial strengths to maximize average transfer fidelity for ground-state motion without noise. Fitting the infidelity to $A_{\mathrm{sb}}(\Omega/\omega_x)^2$ over $0.010 \leq \Omega/\omega_x \leq 0.035$ gives $A_{\mathrm{sb}} \simeq 0.164$. Counting each event during the nominal transfer time $\pi/(\widetilde{\eta}\Omega)$ as an error adds $\pi\Gamma_{\mathrm{err}}/(\widetilde{\eta}\Omega)$ to the fit, with $\widetilde{\eta} = \eta_{\mathrm{dr}} e^{-\eta_{\mathrm{dr}}^2/2}$. This approximate budget is minimized at

$$
\frac{\Omega_*}{\omega_x} = \left(\frac{\pi\Gamma_{\mathrm{err}}}{2A_{\mathrm{sb}}\widetilde{\eta}\omega_x}\right)^{1/3}. \tag{B3}
$$

For $\Gamma_{\text{err}} = 10\ \text{s}^{-1}$ and the confinement of Fig. 3, the unrounded fit gives $\Omega_*/\omega_x \simeq 0.093919$. Calibrating at this strength gives $\Delta_L/\omega_x \simeq -0.995807$ and $t \simeq 289.355\ \mu\text{s}$. Figs. 3 and 4 use this pulse even without noise. Fidelity follows from the full evolution, not the budget. The SM gives the calibration and convergence checks [49].

If the reflected photon is not measured, the pulse transfers its spin correlations to motion. Starting with both qubits in equal superpositions gives

$$\widetilde{\rho}_{\text{pm}} = \frac{1}{4} \sum_{p,p',s,s'} G_{ps,p's'} |p\rangle \langle p'| \otimes \mathcal{S}_\Gamma(|s\rangle \langle s'|). \tag{B4}$$

Its trace gives survival, and its normalized, phase-optimized overlap with $|B_{\text{pm}}\rangle$ gives Bell fidelity. In Fig. 2(c), driving both sidebands instead displaces motion in opposite directions for $|\pm\rangle_s = (|\downarrow\rangle \pm |\uparrow\rangle)/\sqrt{2}$, entangling all three systems [47–49].

*Appendix C: Remote states, rates and storage*—The BSM joins two independent pairs from Eq. (B4). For indistinguishable photons, the motional states are $\widetilde{\rho}_\pm = {}_p\langle\Psi^\pm| \widetilde{\rho}_{\text{pm}}^{\otimes 2} |\Psi^\pm\rangle_p$. Their traces $p_\pm$ include both reflections and the Bell outcome.

In sequential reflection a photon in $(|\text{R}\rangle + |\text{L}\rangle)/\sqrt{2}$ visits both nodes. Measuring it in $|m\rangle_p$ adds or subtracts the amplitudes for two R or two L reflections. At node $j$, reflection of polarization $p$ acts on the spin by $D_p^j = \sum_s r_{ps}(Y_j) |s\rangle_j \langle s|$. With spins initially in $\rho_{++} = |{+}{+}\rangle_s \langle{+}{+}|$, we average over independent axial positions ($\langle\cdot\rangle_y$), correct the minus outcome by flipping spin $A$ ($Q_+ = \mathbb{I}$, $Q_- = X_A$), and apply the two pulses:

$$\begin{aligned} K_m &= \tfrac{1}{2}(D_{\text{R}}^A \otimes D_{\text{R}}^B + m D_{\text{L}}^A \otimes D_{\text{L}}^B), \\ \widetilde{\rho}_{\text{seq}} &= \mathcal{S}_\Gamma^{\otimes 2} \big[ \sum_m Q_m \langle K_m \rho_{++} K_m^\dagger \rangle_y Q_m^\dagger \big]. \end{aligned} \tag{C1}$$

The trace $p_{\text{seq}}$ counts both outcomes. At scalar amplitude balance, $D_{\text{R}} = r_0 \mathbb{I}$ and $D_{\text{L}} = r_0 Z_s$. The plus outcome selects equal spins and the minus outcome opposite spins, so the spin flip makes both target $|\Phi^+\rangle_m$ after transfer.

We divide by the full trace, including leakage, to obtain the conditional state $\rho$. For target components $u, v = 01, 10$ ($\Psi^-$) or $00, 11$ (sequential), the population is $P_B = \rho_{uu} + \rho_{vv}$ and the coherence is $c_B = |\rho_{uv}|$. After correcting the relative phase, the fidelity is $P_B/2 + c_B$. Fig. 4 starts the transverse modes in their ground states and sets $\Gamma_{\text{err}} = 0$. Varying $\eta_y$ changes reflection, not the transverse pulse. To include imperfect cooling and pulse noise, we instead set $\bar{n}_x = 0.02$ and $\Gamma_{\text{err}} = 10\ \text{s}^{-1}$.

The rates include collection and routing at each node ($\eta_c$), detection including analyzing optics ($\eta_d$ per photon), and BSM temporal acceptance ($\eta_t$ per photon) [63, 81]. The combined transmission through two half-links is $T(L/2)^2 = T(L)$. For attempt rate $R_0$,

$$\begin{aligned} R_- &= R_0 \eta_c^2 \eta_d^2 \eta_t^2 T(L) p_-, \\ R_\pm &= R_0 \eta_c^2 \eta_d^2 \eta_t^2 T(L) (p_- + p_+), \\ R_{\text{seq}} &= R_0 \eta_c^2 \eta_d T(L) p_{\text{seq}}. \end{aligned} \tag{C2}$$

We use $R_0 = 1$ kHz, $\eta_c = 0.80$, $\eta_d = 0.70$, $\eta_t = 0.50$, and $T(L) = 10^{-0.30(L/\text{km})/10}$. This rate assumes available photons and time to reset the spin and recool after a failure [44]. At the marked point, $(p_-, p_+, p_{\text{seq}}) = (0.056529, 0.056634, 0.226719)$.

The solid curves in Fig. 4(d) start at the marked fidelities in (a,b). During the wait for a herald, only the coherence decays, so the fidelity of a genuine herald is

$$F_{\text{sig}}(L) = P_B/2 + c_B e^{-\tau/T_{2,m}}, \tag{C3}$$

We use delay $\tau = L/v_f$ for both protocols, group velocity $v_f = 2.0 \times 10^8$ m/s, and two-node coherence lifetime $T_{2,m} = 0.10$ s.

The dashed curves also include false heralds, with probability $p_f = 10^{-6}$ per attempt, separate from genuine events. The false state is an equal mixture of the four logical basis states, with $F_f = 1/4$. Thus

$$F_{\text{acc}}(L) = \frac{p_{\text{sig}} F_{\text{sig}}(L) + p_f F_f}{p_{\text{sig}} + p_f}, \quad p_{\text{sig}} = R(L)/R_0. \tag{C4}$$

We use $R_-$ for the singlet BSM and $R_{\text{seq}}$ for sequential reflection. The SM treats imperfect two-photon visibility and repeats the distance comparison with imperfect cooling and pulse noise [49].

*Appendix D: Axial motion and the singlet*—For identical pure pairs, let $|u\rangle = M |\text{R}\rangle_p$ and $|v\rangle = M |\text{L}\rangle_p$ be the two motional components at each node. The $\Psi^-$ projection subtracts the polarization alternatives:

$$\frac{|u\rangle_A |v\rangle_B - |v\rangle_A |u\rangle_B}{\sqrt{2}} = \det(M) \left|\Psi^-\right\rangle_m. \tag{D1}$$

The $|00\rangle$ and $|11\rangle$ terms cancel, and $|01\rangle$ and $|10\rangle$ have opposite coefficients. The common matrix changes only the herald probability, which vanishes if $\det M = 0$. The $\Psi^+$ projection adds the alternatives, so there is no such cancellation.

Axial motion can make the amplitudes differ even for identical cavities. With only the resonant line and ideal sideband transfer, the coupled amplitude is $R_j = 1 - 2\chi/[1 + 2C \cos^2(\eta_y Y_j)]$. Projecting the pairs of Eq. (3) onto $\Psi^-$ gives a state proportional to $(R_B - r_0) |01\rangle - (R_A - r_0) |10\rangle + (R_B - R_A) |11\rangle$. Only the mismatch produces components outside the singlet, with squared norm $3(R_B - R_A)^2/2$ after dropping the common prefactor. For independent amplitudes of mean $\mu$ and variance $v$, this averages to $3v$ while the total squared norm averages to $2(\mu - r_0)^2 + 4v$.

Near the antinode the amplitude change starts at $-4\chi C \eta_y^2 Y_j^2/(1 + 2C)^2$. Squaring the mismatch gives the fourth power of $\eta_y$. Using $\text{Var}(Y^2) = 2(2\bar{n}_y + 1)^2$ yields

$$\begin{aligned} 1 - F_- &= \frac{3v}{2(\mu - r_0)^2 + 4v} \\ &= \frac{3\eta_y^4 (2\bar{n}_y + 1)^2}{(1 + 2C)^2} + O(\eta_y^6). \end{aligned} \tag{D2}$$

At large $C$ this gives $\eta_y^4/C^2$, independent of $\chi$ for a nonzero herald probability. Fig. 4 retains both lines and finite pulses.

# Supplemental Material: A Spin-Transduced Photonic Interface for Atomic Motion

Piotr T. Grochowski,[1,2,*] Natalia Bruno,[3,4,†] Stephan Welte,[5,‡] Radim Filip,[1,§] and Emanuele Distante[6,3,¶]

[1] *Department of Optics, Palacký University, 17. listopadu 1192/12, 771 46 Olomouc, Czech Republic*
[2] *Center for Quantum-Enabled Computing, Center for Theoretical Physics, Polish Academy of Sciences, Aleja Lotników 32/46, 02-668 Warsaw, Poland*
[3] *LENS - European Laboratory for Non-Linear Spectroscopy, Sesto Fiorentino (FI), Italy*
[4] *CNR - Istituto Nazionale di Ottica (CNR-INO), Firenze, Italy*
[5] *5. Physikalisches Institut and Center for Integrated Quantum Science and Technology, Universität Stuttgart, Pfaffenwaldring 57, 70569 Stuttgart, Germany*
[6] *Dipartimento di Fisica e Astronomia, Università degli Studi di Firenze, Via Sansone 1, 50019 Sesto Fiorentino (Firenze), Italy*

## CONTENTS

Table S1. Parameters at the design point of Fig. 3 of the Letter and assumed properties of the optical link. The cavity and atomic widths refer to the decay of the field amplitude and optical coherence, respectively.

| Quantity | Symbol | Value | Origin |
|---|---|---|---|
| Clock and cavity wavelengths | $\lambda_{\mathrm{dr}}, \lambda_c$ | 578, 1389 nm | $^{171}\mathrm{Yb}$ transitions |
| Coherence width, hyperfine splitting | $\gamma/(2\pi), \delta_{\mathrm{hf}}/(2\pi)$ | 0.2395, 3057.45 MHz | Atomic parameters [1] |
| Cooperativity, escape efficiency | $C, \chi$ | 2.0, 0.85 | Design choice guided by Refs. [2, 3] |
| Intrinsic and output cavity widths | $\kappa_{\mathrm{i}}/(2\pi), \kappa_{\mathrm{ex}}/(2\pi)$ | 1.20, 6.80 MHz | $\kappa_{\mathrm{i}}$ chosen, $\kappa_{\mathrm{ex}}$ from $\chi$ |
| Total cavity width, resonant coupling | $\kappa/(2\pi), g/(2\pi)$ | 8.00, 2.76839 MHz | From $\kappa_{\mathrm{i}}$, $\chi$, $C$ and $\gamma$ |
| Cavity field waist | $w_c$ | 10 $\mu$m | Assumed waist |
| Transverse and axial trap frequencies | $\omega_x/(2\pi), \omega_y/(2\pi)$ | 100, 143 kHz | Chosen trap frequencies |
| Drive and axial Lamb–Dicke parameters | $\eta_{\mathrm{dr}}, \eta_y$ | 0.187, 0.065 | Values used in Figs. 3 and 4 at the marked points |
| Mean transverse and axial occupations | $\bar{n}_x, \bar{n}_y$ | 0.02, 0.10 | Assumed unless varied |
| Effective pulse-error event rate | $\Gamma_{\mathrm{err}}$ | $10\ \mathrm{s}^{-1}$ | Assumed, unless set to zero |
| Weak-drive fit coefficient | $A_{\mathrm{sb}}$ | 0.1642212 | Fit with ground-state motion |
| Drive strength and laser detuning | $\Omega_*/\omega_x, \Delta_L/\omega_x$ | 0.09391916, $-0.99580739$ | Drive choice and pulse calibration |
| Calibrated duration | $t_{\mathrm{sb}}$ | 289.35509 $\mu$s | Ground-state calibration |
| Fiber loss, group velocity | $\alpha, v_f$ | 0.30 dB/km, $2.0 \times 10^8$ m/s | Assumed link |
| Collection, detection and time filtering | $\eta_c, \eta_d, \eta_t$ | 0.80, 0.70, 0.50 | Time filtering applies to each photon in the Bell measurement |
| Attempt rate, Bell coherence time | $R_0, T_{2,m}$ | 1 kHz, 0.10 s | Assumed link |
| False-herald probability, visibility | $p_f, \mathcal{V}$ | $10^{-6}$, 1 | $p_f$ per attempt, $\mathcal{V}$ varied in Fig. S5(a) |

# SI. CAVITY REFLECTION AND THE PHOTON–SPIN GATE

In this section, we derive the photon–spin map describing the cavity reflection in Fig. 1 of the Letter. To this end, we calculate the reflection amplitude for each of the four photon–spin basis states as a function of photon frequency and atomic position. At the carrier frequency, tracing over the atomic motion then gives the unnormalized photon–spin map, which describes the state transformation and probability associated with reflection.

The four photon–spin basis states correspond to two photon polarizations and two internal states of a trapped $^{171}\mathrm{Yb}$ atom. The cavity is tuned to an atomic transition that can be driven from only one of the two spin states and by only one polarization. For this spin state, however, both polarizations also drive transitions to a detuned hyperfine manifold, with different coupling strengths. The detuned transitions therefore affect the reflection phase even for the polarization that does not drive the resonant transition.

## SI.1. Polarization-dependent atomic couplings

To calculate the reflection amplitudes, we first identify the atomic transitions allowed for each photon–spin basis state and determine their relative coupling strengths. We encode the spin qubit in two clock states of $^{171}\mathrm{Yb}$ [4, 5],

$$
\begin{aligned}
|\downarrow\rangle_s &= \left|{}^1S_0, F = 1/2, m_F = -1/2\right\rangle, \\
|\uparrow\rangle_s &= \left|{}^3P_0, F = 1/2, m_F = +1/2\right\rangle.
\end{aligned}
$$

Of these two states, only $|\uparrow\rangle_s$ has an optical transition close to the cavity resonance at $1389$ nm [6–9]. When the atom is in $|\downarrow\rangle_s$, we therefore take the reflection amplitudes for both polarizations to be those of an empty cavity.

The excited electronic state $^3D_1$ has two hyperfine manifolds, with $F' = 1/2$ and $F' = 3/2$. We tune the cavity to the transition from $|\uparrow\rangle_s$ to the $F' = 1/2$ manifold. We choose the quantization axis $y$ along the cavity axis. For both incident and reflected light, $|\mathrm{R}\rangle_p$ and $|\mathrm{L}\rangle_p$ denote the $\sigma^+$ and $\sigma^-$ polarizations defined with respect to this fixed axis. Since $|\uparrow\rangle_s$ has $m_F = +1/2$, the dipole selection rule $\Delta m_F = \pm 1$ implies that an $\mathrm{L}$ photon drives transitions to states with $m_{F'} = -1/2$, whereas an $\mathrm{R}$ photon drives transitions to states with $m_{F'} = +3/2$. The states with $m_{F'} = -1/2$ belong to both hyperfine manifolds, whereas the state with $m_{F'} = +3/2$ belongs only to the detuned $F' = 3/2$ manifold. Thus, an $\mathrm{L}$ photon couples to both a resonant and a detuned transition, while an $\mathrm{R}$ photon couples only to a detuned transition.

To determine the relative coupling strengths of the three transitions, we express the excited hyperfine states in the uncoupled basis $|J', m_{J'}\rangle\,|I, m_I\rangle$ of electronic and nuclear angular momenta. In the initial state $|\uparrow\rangle_s$, the electronic angular momentum is $J = 0$ and the nuclear spin has $I = 1/2$ and $m_I = +1/2$. The electric-dipole operator acts only on the electronic degrees of freedom, so the transition to $J' = 1$ leaves the nuclear spin projection unchanged. For an $\mathrm{L}$ photon, the electric-dipole matrix elements are determined by the overlaps of the product state $|1, -1\rangle\,|1/2, +1/2\rangle$ with the two hyperfine states. The corresponding squared Clebsch–Gordan coefficients are $2/3$ for $F' = 1/2$ and $1/3$ for $F' = 3/2$. For an $\mathrm{R}$ photon, the product state $|1, +1\rangle\,|1/2, +1/2\rangle$ coincides with the stretched hyperfine state with $F' = 3/2$ and $m_{F'} = +3/2$, so the squared overlap is unity. Since the squared coupling strengths are proportional to the squared Clebsch–Gordan coefficients, we can express all three couplings in terms of the resonant one. Denoting the resonant $\mathrm{L}$ coupling at an antinode of the cavity field by $g$, we obtain squared couplings of $g^2/2$ and $3g^2/2$ to the detuned $F' = 3/2$ manifold for $\mathrm{L}$ and $\mathrm{R}$ photons, respectively.

## SI.2. Reflection amplitudes and motional averaging

The coupling strengths obtained above refer to an atom at an antinode of the cavity field. To calculate the reflection amplitudes at arbitrary atomic positions, we must also account for the spatial profile of the cavity mode, which is common to all three transitions. We place the trap center at an antinode on the cavity axis and choose it as the origin of the coordinates $\boldsymbol{r} = (x, y, z)$. The resonant coupling at position $\boldsymbol{r}$ is then $gd(\boldsymbol{r})$, where the normalized cavity field amplitude is

$$
d(\boldsymbol{r}) = \cos(k_y y) e^{-(x^2+z^2)/w_c^2}. \tag{S1}
$$

The field varies as a standing wave along the cavity axis $y$, with wave number $k_y = 2\pi/\lambda_c$, and has a Gaussian profile in the transverse plane, with field-amplitude waist $w_c$. In the following, we consider atomic motion along the transverse axis $x$ and the cavity axis $y$, setting $z = 0$.

We first derive the reflection amplitude for a single atomic transition before accounting for all three transitions identified above. We consider an atom at a fixed position $\boldsymbol{r}$, with a transition from $|\uparrow\rangle_s$ to an excited state at transition frequency $\omega_{e\uparrow}$ and coupling strength $gd(\boldsymbol{r})$. We denote the cavity resonance frequency by $\omega_c$ and the incident photon frequency by $\omega$. In a frame rotating at $\omega$, the cavity and atomic detunings are then $\Delta_c = \omega_c - \omega$ and $\Delta_a = \omega_{e\uparrow} - \omega$, respectively. In the single-excitation regime, we denote the amplitudes of a photon in the cavity mode and an atomic excitation by $c$ and $\sigma$, respectively. The amplitudes $b_{\mathrm{in}}$ and $b_{\mathrm{out}}$ describe the incident and reflected fields at the input mirror of the cavity. Writing $d = d(\boldsymbol{r})$ for brevity, the input–output equations are [10–12]

$$
\begin{aligned}
\dot{c} &= -(\kappa + i\Delta_c)c - igd\,\sigma + \sqrt{2\kappa_{\mathrm{ex}}}b_{\mathrm{in}}, \\
\dot{\sigma} &= -(\gamma + i\Delta_a)\sigma - igd\,c, \\
b_{\mathrm{out}} &= b_{\mathrm{in}} - \sqrt{2\kappa_{\mathrm{ex}}}c.
\end{aligned} \tag{S2}
$$

Here $\kappa = \kappa_{\mathrm{ex}} + \kappa_{\mathrm{i}}$ is the total decay rate of the cavity field amplitude, where $\kappa_{\mathrm{ex}}$ accounts for transmission through the input mirror and $\kappa_{\mathrm{i}}$ accounts for all other cavity losses. We neglect pure dephasing, so the optical coherence decay rate $\gamma$ is half the radiative population decay rate of the excited state.

For a monochromatic incident field, we obtain the reflection amplitude from the steady-state solution of Eq. (S2). Setting $\dot{\sigma} = 0$ gives the atomic excitation amplitude $\sigma = -igd\,c/(\gamma + i\Delta_a)$. Substituting this expression into the equation for $c$, we find that the atomic transition modifies the cavity response by adding the term

$$\Sigma_{ps} = \frac{g^2 d^2}{\gamma + i\Delta_a}$$

to the complex denominator $\kappa + i\Delta_c$ of the empty-cavity response. The indices $p$ and $s$ label the photon polarization and the internal atomic state, respectively. Using the input–output relation for $b_{\mathrm{out}}$, we then obtain the reflection amplitude

$$r_{ps} = \frac{b_{\mathrm{out}}}{b_{\mathrm{in}}} = 1 - \frac{2\kappa_{\mathrm{ex}}}{\kappa + i\Delta_c + \Sigma_{ps}}. \tag{S3}$$

When several excited states couple to the same cavity mode, each has its own excitation amplitude. Eliminating these amplitudes in the same way, we obtain $\Sigma_{ps}$ as a sum of contributions from the individual transitions, each with its respective coupling strength and detuning. According to the selection rules derived above, when the atom is in $|\uparrow\rangle_s$, an $\mathrm{L}$ photon couples to both hyperfine manifolds, whereas an $\mathrm{R}$ photon couples only to the $F' = 3/2$ manifold. We denote the hyperfine splitting by $\hbar\delta_{\mathrm{hf}}$, with the $F' = 3/2$ manifold lying below the $F' = 1/2$ manifold. The detunings from the two transitions are therefore $\Delta_a$ and $\Delta_a - \delta_{\mathrm{hf}}$ for $F' = 1/2$ and $F' = 3/2$, respectively. We take the two cavity polarizations to be degenerate and use the same optical coherence decay rate $\gamma$ for both hyperfine transitions [1]. Using the relative coupling strengths obtained in Sec. SI.1, we then find

$$\begin{aligned}
\Sigma_{\mathrm{L}\uparrow} &= \frac{g^2 d^2}{\gamma + i\Delta_a} + \frac{g^2 d^2/2}{\gamma + i(\Delta_a - \delta_{\mathrm{hf}})}, \\
\Sigma_{\mathrm{R}\uparrow} &= \frac{3g^2 d^2/2}{\gamma + i(\Delta_a - \delta_{\mathrm{hf}})}.
\end{aligned} \tag{S4}$$

Thus, neither polarization experiences the empty-cavity response when the atom is in $|\uparrow\rangle_s$, even though only the $\mathrm{L}$ polarization couples to the resonant transition.

We now consider reflection at the photon carrier frequency, which we choose to coincide with both the cavity resonance and the resonant atomic transition ($\Delta_c = \Delta_a = 0$). We introduce the cooperativity at the trap center, $C = g^2/(2\kappa\gamma)$, and the cavity escape efficiency, $\chi = \kappa_{\mathrm{ex}}/\kappa$. The position-dependent cooperativity of the resonant transition is $Cd^2(\boldsymbol{r})$, where $d^2(\boldsymbol{r})$ is the normalized cavity intensity. When the atom is in $|\downarrow\rangle_s$, its coupling to the cavity field is neglected, so $\Sigma_{p\downarrow} = 0$. Both photon polarizations then have the same empty-cavity reflection amplitude, $r_{p\downarrow} = r_0 = 1 - 2\chi$, independent of the atomic position.

So far, we have calculated the reflection amplitudes for an atom at a fixed position. To account for the variation of the cavity field over the atomic wave packet, we now treat the atomic position as an operator. We consider an atom of mass $M_a$ harmonically confined along the transverse and axial directions with trap frequencies $\omega_x$ and $\omega_y$, respectively. We write $x = x_{\mathrm{zpf}}X$ and $y = y_{\mathrm{zpf}}Y$, where $X = a + a^\dagger$ and $Y = a_y + a_y^\dagger$ are the dimensionless position operators of the transverse and axial motional modes. Here $a$ and $a_y$ are the respective annihilation operators, and the zero-point lengths are

$$j_{\mathrm{zpf}} = \sqrt{\frac{\hbar}{2M_a\omega_j}}, \qquad j = x, y.$$

The standing-wave factor in Eq. (S1) then becomes $\cos(\eta_y Y)$, where $\eta_y = k_y y_{\mathrm{zpf}}$ is the axial Lamb–Dicke parameter.

We can now use the position-dependent reflection amplitudes to determine the photon–spin state after reflection. We assume that the initial photon–spin state $\rho$ is uncorrelated with the initial motional state $\rho_m$, so that the joint input state is $\rho \otimes \rho_m$. We evaluate the reflection amplitudes at the photon carrier frequency and neglect the evolution of the atomic position during reflection. For the calculations in Figs. 3 and 4 of the Letter, we also neglect the transverse variation of the cavity field by setting $x = 0$ in the reflection amplitudes. Along the cavity axis, however, we retain the full standing-wave dependence on the position operator $Y$.

Let $|i\rangle$, with $i = (p, s)$, denote one of the four photon–spin basis states. Within these approximations, reflection acts on an arbitrary axial motional state $|\psi_y\rangle$ as

$$|i\rangle \otimes |\psi_y\rangle \longrightarrow |i\rangle \otimes r_i(Y)\,|\psi_y\rangle\,,$$

where $r_i(Y)$ is the reflection amplitude in Eq. (S3) evaluated at the carrier frequency and with the axial position treated as an operator. For an initial axial motional state $\rho_y$, a photon–spin matrix element $\rho_{ij}$ is therefore accompanied after reflection by the motional operator $r_i(Y)\rho_y r_j^\dagger(Y)$. Tracing over the axial mode gives the unnormalized photon–spin state

$$\begin{aligned}
[\mathcal{R}(\rho)]_{ij} &= G_{ij}\rho_{ij}, \\
G_{ij} &= \mathrm{Tr}_y\left[r_i(Y)\rho_y r_j^\dagger(Y)\right] \\
&= \langle r_i(Y) r_j^*(Y)\rangle_y,
\end{aligned} \tag{S5}$$

where $\langle A\rangle_y = \mathrm{Tr}_y(A\rho_y)$ denotes the expectation value in the initial axial motional state. The photon–spin coherences thus depend on the average of a product of reflection amplitudes evaluated at the same atomic position, rather than on the product of their individual averages.

Since the reflection amplitudes depend only on the position operator $Y$, the expectation value in Eq. (S5) can be evaluated by averaging over the axial position distribution. For a thermal motional state with mean occupation $\bar{n}_y$, this distribution is Gaussian with zero mean and variance $s_y = 2\bar{n}_y + 1$. The reflection probability is $P_{\mathrm{refl}} = \mathrm{Tr}[\mathcal{R}(\rho)]$, and the photon–spin state conditioned on reflection is $\mathcal{R}(\rho)/P_{\mathrm{refl}}$. Since the reflection probability depends on the atomic position, conditioning on reflection changes the statistical weights of the different positions in the initial distribution. We therefore normalize the reflected state only after averaging over the axial position.

# SII. MOTIONAL-STATE PRESERVATION AND PHOTON-TO-MOTION TRANSFER

In the previous section, we examined how atomic motion affects the photon–spin interaction by tracing over the motional degrees of freedom. When motion serves as a quantum register, however, we are also interested in how the reflection affects the motional state itself. In this section, we investigate how the choice of motional mode affects both the preservation of a stored qubit during cavity reflection and the fidelity of transferring a photonic qubit to motion.

We first consider a qubit already encoded in one of the two motional modes and compare how strongly cavity reflection disturbs it for transverse and axial encoding. To compare the two encoding axes, we retain the spatial variation of the cavity field along both directions, as given by Eq. (S1). Since the reflection amplitudes depend on the atomic position, reflection can induce transitions between motional number states. Even in the absence of such transitions, the reflection amplitudes can differ between motional number states, allowing the photon and spin to acquire information about the stored qubit and thereby reduce its coherence.

## SII.1. Conditional fidelity of a stored motional qubit

Ideally, cavity reflection should preserve any quantum state encoded in the motional register. To quantify deviations from this ideal operation, we examine how well reflection preserves entanglement between the stored qubit and an isolated reference qubit. We encode the motional qubit in the two lowest number states, $|0_m\rangle$ and $|1_m\rangle$, of either the transverse or the axial mode. We take the initial state of the reference qubit $r$ and the motional qubit $m$ to be the maximally entangled state

$$|\Phi\rangle_{rm} = \frac{|0_r 0_m\rangle + |1_r 1_m\rangle}{\sqrt{2}}.$$

We initialize the photon and spin in the product state $|+\rangle_p |+\rangle_s$. Here $|\pm\rangle_p = (|\mathrm{R}\rangle_p \pm |\mathrm{L}\rangle_p)/\sqrt{2}$ and $|\pm\rangle_s = (|\downarrow\rangle_s \pm |\uparrow\rangle_s)/\sqrt{2}$, so that the initial photon–spin state contains an equal superposition of all four photon–spin basis states.

Conditioned on the reflection of a single photon, we trace out the photon and spin to obtain the joint state of the reference qubit and the oscillator. We also remove the known free harmonic evolution of the oscillator so that we quantify only the disturbance caused by reflection. Denoting the normalized joint state of the reference and oscillator after these operations by $\rho_{rm}^{\mathrm{refl}}$, we define

$$\mathcal{F}_{\mathrm{id}} = \langle\Phi|_{rm}\, \rho_{rm}^{\mathrm{refl}}\, |\Phi\rangle_{rm}.$$

This is the conditional entanglement fidelity with respect to the identity operation on the motional qubit [13]. The corresponding infidelity $1 - \mathcal{F}_{\mathrm{id}}$ quantifies the disturbance of the stored qubit per successful reflection.

To calculate $\mathcal{F}_{\mathrm{id}}$, we first derive the reflection map acting on the motional mode in which the qubit is encoded. Unlike in Sec. SI, where we traced over the atomic motion, here we retain the quantum state of the encoded mode and trace over the unencoded mode. We assume that the unencoded mode is initially in a thermal state uncorrelated with the stored qubit. Since the reflection amplitudes in Eq. (S3) depend only on the atomic position, tracing over the unencoded mode amounts to averaging over its position distribution. We denote the position along the unencoded axis, in units of its zero-point length, by $\xi$. For a given photon–spin basis state $i = (p, s)$ and position $\xi$, the reflection operators acting on the transverse and axial encoded modes at the carrier frequency are, respectively,

$$\begin{aligned} K_i^{(x)}(\xi) &= r_i(\omega_c; x_{\mathrm{zpf}} X, y_{\mathrm{zpf}} \xi), \\ K_i^{(y)}(\xi) &= r_i(\omega_c; x_{\mathrm{zpf}} \xi, y_{\mathrm{zpf}} Y). \end{aligned}$$

In each case, the position along the encoded axis remains an operator, while that along the unencoded axis enters as the integration variable $\xi$.

For brevity, we write $K_i = K_i(\xi)$ for the reflection operator acting on the chosen motional mode. Since the initial photon–spin state $|+\rangle_p |+\rangle_s$ contains all four basis states with equal amplitudes, tracing over the photon and spin gives an incoherent sum of the corresponding motional transformations with equal weights. Averaging also over the position of the unencoded mode, we obtain the unnormalized reflection map [14]

$$\mathcal{M}(O) = \tfrac{1}{4} \sum_i \langle K_i O K_i^\dagger \rangle_\xi, \tag{S6}$$

where $O$ is an operator acting on the encoded motional mode. Here $\langle \cdot \rangle_\xi$ denotes the average over the position distribution of the unencoded mode, which for a thermal state with mean occupation $\bar{n}_{\mathrm{unenc}}$ is Gaussian with zero mean and variance $2\bar{n}_{\mathrm{unenc}} + 1$. For an initial state $\rho_m$ of the encoded mode, the trace $\mathrm{Tr}[\mathcal{M}(\rho_m)]$ gives the reflection probability.

To evaluate the conditional entanglement fidelity, we apply the reflection map in Eq. (S6) to the motional part of the initial state $|\Phi\rangle_{rm}$, leaving the reference qubit unaffected. For a given photon–spin basis state $i$ and position $\xi$ of the unencoded mode, the unnormalized reflected state is $(\mathbb{I}_r \otimes K_i)\, |\Phi\rangle_{rm}$. Introducing the projector $P_m = |0\rangle\langle 0| + |1\rangle\langle 1|$ onto the logical subspace, we can express its overlap with the initial Bell state as

$$\langle\Phi|_{rm}\, (\mathbb{I}_r \otimes K_i)\, |\Phi\rangle_{rm} = \frac{1}{2} \operatorname{Tr}(P_m K_i).$$

Only the action of $K_i$ within the logical subspace contributes to this overlap. The reflection probability, however, must include all possible final motional states. It is given by the squared norm of the reflected state,

$$\|(\mathbb{I}_r \otimes K_i)\, |\Phi\rangle_{rm}\|^2 = \frac{1}{2} \operatorname{Tr}\!\left(P_m K_i^\dagger K_i\right).$$

Following Eq. (S6), we average the squared overlap and the reflection probability separately over the four photon–spin basis states and the position $\xi$ of the unencoded mode. Their ratio gives the conditional entanglement fidelity,

$$\mathcal{F}_{\mathrm{id}} = \frac{\sum_i \langle |\operatorname{Tr}(P_m K_i)|^2 \rangle_\xi}{2 \sum_i \langle \operatorname{Tr}\left(P_m K_i^\dagger K_i\right) \rangle_\xi}. \tag{S7}$$

To identify the physical mechanisms responsible for the disturbance of the stored qubit, we express the infidelity $1 - \mathcal{F}_{\mathrm{id}}$ in terms of the matrix elements of the reflection operators in the motional number basis. We denote by $K_{i,\ell n} = \langle \ell | K_i | n \rangle$ the reflection amplitude associated with a transition from the initial motional number state $|n\rangle$ to the final state $|\ell\rangle$. Expanding the traces in Eq. (S7) in this basis, we obtain

$$\begin{aligned}
\mathcal{D}_{\mathrm{id}} &= \sum_i \left\langle \sum_{n=0}^{1} \sum_{\ell \geq 0} |K_{i,\ell n}|^2 \right\rangle_\xi, \\
\mathcal{N}_{\mathrm{id}} &= \sum_i \left\langle \tfrac{1}{2} |K_{i,00} - K_{i,11}|^2 + \sum_{n=0}^{1} \sum_{\ell \neq n} |K_{i,\ell n}|^2 \right\rangle_\xi, \\
1 - \mathcal{F}_{\mathrm{id}} &= \mathcal{N}_{\mathrm{id}} / \mathcal{D}_{\mathrm{id}}.
\end{aligned} \tag{S8}$$

The first contribution to $\mathcal{N}_{\mathrm{id}}$ arises when reflection preserves the motional occupation but acts differently on the two logical states, as quantified by the difference between their complex reflection amplitudes $K_{i,00}$ and $K_{i,11}$. The second contribution arises from transitions between different motional number states, including transitions out of the logical subspace. Perfect preservation of the stored qubit thus requires both the absence of transitions between motional levels and identical complex reflection amplitudes for the two logical states.

### SII.2. Suppression of motional disturbance for transverse encoding

As shown in Fig. S1, cavity reflection disturbs a motional qubit encoded along the transverse axis much less than one encoded along the cavity axis. This difference originates from the different spatial scales over which the cavity intensity varies along the two directions [15, 16]. Since the reflection amplitudes depend on the local cavity intensity, a weaker spatial variation leads to a weaker dependence of reflection on the motional state. For the trap centered at an antinode on the cavity axis, the first spatial derivatives of the cavity intensity vanish at the trap center. We write the field amplitude in Eq. (S1) as $d(\boldsymbol{r}) = d_x(x) d_y(y)$, with $d_x(x) = e^{-x^2/w_c^2}$ and $d_y(y) = \cos(k_y y)$, taking $z = 0$ as before. To leading order in the displacement from the trap center, the corresponding intensity factors are

$$|d_x|^2 \simeq 1 - 2x^2/w_c^2, \qquad |d_y|^2 \simeq 1 - k_y^2 y^2. \tag{S9}$$

Although both logical states $|0\rangle_m$ and $|1\rangle_m$ are centered at the trap minimum, they have different spatial variances and therefore sample different mean cavity intensities. For a motional number state $|n\rangle$ along the axis $j = x, y$, we have $\langle n | j^2 | n \rangle = (2n+1) j_{\mathrm{zpf}}^2$. Thus, to leading order, the mean intensity factor sampled by $|0\rangle_m$ exceeds that sampled by $|1\rangle_m$ by $4(x_{\mathrm{zpf}}/w_c)^2$ for transverse encoding and $2(k_y y_{\mathrm{zpf}})^2 = 2\eta_y^2$ for axial encoding. For equal trap frequencies, $\omega_x = \omega_y$, the two motional modes have the same zero-point length, so the difference between the intensity variations originates entirely from the spatial profile of the cavity mode. For the trap frequency $f = 100\ \mathrm{kHz}$ used in Fig. S1(a) and a cavity waist of $w_c = 10\ \mu\mathrm{m}$, the differences in the mean intensity factors are $1.18 \times 10^{-5}$ and $1.21 \times 10^{-2}$ for transverse and axial encoding, respectively.

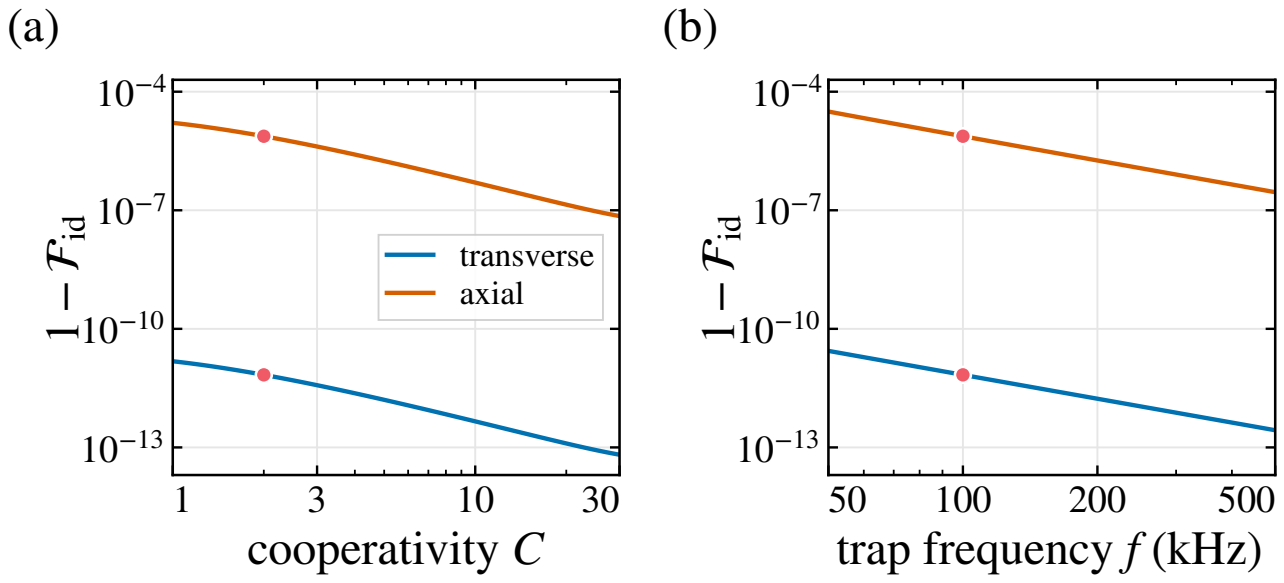

Fig. S1. *Reflection-induced disturbance of transverse and axial motional qubits.* Entanglement infidelity $1 - \mathcal{F}_{\mathrm{id}}$ with respect to the identity operation on a motional qubit, conditioned on the reflection of a single photon. The qubit is encoded in the two lowest number states of either the transverse or the axial motional mode. The trap frequencies along the two axes are taken to be equal, $f = \omega_x/(2\pi) = \omega_y/(2\pi)$. (a) Infidelity as a function of the cooperativity $C$ at $f = 100\ \mathrm{kHz}$. (b) Infidelity as a function of the trap frequency $f$ at $C = 2.0$. The markers identify the parameter combination $C = 2.0$ and $f = 100\ \mathrm{kHz}$ in both panels. The cavity escape efficiency is $\chi = 0.85$, the cavity field waist is $w_c = 10\ \mu\mathrm{m}$, and the unencoded motional mode is in a thermal state with mean occupation $\bar{n}_{\mathrm{unenc}} = 0.10$. For the parameters considered, the infidelity is approximately six orders of magnitude smaller for transverse than for axial encoding.

The difference between the mean intensities sampled by the two logical states is thus approximately three orders of magnitude smaller for transverse than for axial encoding. To relate this difference to the infidelity, we write the normalized cavity intensity as $u = |d(\boldsymbol{r})|^2$. Near the trap center, the reflection amplitude can be expanded as

$$r_i(u) \simeq r_i(1) + \left. \frac{\partial r_i}{\partial u} \right|_{u=1} (u - 1),$$

where $r_i(1)$ is the reflection amplitude at the trap center. The diagonal matrix elements of the position-dependent term determine the difference between the two elastic reflection amplitudes, while its off-diagonal matrix elements determine the amplitudes for transitions between motional levels. Both contributions to $\mathcal{N}_{\mathrm{id}}$ in Eq. (S8) are therefore quadratic in the spatial variation of the cavity intensity. Since the denominator $\mathcal{D}_{\mathrm{id}}$ is the same for both encodings to zeroth order in the spa-tial variation, the infidelity is also quadratic in this variation at leading order.

This quadratic dependence explains why a thousandfold reduction in the intensity variation reduces the infidelity by approximately six orders of magnitude. This estimate agrees with the numerical results in Fig. S1(a), where at $C = 2.0$ the infidelities are $6.85 \times 10^{-12}$ and $7.47 \times 10^{-6}$ for transverse and axial encoding, respectively. Increasing the trap frequencies reduces the spatial extent of the motional states and hence the variation of the cavity intensity that they sample. Since the zero-point position variances are inversely proportional to the trap frequencies, the leading contribution to the infidelity scales as $f^{-2}$ when $\omega_x = \omega_y = 2\pi f$. As shown in Fig. S1(b), tighter confinement reduces the disturbance for both encodings, while preserving the advantage of transverse encoding.

### SII.3. Effect of the encoding axis on photon-to-motion transfer

So far, we have considered the disturbance of a motional qubit that is already encoded in the oscillator when the photon reflects from the cavity. In the photon-to-motion transfer protocol, however, the photonic qubit is first transferred to the spin through cavity reflection, measurement of the reflected photon, and a spin rotation. Only then does a sideband pulse transfer the qubit from the spin to the oscillator. Although the photonic qubit is not yet encoded in motion during reflection, the position dependence of the reflection amplitudes can modify the motional state and establish correlations between the spin and the oscillator. The sideband pulse thus acts on a joint spin–motion state that depends on the preceding optical interaction. We therefore derive the photon-to-motion transfer map retaining the full spatial dependence of the reflection amplitudes and examine under which approximation the optical and motional transfer steps can be treated independently.

We take the initial photon state to be $\rho_p$, prepare the spin in $|+\rangle_s$, and assume that the two motional modes are initially in thermal states. We denote the thermal state of the mode into which the qubit will be transferred by $\rho_m$ and assume that all four degrees of freedom are initially uncorrelated. To account for the correlations established during reflection, we retain the joint state of the photon, spin and the motional mode involved in the transfer, tracing over only the unencoded mode. For a photon–spin matrix element $|p, s\rangle \langle p', s'|$, reflection transforms the accompanying motional operator $O$ into $K_{ps}(\xi) O K^\dagger_{p's'}(\xi)$, where the reflection operators are defined as in Sec. SII.1. Averaging over the position distribution of the unencoded mode, we thus define

$$\mathcal{R}^{\text{mot}}_{ps,p's'}(O) = \left\langle K_{ps}(\xi) O K^\dagger_{p's'}(\xi) \right\rangle_\xi . \tag{S10}$$

Unlike the scalar coefficients $G_{ps,p's'}$ in Eq. (S5), which describe reflection after tracing over the atomic motion, these maps retain the motional operator associated with each photon–spin matrix element.

To complete the transfer of the photonic qubit to the spin, we measure the reflected photon in the $|\pm\rangle_p$ basis. We label the two measurement outcomes by $j = \pm 1$ and denote the corresponding photon states by $|j\rangle_p = |\pm\rangle_p$. We accept both measurement outcomes and apply an outcome-dependent spin rotation to compensate for their different effects on the transferred qubit. The corresponding spin operations are $C_+ = H_s$ and $C_- = Z_s H_s$ [17], where $H_s$ and $Z_s$ are the Hadamard and Pauli $Z$ gates in the basis $(|\downarrow\rangle, |\uparrow\rangle)$. Assuming ideal spin preparation and rotations, we obtain the unnormalized joint spin–motion state associated with the photon measurement outcome $j$,

$$\begin{aligned} \widetilde{\rho}_{sm|j} = \tfrac{1}{2} &\sum_{p,p',s,s'} (\rho_p)_{pp'} \langle j|p\rangle \langle p'|j\rangle \\ &\times (C_j |s\rangle \langle s'| C_j^\dagger) \otimes \mathcal{R}^{\text{mot}}_{ps,p's'}(\rho_m). \end{aligned}$$

The factor $1/2$ originates from the initial spin state $|+\rangle_s$, while the photon projection and subsequent spin rotation are accounted for by the overlaps $\langle j|p\rangle$ and the operators $C_j$, respectively. The trace of $\widetilde{\rho}_{sm|j}$ gives the joint probability of reflection and photon measurement outcome $j$. By retaining these unnormalized states, we can subsequently combine the two outcomes with their respective probabilities after the spin-to-motion transfer.

The sideband pulse is intended to transfer a spin qubit encoded in $|\downarrow\rangle_s$ and $|\uparrow\rangle_s$ to a motional qubit encoded in $|0\rangle_m$ and $|1\rangle_m$, respectively. During this transfer, however, the pulse can introduce an additional relative phase between the two logical states. We calibrate the phase correction independently of the optical transfer by considering a spin initially uncorrelated with the oscillator. For this calibration, we use the same initial thermal motional state $\rho_m$ as in the full transfer protocol. We describe a sideband pulse of duration $t$ by the propagator $U = \exp(-i H_{\text{sb}} t/\hbar)$, where the Hamiltonian $H_{\text{sb}}$ is given in Eq. (S27). Applying this propagator to the spin and oscillator and then tracing over the spin defines the spin-to-motion transfer map

$$\mathcal{S}(O) = \text{Tr}_s[U(O \otimes \rho_m)U^\dagger], \tag{S11}$$

where $O$ is an operator acting on the spin.

Ideally, the transfer maps the spin coherence $|\downarrow\rangle \langle\uparrow|$ onto the motional coherence $|0\rangle \langle 1|$. For the actual pulse, the transfer of this coherence is characterized by the matrix element

$$z_{\mathcal{S}} = \langle 0| \mathcal{S}(|\downarrow\rangle \langle\uparrow|) |1\rangle .$$

To compensate the phase $\arg z_{\mathcal{S}}$, we apply a relative phase rotation to the spin before the sideband pulse. The combined propagator is then

$$U_c = U[(|\downarrow\rangle \langle\downarrow| + e^{i \arg z_{\mathcal{S}}} |\uparrow\rangle \langle\uparrow|) \otimes \mathbb{I}_m],$$

so that the coefficient of the desired coherence transfer becomes real and nonnegative, $e^{-i \arg z_{\mathcal{S}}} z_{\mathcal{S}} = |z_{\mathcal{S}}|$. For fixed pulse parameters and initial thermal occupation, we thus obtain a single phase correction independent of the photonic input state and the photon measurement outcome.

Having calibrated the phase correction independently of the optical transfer, we now apply the combined propagator $U_c$ to the joint spin–motion state $\widetilde{\rho}_{sm|j}$ obtained after the photon measurement and the corresponding spin correction. Tracing over the spin and summing over both photon measurement outcomes gives the unnormalized motional output $A(\rho_p)$. This output accounts for imperfections of the optical interaction and the coherent evolution under the sideband Hamiltonian, but does not yet include noise during the pulse.

To account for additional imperfections during the sideband pulse, we adopt a phenomenological noise model in which randomizing events occur at a constant effective rate $\Gamma_{\mathrm{err}}$. We assume that, whenever such an event occurs, the final motional state is replaced by the maximally mixed state $P_m/2$ within the logical subspace, irrespective of the input qubit. The probability of at least one randomizing event during a pulse of duration $t$ is then $q = 1 - e^{-\Gamma_{\mathrm{err}} t}$. Combining the outputs obtained with and without a randomizing event, we obtain the unnormalized photon-to-motion transfer map

$$
\begin{aligned}
A(\rho_p) &= \sum_{j=\pm 1} \mathrm{Tr}_s[U_c \widetilde{\rho}_{sm|j} U_c^\dagger], \\
\mathcal{W}(\rho_p) &= (1-q)A(\rho_p) + q\,\mathrm{Tr}[A(\rho_p)]P_m/2.
\end{aligned}
\tag{S12}
$$

The factor $\mathrm{Tr}[A(\rho_p)]$ ensures that randomizing the motional state leaves the reflection probability unchanged, so that $\mathrm{Tr}[\mathcal{W}(\rho_p)] = \mathrm{Tr}[A(\rho_p)]$.

The weak spatial variation of the cavity field along the transverse axis, discussed in Sec. SII.2, suggests that the photon-to-motion transfer can be described by a simpler map. For the calculations in Fig. 3 of the Letter, we neglect this variation by evaluating the reflection amplitudes at $x = 0$. In this approximation, the reflection operators $K_{ps}(\xi)$ no longer depend on the position operator of the transverse mode and act on this mode as scalar multiples of the identity. Consequently, the maps in Eq. (S10) reduce to

$$
\mathcal{R}^{\mathrm{mot}}_{ps,p's'}(O) = G_{ps,p's'} O,
$$

where $G_{ps,p's'}$ are the coefficients obtained by averaging over the axial motion in Eq. (S5). Reflection therefore neither modifies the state $\rho_m$ of the transverse mode nor establishes correlations between this mode and the photon–spin system.

After the photon measurement and the corresponding spin correction, the joint state thus factorizes as

$$
\widetilde{\rho}_{sm|j} = \widetilde{\rho}_{s|j} \otimes \rho_m, \qquad \widetilde{\rho}_{s|j} = \mathrm{Tr}_m\, \widetilde{\rho}_{sm|j}.
$$

Summing over the two photon measurement outcomes defines the unnormalized photon-to-spin transfer map

$$
\mathcal{O}(\rho_p) = \sum_{j=\pm 1} \widetilde{\rho}_{s|j}.
$$

Since the transverse mode remains in its initial state $\rho_m$, we can describe the subsequent spin-to-motion transfer independently of the optical interaction. Including both the calibrated phase correction and the phenomenological pulse noise, we define the spin-to-motion transfer map

$$
\begin{aligned}
\mathcal{S}_\Gamma(O) = {} & (1-q)\,\mathrm{Tr}_s[U_c(O \otimes \rho_m)U_c^\dagger] \\
& + q\,\mathrm{Tr}(O)P_m/2.
\end{aligned}
\tag{S13}
$$

The complete photon-to-motion transfer map in Eq. (S12) therefore reduces to the composition

$$
\mathcal{W} = \mathcal{S}_\Gamma \circ \mathcal{O}.
$$

Within this approximation, the initial occupation of the transverse mode affects only the spin-to-motion transfer, while the axial motion affects only the optical transfer to the spin.

### SII.4. Conditional fidelity of qubit transfer

To assess the accuracy of the factorized description of photon-to-motion transfer, we calculate the transfer fidelity using both the factorized map and the full map in Eq. (S12), which retains the transverse variation of the cavity field. Imperfections of the optical interaction can already distort the qubit transferred to the spin, before the sideband pulse is applied. To characterize these imperfections separately, we also evaluate the fidelity of photon-to-spin transfer. For both transfer processes, we use the same definition of fidelity, averaged over photonic input states and conditioned on successful reflection.

To describe both transfer processes within the same notation, we denote the transfer map by $\mathcal{E}$, taking $\mathcal{E} = \mathcal{O}$ for photon-to-spin transfer and $\mathcal{E} = \mathcal{W}$ for photon-to-motion transfer. In both cases, the input qubit is encoded in the photon polarization basis $(|i_0\rangle, |i_1\rangle) = (|\mathrm{R}\rangle, |\mathrm{L}\rangle)$. The corresponding logical basis of the output qubit is $(|v_0\rangle, |v_1\rangle) = (|{\downarrow}\rangle, |{\uparrow}\rangle)$ for photon-to-spin transfer and $(|v_0\rangle, |v_1\rangle) = (|0\rangle, |1\rangle)$ for photon-to-motion transfer. The transfer can introduce a systematic relative phase between the two logical states, which can be compensated by a fixed phase rotation of the output qubit. To allow for such a correction in the fidelity calculation, we associate each input state $|\psi\rangle = c_0 |i_0\rangle + c_1 |i_1\rangle$ with the target state

$$
|\psi_\phi\rangle = c_0 |v_0\rangle + e^{i\phi} c_1 |v_1\rangle.
$$

We use a single value of $\phi$ for all input states, corresponding to a phase correction that does not require knowledge of the input qubit.

We consider photonic input states uniformly distributed over the Bloch sphere. For a given input $|\psi\rangle$, the probability of successful reflection is

$$
p_r(\psi) = \mathrm{Tr}[\mathcal{E}(|\psi\rangle\langle\psi|)].
$$

Input states with a higher reflection probability therefore contribute more strongly to the ensemble of transferred qubits conditioned on reflection. For an input with nonzero reflection probability, the conditional fidelity is

$$\mathcal{F}_\phi(\psi) = \frac{\langle\psi_\phi|\,\mathcal{E}(|\psi\rangle\langle\psi|)\,|\psi_\phi\rangle}{p_r(\psi)}.$$

To obtain the average fidelity of the transferred qubits, we weight each conditional fidelity by the corresponding reflection probability. Denoting the normalized uniform measure over the Bloch sphere by $\mathrm{d}\psi$ and optimizing over the common phase $\phi$, we obtain

$$\overline{\mathcal{F}} = \max_\phi \frac{\int \mathrm{d}\psi\, \langle\psi_\phi|\,\mathcal{E}(|\psi\rangle\langle\psi|)\,|\psi_\phi\rangle}{\int \mathrm{d}\psi\, \operatorname{Tr}\mathcal{E}(|\psi\rangle\langle\psi|)}.$$

By linearity, the action of the transfer map on any photonic input state is determined by the four output operators

$$E_{ab} = \mathcal{E}(|i_a\rangle\langle i_b|), \qquad a, b = 0, 1.$$

Since the average input state is the maximally mixed qubit state, the unnormalized average output state is $M/2$, where $M = E_{00} + E_{11}$. For an input $|\psi\rangle = c_0\,|i_0\rangle + c_1\,|i_1\rangle$, the unnormalized output is

$$\mathcal{E}(|\psi\rangle\langle\psi|) = \sum_{a,b=0}^{1} c_a c_b^* E_{ab}.$$

When we substitute this expression into the overlap with $|\psi_\phi\rangle$ and average over the relative phase of $c_0$ and $c_1$, all terms that depend on this input phase vanish. The remaining terms involve the moments $\langle|c_a|^4\rangle = 1/3$ and $\langle|c_0 c_1|^2\rangle = 1/6$ of the uniform Bloch-sphere distribution. Since reflection can be successful even when the final state lies outside the logical subspace, we introduce the projector $P = \sum_{a=0}^{1} |v_a\rangle\langle v_a|$ onto the target subspace. Using these moments and maximizing the fidelity over $\phi$, we obtain [18, 19]

$$\begin{aligned}
T &= \operatorname{Tr} M, \qquad W = \operatorname{Tr}(PM), \\
Q &= \sum_{a=0}^{1} \langle v_a|\,E_{aa}\,|v_a\rangle + 2|\,\langle v_0|\,E_{01}\,|v_1\rangle\,|, \\
\overline{\mathcal{F}} &= \frac{W + Q}{3T}, \qquad p_r = \frac{T}{2},
\end{aligned} \tag{S14}$$

where $p_r = T/2$ is the probability of reflection averaged over uniformly distributed photonic input states, irrespective of the final state of the spin or oscillator.

Averaged over the same inputs, $W/2$ is the joint probability of reflection and finding the output in the target subspace. The ratio $W/T$ thus gives the probability of finding the output in this subspace conditioned on reflection. For photon-to-motion transfer, $1 - W/T$ therefore gives the average leakage probability conditioned on reflection. For photon-to-spin transfer, the target subspace spans the entire spin Hilbert space of our model and hence $W = T$. The quantity $Q$ accounts for the transfer of the logical populations and coherences: its first two terms describe the transfer of each input basis state to its corresponding target state, while the last term measures the transfer of coherence between them. The modulus in $Q$ results from maximizing the coherence contribution $2\mathrm{Re}[e^{i\phi}\,\langle v_0|\,E_{01}\,|v_1\rangle]$ over the common phase $\phi$. For photon-to-motion transfer, this optimization compensates the relative phase of the complete transfer operation that remains after the independent phase calibration of the sideband pulse in $U_c$.

A high conditional transfer fidelity does not necessarily imply a high probability of reflection. To identify the regions where both quantities are large, we superimpose contours of the average reflection probability $p_r$ on the maps of the photon-to-motion transfer infidelity $1 - \overline{\mathcal{F}}_{\mathrm{W}}$ in Fig. 3 of the Letter. In both panels, we use the factorized transfer map $\mathcal{W} = \mathcal{S}_\Gamma \circ \mathcal{O}$, neglecting the transverse variation of the cavity field. In panel (a), we examine the dependence on the cavity parameters by varying the cooperativity $C$ and escape efficiency $\chi$ at a fixed initial transverse occupation $\bar{n}_x = 0.02$. In panel (b), we instead examine the effect of imperfect motional cooling by varying $C$ and $\bar{n}_x$ at a fixed escape efficiency $\chi = 0.85$. Unless varied, the parameters are taken from Table S1. Within the factorized description, the initial transverse occupation affects only the spin-to-motion transfer. Since the corresponding map $\mathcal{S}_\Gamma$ preserves the trace, imperfect transverse cooling can reduce the transfer fidelity without affecting the reflection probability. The contours of $p_r$ in panel (b) are therefore independent of $\bar{n}_x$.

We assess the accuracy of the factorized description at the parameter point common to both panels of Fig. 3, corresponding to $C = 2.0$, $\chi = 0.85$, and $\bar{n}_x = 0.02$, with the remaining parameters given in Table S1. At this point, the factorized map gives a transfer fidelity of $\overline{\mathcal{F}}_{\mathrm{W}}^{\mathrm{fact}} \simeq 0.98943$ and an average reflection probability of $p_r \simeq 0.47594$. We then evaluate the full transfer map in Eq. (S12), which accounts for the modification of the transverse motional state during reflection and the resulting spin–motion correlations. Keeping the pulse parameters and initial motional states unchanged, we obtain the difference between the two transfer fidelities,

$$\overline{\mathcal{F}}_{\mathrm{W}}^{\mathrm{full}} - \overline{\mathcal{F}}_{\mathrm{W}}^{\mathrm{fact}} \simeq -9.64 \times 10^{-9}. \tag{S15}$$

The correction to the fidelity due to the transverse field variation is thus approximately six orders of magnitude smaller than the overall transfer infidelity. For these parameters, we can therefore describe the optical and motional transfer steps independently without appreciably affecting the calculated fidelity.

Having established the advantage of transverse encoding for preserving a stored motional qubit, we now examine whether the choice of encoding axis also affects the fidelity of the initial photon-to-motion transfer. At the design point in Table S1, however, the transverse and axial modes differ in both their trap frequencies and initial thermal occupations. To isolate the effect of the encoding axis, we therefore take equal trap frequencies, $\omega_x/(2\pi) = \omega_y/(2\pi) = 100$ kHz, and equal initial mean occupations, $\bar{n}_x = \bar{n}_y = 0.02$. For the spin-to-motion transfer, we use the same calibrated sideband pulse for both encoding axes, with drive Lamb–Dicke parameter $\eta_{\mathrm{dr}} = 0.187$ and pulse-error rate $\Gamma_{\mathrm{err}} = 10\ \mathrm{s}^{-1}$. The resulting photon-to-motion transfer fidelities are

$$\overline{\mathcal{F}}_{\mathrm{W}}^{(x)} = 0.98942, \qquad \overline{\mathcal{F}}_{\mathrm{W}}^{(y)} = 0.98944.$$

Despite the much stronger spatial variation of the cavity field along the axial direction, the initial transfer fidelities are nearly identical for the two encodings. For the parameters considered here, the transfer infidelity is dominated by the imperfections of the spin-to-motion transfer, particularly those arising from the nonzero initial motional occupation (Sec. SV). The principal advantage of transverse encoding thus lies not in the fidelity of the initial transfer, but in the preservation of the stored motional qubit during subsequent cavity reflections [Fig. S1].

## SIII. EFFECTS OF PHOTON BANDWIDTH AND ATOMIC MOTION DURING REFLECTION

In the preceding sections, we evaluated the reflection amplitudes at the photon carrier frequency and neglected the evolution of the atomic position during reflection. In this section, we examine the validity of these two approximations by calculating the fidelity of the photon–motion Bell pair generated in the protocol of Fig. 2(b) of the Letter. We also examine whether the advantage of transverse encoding for preserving a stored motional qubit persists at finite photon bandwidth.

The two approximations impose competing requirements on the duration of the photon pulse. For a sufficiently long pulse, the photon spectrum is narrow and the reflection amplitudes vary little over its bandwidth. At the same time, however, the atomic position may change appreciably during the interaction with the photon. Shortening the pulse reduces the evolution of the atomic position during reflection, but increases the range of frequencies over which the reflection amplitudes are sampled. For a transform-limited photon with a Gaussian temporal envelope, the standard deviations $\sigma_t$ and $\sigma_\omega$ of the temporal and spectral intensity distributions, respectively, satisfy

$$\sigma_t \sigma_\omega = \frac{1}{2}.$$

The frozen-atom approximation is expected to hold when the photon pulse is short on the motional timescales, $\omega_j \sigma_t \ll 1$ for $j = x, y$. The monochromatic approximation, in turn, is justified when the photon bandwidth is small compared with the angular-frequency scale $\Delta_{\mathrm{refl}}$ over which the complex reflection amplitudes vary appreciably. Using the relation between $\sigma_t$ and $\sigma_\omega$, we obtain the regime

$$\max(\omega_x, \omega_y) \ll \sigma_\omega \ll \Delta_{\mathrm{refl}},$$

in which both approximations are expected to be valid.

We investigate the effects of finite photon bandwidth and motional evolution in two steps. In both calculations, we neglect the transverse variation of the cavity field, as in the factorized description derived in Sec. SII.3. First, we retain the frequency dependence of the reflection amplitudes but neglect the evolution of the atomic position during scattering. As in Sec. SI, we account for the initial motional state by averaging over its position distribution. In the second calculation, we also account for the evolution of the axial motional mode during scattering, allowing for the exchange of energy between the photon and the oscillator. We use the same spin-to-motion transfer map in both calculations, so the two descriptions differ only in the matrix $G$ governing the photon–spin state after reflection [Eq. (S5)]. Comparing the resulting Bell fidelities thus allows us to isolate the effect of axial motional evolution during reflection [Fig. S2].

Unlike in the photon-to-motion transfer protocol of Sec. SII, here we retain the photon after reflection rather than measure its polarization. The objective is to generate entanglement between the photon and the transverse motional mode by first entangling the photon with the spin and then transferring the spin state to motion. We prepare the photon and spin in $|+\rangle_p |+\rangle_s$, with both motional modes initially in independent thermal states. Reflection transforms the photon–spin state according to the matrix $G$, after which we apply the spin-to-motion transfer map $\mathcal{S}_\Gamma$ of Eq. (S13) to the spin. The resulting unnormalized photon–motion state is

$$\widetilde{\rho}_{\mathrm{pm}} = \tfrac{1}{4} \sum_{p,p',s,s'} G_{ps,p's'} \, |p\rangle \langle p'| \otimes \mathcal{S}_\Gamma(|s\rangle \langle s'|). \tag{S16}$$

Its trace gives the probability of reflection for the chosen initial photon–spin state.

An ideal photon–spin controlled-phase gate acting on $|+\rangle_p |+\rangle_s$ produces the entangled state

$$|B_{\mathrm{ps}}\rangle = \frac{|\mathrm{R}\rangle_p |+\rangle_s + |\mathrm{L}\rangle_p |-\rangle_s}{\sqrt{2}}.$$

A perfect spin-to-motion transfer maps $|\downarrow\rangle_s$ and $|\uparrow\rangle_s$ onto $|0\rangle_m$ and $|1\rangle_m$, respectively, and hence maps $|\pm\rangle_s$ onto $|\pm\rangle_m = (|0\rangle_m \pm |1\rangle_m)/\sqrt{2}$. The corresponding target photon–motion Bell state is

$$|B_{\mathrm{pm}}\rangle = \frac{|u\rangle + |v\rangle}{\sqrt{2}}, \qquad \begin{aligned} |u\rangle &= |\mathrm{R}\rangle_p |+\rangle_m, \\ |v\rangle &= |\mathrm{L}\rangle_p |-\rangle_m. \end{aligned}$$

As in the fidelity calculation of Sec. SII.4, we allow for a fixed phase correction to compensate a systematic relative phase between the two components of the target state. Here the correction is a relative phase rotation of the photon polarization. Denoting the target state with an adjustable relative phase by $|B_{\mathrm{pm}}(\phi)\rangle = (|u\rangle + e^{i\phi} |v\rangle)/\sqrt{2}$, we define the photon–motion Bell fidelity conditioned on reflection as

$$\mathcal{F}_{\mathrm{pm}} = \max_{\phi} \frac{\langle B_{\mathrm{pm}}(\phi)| \, \widetilde{\rho}_{\mathrm{pm}} \, |B_{\mathrm{pm}}(\phi)\rangle}{\mathrm{Tr}\, \widetilde{\rho}_{\mathrm{pm}}}.$$

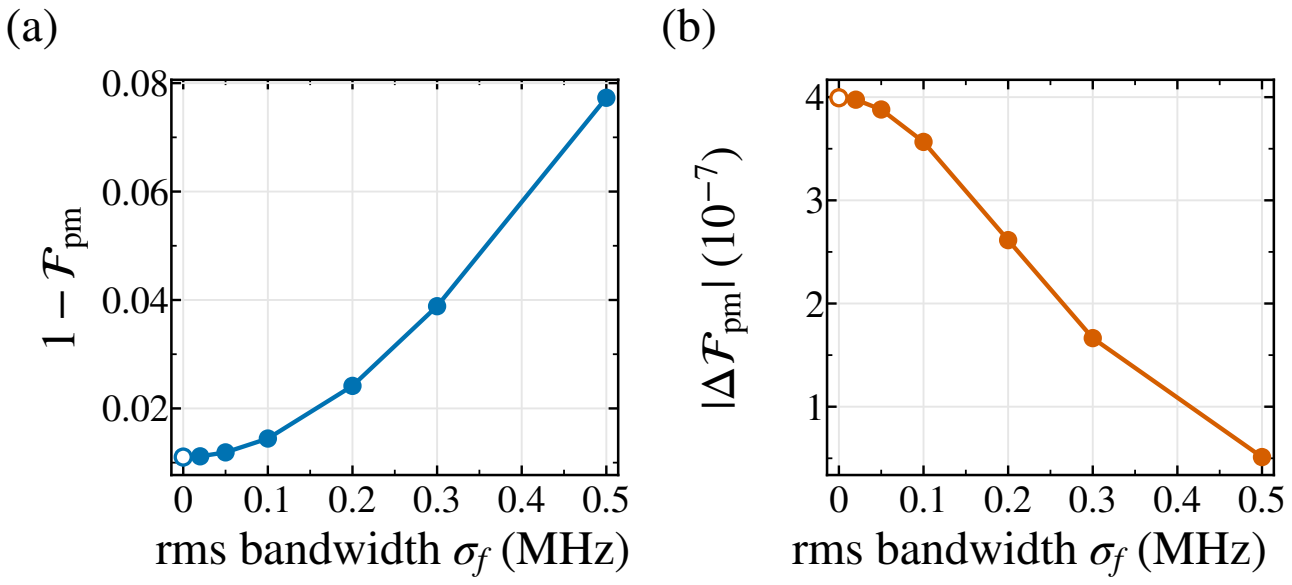

Fig. S2. *Effects of photon bandwidth and axial motional evolution on photon–motion entanglement.* (a) Conditional photon–motion Bell infidelity $1 - \mathcal{F}_{\text{pm}}$ as a function of the rms photon bandwidth $\sigma_f$, accounting for the initial atomic position distribution but neglecting motional evolution during reflection. (b) Absolute correction to the fidelity in (a) when axial motional evolution during reflection is included, $|\Delta\mathcal{F}_{\text{pm}}| = |\mathcal{F}_{\text{pm}}^{\text{dyn}} - \mathcal{F}_{\text{pm}}^{\text{static}}|$, in units of $10^{-7}$. The open circles at $\sigma_f = 0$ correspond to monochromatic photons at the cavity resonance. Both calculations use the parameters in Table S1, with only the photon bandwidth varied. The calculation including motional evolution assumes identical axial trapping potentials for all electronic states.

Writing $\widetilde{\rho}_{ab} = \langle a| \widetilde{\rho}_{\text{pm}} |b\rangle$ for $a, b = u, v$ and maximizing over $\phi$, we obtain

$$\mathcal{F}_{\text{pm}} = \frac{\widetilde{\rho}_{uu} + \widetilde{\rho}_{vv} + 2|\widetilde{\rho}_{uv}|}{2 \operatorname{Tr} \widetilde{\rho}_{\text{pm}}}. \tag{S17}$$

The fidelity thus depends on both the populations of the two target components and the coherence between them. The polarization rotation is independent of the photon frequency and therefore cannot compensate variations of the relative phase across the photon spectrum. Such variations can reduce the coherence $|\widetilde{\rho}_{uv}|$ after tracing over frequency, even when its remaining phase is compensated by the polarization rotation. To characterize the entanglement generated by reflection independently of the subsequent spin-to-motion transfer, we also calculate the photon–spin Bell fidelity $\mathcal{F}_{\text{ps}}$. We obtain it using the same procedure, replacing $\mathcal{S}_\Gamma$ by the identity map in Eq. (S16) and using $|B_{\text{ps}}\rangle$ as the target Bell state.

### SIII.1. Finite photon bandwidth in the frozen-atom approximation

We first extend the description of reflection in Sec. SI to photons with finite bandwidth, while retaining the frozen-atom approximation. Even at a fixed atomic position, the reflection amplitudes of the four photon–spin components vary with photon frequency. The reflected wave packets can therefore differ in their spectral amplitudes or phases, correlating the photon frequency with the polarization and the atomic spin. We consider a photon with a Gaussian frequency distribution centered on the cavity resonance and denote its spectral amplitude by $f_c(\nu)$, where $\nu = \omega - \omega_c$. Its normalized spectral density is

$$|f_c(\nu)|^2 = \frac{e^{-\nu^2/(2\sigma_\omega^2)}}{\sqrt{2\pi}\,\sigma_\omega}, \qquad \sigma_f = \frac{\sigma_\omega}{2\pi}. \tag{S18}$$

Here $\sigma_f$ is the rms bandwidth in ordinary frequency units used in Fig. S2.

For a given axial position $Y$, reflection multiplies each spectral component $f_c(\nu)$ of the photon by the amplitude $r_i(\omega_c + \nu, Y)$ associated with the photon–spin component $i$. Since different frequency components are orthogonal, tracing over the photon frequency retains only products of reflection amplitudes evaluated at the same detuning $\nu$. Similarly, within the frozen-atom approximation, reflection is diagonal in the atomic position basis. Tracing over the axial motion thus retains products of reflection amplitudes evaluated at the same position, as in Eq. (S5). Averaging these products over both the initial axial position distribution and the photon spectrum, we obtain the reflection matrix

$$G_{ij}^{\text{static}} = \int \mathrm{d}\nu\, |f_c(\nu)|^2 \langle r_i(\omega_c + \nu, Y) r_j^*(\omega_c + \nu, Y) \rangle_y. \tag{S19}$$

The amplitudes are evaluated using Eq. (S3) at $x = 0$, neglecting the transverse variation of the cavity field. Since the cavity is tuned to the resonant atomic transition, the detunings entering the reflection amplitudes are $\Delta_c = \Delta_a = -\nu$. In the monochromatic limit $\sigma_\omega \to 0$, Eq. (S19) reduces to the reflection matrix in Eq. (S5). Substituting $G^{\text{static}}$ into Eq. (S16), we calculate the photon–motion Bell fidelity from Eq. (S17), retaining the frequency dependence of reflection but neglecting motional evolution during scattering.

### SIII.2. Reflection including axial motional evolution

We now extend the scattering description to account for the evolution of the axial oscillator during reflection. In the frozen-atom approximation, reflection preserves the photon frequency. Accounting for the motional evolution, however, allows the photon to exchange energy with the axial oscillator through the position-dependent atom–cavity coupling. Consider an incident photon with detuning $\nu$ from the cavity resonance and the axial oscillator initially in the Fock state $|n\rangle$. If reflection leaves the oscillator in $|m\rangle$, energy conservation determines the outgoing photon detuning as

$$\nu_{\text{out}} = \nu + (n - m)\omega_y.$$

Reflection is therefore elastic for $m = n$ and inelastic otherwise. Although energy can be exchanged between the photon and the oscillator, their total energy is conserved. We therefore formulate the scattering problem at fixed total energy,

$$E = \nu + n\omega_y = \nu_{\text{out}} + m\omega_y,$$

where $E$ is expressed in angular-frequency units relative to a resonant cavity photon and the motional ground state. At a given $E$, reflection can thus connect different motional states, and we describe it by an operator acting on the axial oscillator rather than by a scalar amplitude evaluated at a fixed atomic position.

To construct the reflection operator at fixed total energy $E$, we first determine the detunings of the intermediate states in which the excitation resides either in the cavity or in the atom. We assume identical axial trapping potentials for both spin states and both excited hyperfine manifolds, so that the same motional eigenbasis can be used throughout the scattering process. For an incident photon with detuning $\nu$ and the oscillator initially in $|n\rangle$, the cavity and resonant atomic detunings in an intermediate motional state $|\ell\rangle$ become

$$\ell\omega_y - E = -\nu + (\ell - n)\omega_y.$$

The detuning of the lower excited hyperfine manifold contains the additional shift $-\delta_{\mathrm{hf}}$. Replacing the intermediate occupation number $\ell$ by the axial number operator $N_y = a_y^\dagger a_y$, we generalize the scalar inverse responses of Sec. SI to operators acting on the motional Hilbert space. The inverse responses of the cavity, the resonant atomic transition and the lower excited hyperfine manifold are, respectively [16],

$$\begin{aligned}
D_c(E) &= \kappa + i(\omega_y N_y - E), \\
D_e(E) &= \gamma + i(\omega_y N_y - E), \\
D_e'(E) &= D_e(E) - i\delta_{\mathrm{hf}}.
\end{aligned} \tag{S20}$$

The position dependence of the atom–cavity coupling enters through the standing-wave operator $d_y = \cos[\eta_y(a_y + a_y^\dagger)]$. Both absorption of a cavity photon by the atom and its subsequent emission into the cavity can change the motional occupation. The atomic response between these two processes must therefore be evaluated for the intermediate motional state, leading to the operator product $d_y D_e^{-1}(E) d_y$ for the resonant transition. Explicitly, the matrix elements of this product are

$$\langle m| \, d_y D_e^{-1}(E) d_y \, |n\rangle = \sum_{\ell} \frac{\langle m| \, d_y \, |\ell\rangle \, \langle \ell| \, d_y \, |n\rangle}{\gamma + i(\ell\omega_y - E)}.$$

We can now eliminate the atomic excitation amplitudes following the same procedure as in Eq. (S2), with the cavity and atomic amplitudes interpreted as vectors in the motional Hilbert space. For a single resonant transition, the relation $\sigma = -ig D_e^{-1}(E) d_y c$ gives the contribution $g^2 d_y D_e^{-1}(E) d_y$ to the inverse cavity response. As in Eq. (S4), we sum the contributions of both excited hyperfine levels with their respective coupling strengths and detunings. This gives the susceptibilities and, through the input–output relation, the reflection operator $\mathsf{r}_i(E)$,

$$\begin{aligned}
\Sigma_{\mathrm{L}\uparrow}(E) &= g^2 d_y D_e^{-1} d_y + \tfrac{1}{2} g^2 d_y {D_e'}^{-1} d_y, \\
\Sigma_{\mathrm{R}\uparrow}(E) &= \tfrac{3}{2} g^2 d_y {D_e'}^{-1} d_y, \\
\mathsf{r}_i(E) &= \mathbb{I} - 2\kappa_{\mathrm{ex}}[D_c(E) + \Sigma_i(E)]^{-1}.
\end{aligned} \tag{S21}$$

For the two photon polarizations with the spin in $|\downarrow\rangle_s$, the atom remains uncoupled from the cavity field and hence $\Sigma_i(E) = 0$, as in the static description. Neglecting the intermediate motional energy shifts $(\ell - n)\omega_y$ reduces the inverse response operators to scalar multiples of the identity. The two factors of $d_y$ in each susceptibility then combine into $d_y^2$, recovering the position-dependent reflection amplitudes used in Eq. (S19).

Having obtained the reflection operators $\mathsf{r}_i(E)$, we now construct the matrix $G$ governing the reduced photon–spin state after tracing over the axial motion and photon frequency. For an incident photon of detuning $\nu$ and an initial axial Fock state $|n\rangle$, the scattering amplitude in the photon–spin component $i$ for a transition to $|m\rangle$ is

$$\mathsf{r}_{i,mn}(E) = \langle m| \, \mathsf{r}_i(E) \, |n\rangle \, , \qquad E = \nu + n\omega_y.$$

Since the initial thermal state is diagonal in the motional Fock basis, we can evaluate the contribution from each initial level $n$ independently. Tracing over the axial motion and photon frequency retains only products of scattering amplitudes leading to the same final motional level $m$ and outgoing photon frequency. For fixed $n$ and $m$, energy conservation relates the outgoing and incident detunings through $\nu_{\mathrm{out}} = \nu + (n - m)\omega_y$. Consequently, the two scattering amplitudes contributing to a given photon–spin density matrix element must also correspond to the same incident detuning $\nu$. Summing over the unobserved final motional levels, averaging over the initial thermal populations $p_n^{(y)} = \bar{n}_y^n/(1 + \bar{n}_y)^{n+1}$ and integrating over the incident photon spectrum, we obtain

$$G_{ij}^{\mathrm{dyn}} = \sum_{n,m} p_n^{(y)} \int \mathrm{d}\nu \, |f_c(\nu)|^2 \mathsf{r}_{i,mn}(E) \mathsf{r}_{j,mn}^*(E). \tag{S22}$$

We can now assess the accuracy of the frozen-atom approximation by comparing the Bell fidelities obtained from $G^{\mathrm{static}}$ and $G^{\mathrm{dyn}}$. For a photon bandwidth of $\sigma_f = 0.10$ MHz, the corresponding duration $\sigma_t = 0.796$ $\mu$s gives $\omega_y\sigma_t = 0.715$. The condition $\omega_y\sigma_t \ll 1$ discussed at the beginning of Sec. SIII is therefore not well satisfied. Nevertheless, including axial motional evolution during reflection changes the photon–motion Bell fidelity by less than $4 \times 10^{-7}$ throughout the bandwidth range considered [Fig. S2(b)]. By contrast, at $\sigma_f = 0.10$ MHz, the frequency dependence of the reflection amplitudes alone reduces the fidelity by $0.00342$ relative to its value in the monochromatic limit [Fig. S2(a)]. For these parameters, the frozen-atom calculation therefore accounts for nearly the entire reduction in fidelity due to finite photon bandwidth, even for photon durations comparable to the characteristic timescale of axial motional evolution. The weak sensitivity to motional evolution is consistent with the confinement of the atom near a cavity antinode, where the atom–cavity coupling varies only quadratically with displacement to leading order.

### SIII.3. Preservation of a stored motional qubit at finite photon bandwidth

Having examined the generation of photon–motion entanglement at finite bandwidth, we now return to the problem of preserving a previously stored motional qubit during reflection. For monochromatic photons, we found that transverse encoding reduces the conditional identity infidelity by approximately six orders of magnitude at $C = 2.0$ and equal trap frequencies of $100$ kHz [Fig. S1]. We examine whether this advantage persists when both the finite photon bandwidth and the motional evolution during reflection are taken into account. We use the dynamical scattering description derived in Sec. SIII.2, now allowing energy exchange between the photon and the motional mode in which the qubit is encoded. For the unencoded mode, however, we neglect motional evolution during reflection and account for its initial position distribution by averaging over $\xi$, as in Sec. SII.1.

To construct the reflection operator for either encoding axis, we replace $\omega_y N_y$ in the inverse response operators by $\omega_m N_m$, where $N_m$ and $\omega_m$ are the number operator and trap frequency of the encoded mode, respectively. Unlike in Sec. SIII.2, we now retain the spatial variation of the cavity field along both axes. Using the field profile in Eq. (S1), the spatial coupling operators for transverse and axial encoding are, respectively,

$$
\begin{aligned}
d^{(x)}(\xi) &= e^{-x_{\mathrm{zpf}}^2 X^2/w_c^2} \cos(\eta_y \xi), \\
d^{(y)}(\xi) &= e^{-x_{\mathrm{zpf}}^2 \xi^2/w_c^2} \cos(\eta_y Y).
\end{aligned}
$$

Replacing $d_y$ in Eq. (S21) by the corresponding spatial coupling operator gives the reflection operator $\mathsf{r}_i(E;\xi)$ for the chosen encoding axis.

To evaluate the conditional identity fidelity, we must account for both the change of motional occupation and the coherence between the two logical states after tracing over the reflected photon. Although the total scattering energies differ for the two logical states, elastic scattering from either state leaves the photon at its incident detuning $\nu$. The two elastic amplitudes at a given incident frequency therefore contribute coherently to the overlap with the initial motional qubit entangled with the reference. An inelastic transition $n \to \ell \neq n$, by contrast, shifts the photon detuning to $\nu + (n - \ell)\omega_m$ and changes the motional occupation. Such transitions contribute to the reflection probability but not to the overlap with the initial Bell pair. The separation of the conditional identity infidelity into unequal elastic amplitudes and transitions between motional levels, established in Eq. (S8), therefore remains valid. To account for motional evolution and finite photon bandwidth, we evaluate the scattering amplitudes at the appropriate total energies and extend the averaging to the incident photon spectrum,

$$
\begin{gathered}
K_{i,\ell n}(\nu, \xi) = \langle \ell | \, \mathsf{r}_i(\nu + n\omega_m; \xi) \, | n \rangle \, , \\
\langle \cdot \rangle_\xi \longrightarrow \int \mathrm{d}\nu \, |f_c(\nu)|^2 \langle \cdot \rangle_\xi .
\end{gathered}
$$

Both the numerator and denominator of the identity infidelity in Eq. (S8) are averaged over the photon spectrum before taking their ratio.

For a photon bandwidth of $\sigma_f = 0.10$ MHz, assuming identical trapping potentials for all electronic states, we obtain the conditional identity infidelities

$$
1 - \mathcal{F}_{\mathrm{id}}^{(x)} = 8.70 \times 10^{-12}, \qquad 1 - \mathcal{F}_{\mathrm{id}}^{(y)} = 9.47 \times 10^{-6}
$$

for transverse and axial encoding, respectively. The six-orders-of-magnitude suppression of motional disturbance afforded by transverse encoding thus persists when finite photon bandwidth and motional evolution of the encoded mode are taken into account.

## SIV. OPTICAL TRANSFER INFIDELITY DUE TO AMPLITUDE MISMATCH AND AXIAL MOTION

We now seek an analytical understanding of the optical contribution to the photon-to-motion transfer infidelity in Fig. 3(a) of the Letter. An ideal conditional photon–spin gate requires the reflection amplitudes of the coupled and uncoupled components to have equal magnitudes and opposite signs. The low-infidelity region in Fig. 3(a) approximately follows the curve along which this condition is satisfied at the cavity antinode. To understand how the atomic position fluctuations affect this balance, we consider the photon-to-spin transfer independently of the subsequent sideband pulse. For this analytical treatment, we retain only the resonant atomic transition in Eq. (S4) and neglect the transverse variation of the cavity field.

At the carrier frequency, the three uncoupled photon–spin components then reflect with the empty-cavity amplitude $r_0 = 1 - 2\chi$, whereas the coupled component L $\uparrow$ reflects with the position-dependent amplitude

$$
R(Y) = 1 - \frac{2\chi}{1 + 2C \cos^2(\eta_y Y)}.
$$

Both amplitudes are real within this resonant single-transition model. For an atom localized at the antinode ($Y = 0$), the condition $r_0 = -R(0)$ is satisfied when the escape efficiency is

$$
\chi = \frac{2C + 1}{2C + 2}.
$$

Away from the antinode, however, the atom couples less strongly to the cavity field. The atomic position uncertainty therefore gives rise to fluctuations of $R(Y)$ and shifts its mean value away from $R(0)$. To characterize these two effects separately, we introduce the mean and variance of the reflection amplitude over the axial thermal position distribution,

$$
\mu = \langle R(Y) \rangle_y, \qquad v = \langle R(Y)^2 \rangle_y - \mu^2.
$$

To account for the normalization of the state conditioned on reflection, we also introduce the sum of the mean reflection

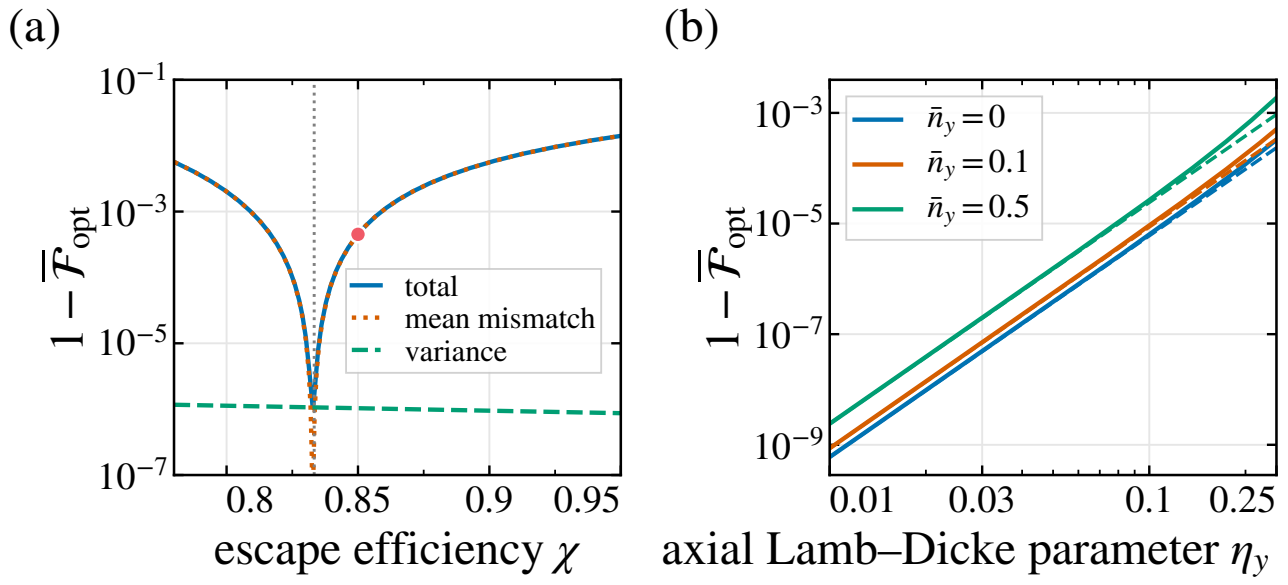

Fig. S3. *Photon-to-spin transfer infidelity due to amplitude mismatch and fluctuations.* (a) Infidelity $1 - \overline{\mathcal{F}}_{\mathrm{opt}}$ and its contributions from the mean amplitude mismatch and variance of the reflection amplitude [Eq. (S24)] as functions of the escape efficiency $\chi$, at $C = 2$, $\eta_y = 0.065$ and $\bar{n}_y = 0.10$. The vertical dotted line marks amplitude matching at the antinode, $r_0 = -R(0)$ ($\chi = 5/6$), while the dot marks the design value $\chi = 0.85$. The mean-mismatch contribution vanishes at $r_0 = -\mu$ and falls below the plotting range near this point, whereas the variance contribution remains finite. (b) Infidelity as a function of the axial Lamb–Dicke parameter $\eta_y$ for $\bar{n}_y = 0, 0.1, 0.5$, at $C = 2$ and $\chi = 5/6$. The solid curves are obtained using the unexpanded reflection amplitudes, while the dashed curves show the leading-order expansion in $\eta_y$ [Eq. (S26)]. Both panels are calculated at the carrier frequency, retaining only the resonant atomic transition.

probabilities of the four photon–spin components,

$$D = 3r_0^2 + \langle R(Y)^2 \rangle_y = 3r_0^2 + \mu^2 + v.$$

For a uniformly distributed photonic input qubit and the spin initially prepared in $|+\rangle_s$, the average reflection probability is $p_r = D/4$.

To determine how the mismatch and fluctuations of the reflection amplitudes affect photon-to-spin transfer, we derive the corresponding transfer operators for the two photon measurement outcomes. Recall from Sec. SII.3 that the photonic qubit is transferred to the spin by measuring the reflected photon and applying a spin rotation conditioned on the measurement outcome. For an incident photon $\alpha |\mathrm{R}\rangle_p + \beta |\mathrm{L}\rangle_p$ and a spin initially in $|+\rangle_s$, perfect amplitude matching, $R(Y) = -r_0$, gives the conditional spin state $\alpha |+\rangle_s \pm \beta |-\rangle_s$ upon detection in the $|\pm\rangle_p$ basis. The subsequent rotations $C_+ = H_s$ and $C_- = Z_s H_s$ convert both conditional states into the desired state $\alpha |\downarrow\rangle_s + \beta |\uparrow\rangle_s$.

When the amplitudes do not match, the spin state associated with the L component of the reflected photon contains both $|+\rangle_s$ and $|-\rangle_s$, with amplitudes proportional to $r_0 + R(Y)$ and $r_0 - R(Y)$, respectively. Projecting the photon onto $|\pm\rangle_p$ and applying the corresponding spin rotations $C_\pm$, we obtain the transfer operators from the photon basis $(\mathrm{R}, \mathrm{L})$ to the spin basis $(\downarrow, \uparrow)$,

$$L_\pm(Y) = \frac{1}{\sqrt{2}} \begin{pmatrix} r_0 & \pm(r_0 + R)/2 \\ 0 & (r_0 - R)/2 \end{pmatrix}, \tag{S23}$$

where $R = R(Y)$.

For an L input, the unwanted $|\downarrow\rangle_s$ component is proportional to the amplitude mismatch $r_0 + R(Y)$ and has opposite signs for the two measurement outcomes. Since the outcomes correspond to distinct photon measurement results, however, we add the conditional spin density operators rather than their state amplitudes. After averaging over the axial position distribution, the unnormalized spin state is therefore

$$\mathcal{O}(\rho_p) = \sum_{j=\pm} \left\langle L_j(Y) \rho_p L_j^\dagger(Y) \right\rangle_y.$$

Consequently, the unwanted amplitudes do not cancel upon summing over the measurement outcomes, and both contribute to the transfer infidelity.

Using the transfer operators $L_\pm(Y)$, we can now determine how the mean amplitude mismatch $r_0 + \mu$ and the fluctuations of $R(Y)$ about $\mu$ contribute to the photon-to-spin transfer infidelity. We evaluate the conditional transfer fidelity using Eq. (S14). Since the two logical spin states span the entire spin Hilbert space, no population can leak outside the target subspace and hence $W = T$. From the transfer operators in Eq. (S23), we obtain

$$T = \sum_{m=\pm} \langle \mathrm{Tr}\left(L_m^\dagger L_m\right) \rangle_y = \frac{D}{2}.$$

The remaining quantity $Q$ in Eq. (S14) depends on the transfer of logical populations and coherences. In particular, the two photon measurement outcomes contribute equally to the transferred coherence,

$$\langle \downarrow | E_{01} | \uparrow \rangle = \frac{r_0(r_0 - \mu)}{2}.$$

For $\chi > 1/2$, as considered in Fig. S3, we have $r_0 < 0$ and $R(Y) \geq r_0$, so this coherence is real and nonnegative. The phase optimization in Eq. (S14) therefore requires no additional relative phase correction.

We can thus express $Q$ in terms of the traces of the transfer operators,

$$\begin{aligned} Q &= \sum_{m=\pm} \langle |\,\mathrm{Tr}\, L_m|^2 \rangle_y \\ &= \frac{1}{4} \langle [3r_0 - R(Y)]^2 \rangle_y \\ &= \frac{(3r_0 - \mu)^2 + v}{4}. \end{aligned}$$

Substituting these expressions for $T$, $W$ and $Q$ into Eq. (S14), we obtain the optical transfer infidelity as the sum of two nonnegative contributions,

$$1 - \overline{\mathcal{F}}_{opt} = \frac{\langle [r_0 + R(Y)]^2 \rangle_y}{2D} = \frac{(r_0 + \mu)^2}{2D} + \frac{v}{2D}. \tag{S24}$$

The first contribution quantifies the deviation from mean amplitude matching, $r_0 = -\mu$, whereas the second quantifies the fluctuations of the coupled-cavity reflection amplitude due to the uncertainty in the atomic position.

The mean-mismatch contribution can be eliminated by adjusting the escape efficiency $\chi$ to satisfy $r_0 = -\mu$. Using the expressions for $r_0$ and $R(Y)$, we find that this condition is satisfied for

$$\chi_{\mathrm{match}} = \left[ 1 + \left\langle \frac{1}{1 + 2C\cos^2(\eta_y Y)} \right\rangle_y \right]^{-1}.$$

At a given $\chi$, averaging over the axial position distribution gives a smaller reflection amplitude $\mu$ than the antinode value $R(0)$. The mean amplitudes therefore match at a lower escape efficiency. For the parameters in Fig. S3(a), we obtain $\chi_{\mathrm{match}} \simeq 0.83277$, slightly below the antinode-matching value $5/6$. Matching the mean reflection amplitudes, however, does not ensure that they match at every atomic position. The fluctuations of the reflection amplitude therefore give rise to a residual transfer infidelity $v/(2D)$ even when the mean-mismatch contribution vanishes.

We now examine how both contributions to the optical transfer infidelity depend on the spatial extent of the atomic wave packet. To isolate the effect of position fluctuations, we choose the cavity parameters such that the reflection amplitudes match for an atom perfectly localized at the antinode, $r_0 + R(0) = 0$. In Fig. S3(b), we therefore keep $C = 2$ and $\chi = 5/6$ fixed and vary the axial Lamb–Dicke parameter $\eta_y$ for different initial thermal occupations. Since the dimensionless axial position $Y$ has variance $s_y = 2\bar{n}_y + 1$, the rms axial position uncertainty is $y_{\mathrm{zpf}}\sqrt{s_y}$. When this uncertainty is small compared with $1/k_y$, i.e., $\eta_y\sqrt{s_y} \ll 1$, we can expand $R(Y)$ about the antinode. Since the atom–cavity coupling is maximal at the antinode, its first derivative with respect to the atomic position vanishes there. Consequently, the leading variation of the reflection amplitude is quadratic in the displacement,

$$\begin{aligned} R(Y) - R(0) &= -a_2\eta_y^2 Y^2 + O(\eta_y^4 Y^4), \\ a_2 &= \frac{4\chi C}{(1 + 2C)^2}. \end{aligned} \tag{S25}$$

Since the optical transfer infidelity in Eq. (S24) depends on the squared amplitude mismatch, this quadratic position dependence gives rise to a quartic dependence of the infidelity on $\eta_y$.

To determine the two contributions to the infidelity separately, we calculate the mean and variance of the quadratic variation of $R(Y)$. For the Gaussian position distribution of a thermal state, the relevant moments are

$$\langle Y^2 \rangle_y = s_y, \qquad \mathrm{Var}_y(Y^2) = 2s_y^2.$$

Using Eq. (S25) and the matching condition $r_0 + R(0) = 0$, we obtain, at fixed $\bar{n}_y$,

$$\begin{aligned} r_0 + \mu &= -a_2\eta_y^2 s_y + O(\eta_y^4), \\ v &= 2a_2^2\eta_y^4 s_y^2 + O(\eta_y^6). \end{aligned}$$

Both the squared mean mismatch $(r_0 + \mu)^2$ and the variance $v$ are thus proportional to $\eta_y^4$ at leading order. For a thermal motional state, the variance contribution is twice as large as the mean-mismatch contribution, reflecting the relation $\mathrm{Var}_y(Y^2) = 2\langle Y^2 \rangle_y^2$.

Since the numerator of Eq. (S24) is already fourth order in $\eta_y$, it suffices to evaluate its denominator at zeroth order, $D = 4r_0^2 + O(\eta_y^2)$. Using also $a_2 = -2r_0/(1 + 2C)$, which follows from the antinode-matching condition, we obtain

$$1 - \overline{\mathcal{F}}_{\mathrm{opt}} = \frac{3\eta_y^4(2\bar{n}_y + 1)^2}{2(1 + 2C)^2} + O(\eta_y^6). \tag{S26}$$

Equation (S26) shows that the optical transfer infidelity scales with the square of the axial position variance. It can therefore be suppressed by either stronger confinement or more efficient cooling, although the zero-point fluctuations give a finite contribution even for $\bar{n}_y = 0$. The dashed curves in Fig. S3(b) show the leading-order result in Eq. (S26), while the solid curves are obtained from Eq. (S24) using the unexpanded reflection amplitudes.

The quartic scaling in Eq. (S26) relies on amplitude matching at the antinode. Away from this condition, the optical transfer infidelity is already nonzero for an atom localized at the antinode. Using the expansion in Eq. (S25), we find that the squared mean mismatch becomes

$$\begin{aligned} (r_0 + \mu)^2 &= [r_0 + R(0)]^2 \\ &\quad - 2[r_0 + R(0)]a_2 s_y \eta_y^2 + O(\eta_y^4). \end{aligned}$$

While the variance of the reflection amplitude remains fourth order in $\eta_y$, the squared mean mismatch and the normalization $D$ now generally contain second-order corrections. The leading motional correction to the optical transfer infidelity can therefore be quadratic rather than quartic in $\eta_y$. Depending on the sign of the mismatch at the antinode, the reduction of the mean coupled-cavity reflection amplitude can either partially compensate or enhance the existing amplitude mismatch.

## SV. FIDELITY AND CALIBRATION OF SPIN-TO-MOTION TRANSFER

Having examined the limitations of the optical interaction, we now investigate those of the subsequent spin-to-motion transfer. The fidelity of this operation depends on both the initial state of the oscillator and the parameters of the sideband pulse. We first examine how a nonzero initial motional occupation limits the fidelity of spin-to-motion transfer. We then address the competing requirements on the sideband pulse: reducing off-resonant excitation requires a weak drive, whereas reducing the accumulation of pulse noise favors a short pulse. On this basis, we develop a procedure for choosing the drive strength, detuning and pulse duration, and examine how the resulting fidelity and duration depend on the trap frequency and pulse-error rate.

Returning to the optical model that includes both excited hyperfine manifolds, we obtain a conditional photon-to-spin transfer infidelity of $1 - \overline{\mathcal{F}}_{\mathrm{opt}} = 4.51 \times 10^{-4}$ at the design point of Fig. 3 of the Letter. Including the subsequent spin-to-motion transfer with the pulse parameters and initial motional occupation in Table S1, we obtain a photon-to-motion transfer infidelity of $1 - \overline{\mathcal{F}}_{\mathrm{W}} = 1.06 \times 10^{-2}$. The infidelity of the complete transfer is thus more than an order of magnitude larger than that of the optical transfer alone. Most of this increase arises from the residual thermal population of excited motional levels, despite the small mean transverse occupation $\bar{n}_x = 0.02$ assumed at the design point.

## SV.1. Spin-to-motion transfer with imperfect cooling

To assess the limitations of spin-to-motion transfer independently of those of the optical interaction, we first establish the fidelity that would be achieved by an ideal mapping of the spin state onto the oscillator. The ideal operation transfers the populations and coherences of the spin qubit to the logical motional states $|0\rangle$ and $|1\rangle$. It is described by the isometry

$$V = |0\rangle \langle\downarrow| + |1\rangle \langle\uparrow| ,$$

which maps any spin operator $O$ onto the oscillator according to $O \mapsto VOV^\dagger$. Since $V^\dagger V = \mathbb{I}_s$, this operation preserves the overlap of the transferred state with the corresponding target state, as well as its normalization. Consequently, an ideal spin-to-motion transfer preserves the conditional fidelity of photon-to-spin transfer for every photonic input state. The optical transfer infidelity $1 - \overline{\mathcal{F}}_{\mathrm{opt}}$ therefore provides the horizontal reference line in Fig. S4(b), corresponding to a transfer that introduces no additional imperfections.

Within the resolved-sideband approximation, a red-sideband $\pi$ pulse calibrated for ground-state motion exchanges the states $|\uparrow, 0\rangle_{sm}$ and $|\downarrow, 1\rangle_{sm}$ while leaving $|\downarrow, 0\rangle_{sm}$ unchanged, up to phases. If the oscillator is initially in $|0\rangle$, the pulse therefore implements, after correcting the relative transfer phase, the transformation

$$(\alpha |\downarrow\rangle_s + \beta |\uparrow\rangle_s) |0\rangle_m \longmapsto |\downarrow\rangle_s (\alpha |0\rangle_m + \beta |1\rangle_m).$$

Tracing over the spin then realizes the isometry $V$ introduced above [20, 21].

If the oscillator initially contains one motional quantum, however, the same pulse transfers $|\downarrow, 1\rangle_{sm}$ to $|\uparrow, 0\rangle_{sm}$, rather than leaving the spin in $|\downarrow\rangle_s$. At the same time, the other spin component, $|\uparrow, 1\rangle_{sm}$, is coupled to $|\downarrow, 2\rangle_{sm}$, allowing population to be transferred outside the logical motional subspace. For a general input spin qubit, the pulse can therefore leave correlations between the spin and motion, in addition to populating motional levels outside the logical subspace. Consequently, a nonzero initial motional occupation limits the transfer fidelity even in the absence of off-resonant excitation and pulse noise.

The preceding argument identifies a limitation of spin-to-motion transfer even within the resolved-sideband approximation. At finite drive strength, however, the laser also couples off resonantly to the carrier and other motional sidebands, introducing additional imperfections even for ground-state motion. To account for these effects, we retain the full position dependence of the laser coupling without restricting the dynamics to the resonant red sideband.

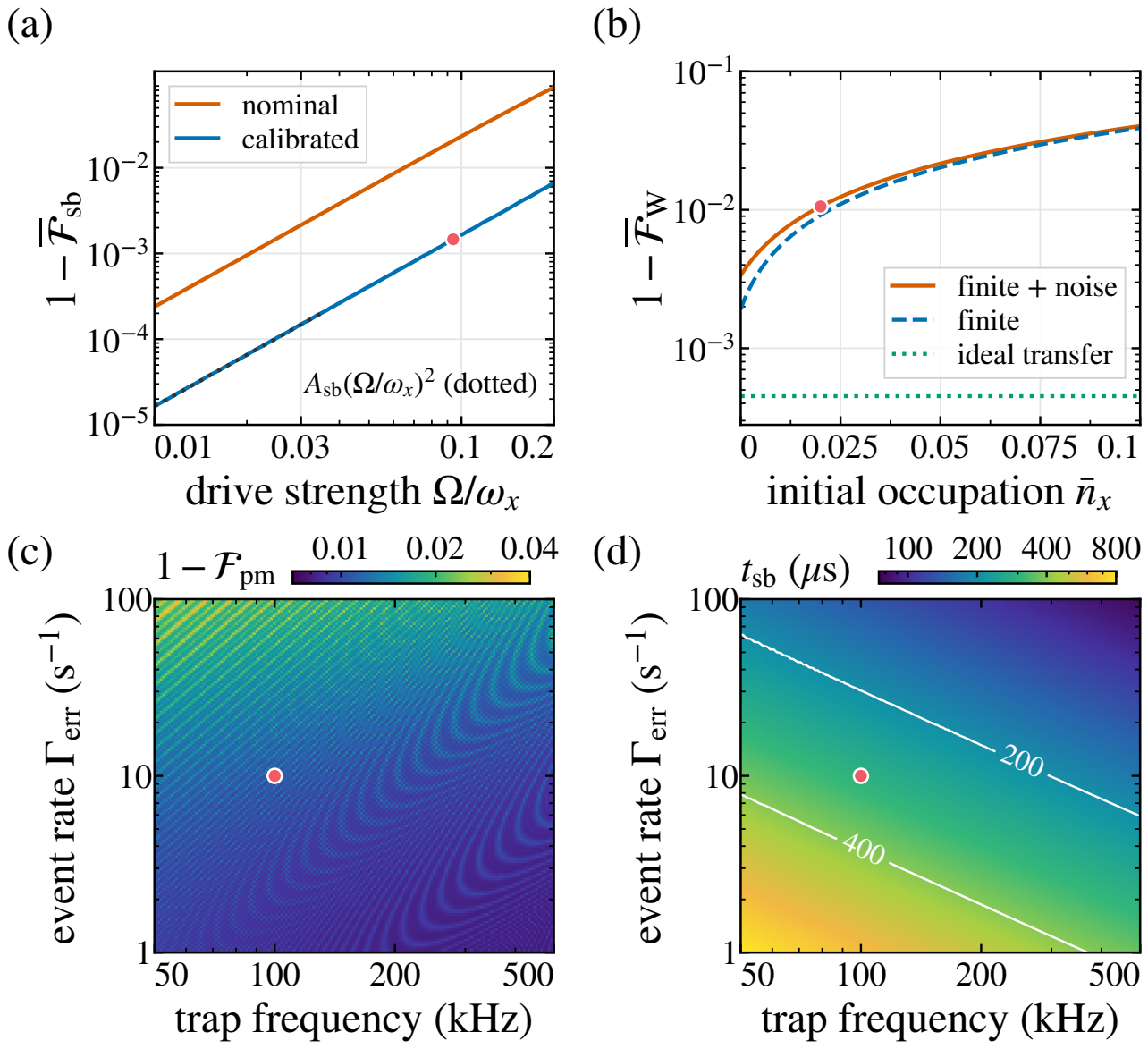

Fig. S4. *Calibration and limitations of spin-to-motion transfer.* (a) Phase-corrected spin-to-motion transfer infidelity $1 - \overline{\mathcal{F}}_{\mathrm{sb}}$ as a function of the dimensionless drive strength $u = \Omega/\omega_x$, for ground-state motion and in the absence of pulse noise. The nominal red-sideband $\pi$ pulse is compared with a pulse whose detuning and duration are calibrated to maximize the transfer fidelity. The dotted curve shows the weak-drive fit $A_{\mathrm{sb}}u^2$ for the calibrated pulse. (b) Photon-to-motion transfer infidelity $1 - \overline{\mathcal{F}}_{\mathrm{W}}$ as a function of the initial mean transverse occupation $\bar{n}_x$, for the calibrated pulse marked in (a), without pulse noise ($\Gamma_{\mathrm{err}} = 0$, dashed) and with pulse noise ($\Gamma_{\mathrm{err}} = 10\ \mathrm{s}^{-1}$, solid). The dotted horizontal line gives the photon-to-spin transfer infidelity $1 - \overline{\mathcal{F}}_{\mathrm{opt}}$, which is preserved by an ideal spin-to-motion isometry. (c) Conditional photon–motion Bell infidelity $1 - \mathcal{F}_{\mathrm{pm}}$ and (d) calibrated pulse duration $t_{\mathrm{sb}}$ as functions of the transverse trap frequency $\omega_x/(2\pi)$ and the pulse-error rate $\Gamma_{\mathrm{err}}$. For each pair of parameters, the drive strength is chosen by minimizing the cost function in Eq. (S31), and the pulse detuning and duration are subsequently calibrated. The contours in (d) indicate pulse durations in $\mu$s. In (c,d), we keep the cavity parameters $(C, \chi) = (2, 0.85)$, the initial occupations $\bar{n}_x = 0.02$ and $\bar{n}_y = 0.10$, and the trap-frequency ratio $\omega_y/\omega_x = 1.43$ fixed. The dots in (a)–(d) mark the design parameters in Table S1.

We assume identical harmonic trapping potentials for the two clock states and include any constant differential light shift in the definition of the clock-transition frequency $\omega_{10}$. We consider a square laser pulse with carrier Rabi frequency $\Omega$ and detuning $\Delta_L = \omega_L - \omega_{10}$. Writing $a$ for the annihilation operator of the transverse mode, we obtain the Hamiltonian in the frame rotating at the laser frequency,

$$\frac{H_{\mathrm{sb}}}{\hbar} = \omega_x a^\dagger a - \Delta_L |\uparrow\rangle \langle\uparrow| + \frac{\Omega}{2} \left( \sigma_+ e^{i\eta_{\mathrm{dr}} X} + \mathrm{H.c.} \right). \tag{S27}$$

Here $\sigma_+ = |\uparrow\rangle\langle\downarrow|$ is the spin raising operator and $X = a + a^\dagger$ is the dimensionless transverse position operator. The spatial dependence of the laser phase is described by $e^{i\eta_{\mathrm{dr}}X}$, where $\eta_{\mathrm{dr}} = k_x x_{\mathrm{zpf}}$ is the drive Lamb–Dicke parameter and $k_x$ is the projection of the laser wave vector onto the transverse axis. Retaining this exponential without expansion includes transitions between different motional levels without invoking the Lamb–Dicke approximation.

The effect of imperfect cooling also depends on the coupling strengths of the different red-sideband transitions. For the resonant transition between $|\downarrow, n\rangle_{sm}$ and $|\uparrow, n-1\rangle_{sm}$ with $n \geq 1$, the coupling in Eq. (S27) involves the matrix element

$$\langle n-1| e^{i\eta_{\mathrm{dr}}(a+a^\dagger)} |n\rangle = \frac{i\eta_{\mathrm{dr}} e^{-\eta_{\mathrm{dr}}^2/2}}{\sqrt{n}} L_{n-1}^{(1)}(\eta_{\mathrm{dr}}^2). \tag{S28}$$

Here $L_{n-1}^{(1)}$ is a generalized Laguerre polynomial. The corresponding red-sideband Rabi frequency is

$$\Omega_n = \Omega \left| \langle n-1| e^{i\eta_{\mathrm{dr}}(a+a^\dagger)} |n\rangle \right|.$$

Since $\Omega_n$ depends on $n$, a pulse calibrated to exchange the populations of $|\downarrow, 1\rangle_{sm}$ and $|\uparrow, 0\rangle_{sm}$ does not generally produce a complete population exchange on higher red-sideband transitions. This dependence persists in the Lamb–Dicke limit: using $L_{n-1}^{(1)}(0) = n$, we obtain $\Omega_n \simeq \eta_{\mathrm{dr}}\Omega\sqrt{n}$ to leading order. Thus, when the oscillator is initially excited, the sideband pulse couples different pairs of spin–motion states and generally produces a different rotation angle in each such subspace.

For the transition between $|\downarrow, 1\rangle_{sm}$ and $|\uparrow, 0\rangle_{sm}$ required for the ideal spin-to-motion transfer, we introduce

$$\widetilde{\eta} = \eta_{\mathrm{dr}} e^{-\eta_{\mathrm{dr}}^2/2},$$

so that its Rabi frequency is $\Omega_1 = \widetilde{\eta}\Omega$. For this transition, the resonant detuning and the duration required for a complete population exchange are

$$\Delta_L = -\omega_x, \qquad t_\pi^{(0)} = \frac{\pi}{\widetilde{\eta}\Omega}.$$

These parameters define the nominal red-sideband $\pi$ pulse used as a reference in Fig. S4(a). At finite drive strength, however, the off-resonant couplings retained in Eq. (S27) generally require corrections to both the detuning and the pulse duration.

## SV.2. Sideband pulse calibration and choice of drive strength

Increasing the drive strength $\Omega$ reduces the nominal duration $t_\pi^{(0)}$ of the red-sideband pulse, at the cost of enhancing off-resonant coupling to the carrier and other motional sidebands. A weaker drive suppresses these unwanted couplings but increases the probability of a randomizing event during the longer pulse (Sec. SII.3). We therefore consider the calibration of the pulse and the choice of its drive strength separately. For a given $\Omega$, we adjust the detuning and duration to maximize the transfer fidelity in the absence of pulse noise. We then use the resulting coherent transfer infidelity and the probability of a randomizing event to determine an appropriate drive strength.

To understand how adjusting the pulse duration can reduce coherent transfer errors at a fixed drive strength, we consider a single off-resonant transition with Rabi frequency $\Omega_{\mathrm{off}}$ and detuning $\delta_{\mathrm{off}}$. For $|\Omega_{\mathrm{off}}/\delta_{\mathrm{off}}| \ll 1$, first-order perturbation theory gives the probability of excitation after a square pulse of duration $t$ as

$$P_{\mathrm{off}}(t) \simeq \left| \frac{\Omega_{\mathrm{off}}}{\delta_{\mathrm{off}}} \right|^2 \sin^2(\delta_{\mathrm{off}} t/2). \tag{S29}$$

For a drive resonant with the red sideband, the carrier transition is detuned by $|\delta_{\mathrm{off}}| = \omega_x$, and its Rabi frequency is proportional to $\Omega$. Introducing the dimensionless drive strength $u = \Omega/\omega_x$, we find that the envelope of the off-resonant carrier excitation scales as $u^2$. The residual excitation at the end of the pulse, however, also depends on its duration and can thus be suppressed without reducing the drive strength. In the presence of several coupled transitions, the duration must be chosen by considering its effect on the desired spin-to-motion transfer as a whole.

Maximizing the probability of population transfer from $|\uparrow, 0\rangle_{sm}$ to $|\downarrow, 1\rangle_{sm}$ is not sufficient to ensure a high spin-to-motion transfer fidelity. Off-resonant couplings can also disturb the component $|\downarrow, 0\rangle_{sm}$ that the pulse should leave unchanged, as well as the coherence between the two components of the qubit. We therefore use the fidelity of spin-to-motion transfer averaged over all pure spin-qubit states as the objective for pulse calibration.

To isolate the imperfections arising from coherent spin–motion dynamics, we initialize the oscillator in $|0\rangle$ and neglect pulse noise ($\Gamma_{\mathrm{err}} = 0$). For a given dimensionless drive strength $u$, we evaluate the transfer map $\mathcal{S}$ in Eq. (S11) using the Hamiltonian in Eq. (S27). We then apply the general fidelity expression in Eq. (S14), with input basis states $(|\downarrow\rangle, |\uparrow\rangle)$ and the corresponding target states $(|0\rangle, |1\rangle)$. Since $\mathcal{S}$ describes a deterministic, trace-preserving operation, $T = 2$ independently of the population transferred outside the logical motional subspace. At fixed $u$, we therefore choose the detuning $\Delta_L$ and pulse duration $t$ to maximize

$$\overline{\mathcal{F}}_{\mathrm{sb}}^{(0)}(u, \Delta_L, t) = \frac{W_{\mathrm{sb}} + Q_{\mathrm{sb}}}{6}. \tag{S30}$$

Here $W_{\mathrm{sb}}$ and $Q_{\mathrm{sb}}$ are the quantities defined in Eq. (S14) evaluated for $\mathcal{S}$, and the superscript $(0)$ denotes the absence of pulse noise. For both the nominal and calibrated pulses, we compensate the relative transfer phase using the spin rotation included in $U_c$. This correction is accounted for by the modulus of the coherence matrix element in $Q_{\mathrm{sb}}$, so that a correctable phase shift does not reduce the fidelity used for pulse calibration.

The calibration described above reduces the coherent transfer infidelity at a given drive strength, but does not account for the probability of a randomizing event during the pulse. To choose the drive strength itself, we must therefore balance the remaining coherent infidelity against this probability. Motivated by the quadratic dependence of the off-resonant excitation envelope on $u$ in Eq. (S29), we approximate the coherent infidelity of the calibrated pulse at weak drive by

$$1 - \overline{\mathcal{F}}_{\mathrm{sb}}^{(0)} \simeq A_{\mathrm{sb}} u^2,$$

where the fidelity is evaluated at the calibrated detuning and duration for each $u$. We determine the coefficient $A_{\mathrm{sb}}$ by an unweighted least-squares fit to the numerically calculated infidelities at seven logarithmically spaced values of $u$ between 0.010 and 0.035. For $\eta_{\mathrm{dr}} = 0.187$, we obtain $A_{\mathrm{sb}} = 0.1642212$, yielding the dotted curve in Fig. S4(a).

To estimate the contribution of pulse noise, we evaluate the probability $q = 1 - e^{-\Gamma_{\mathrm{err}} t}$ of a randomizing event for the nominal pulse duration $t_\pi^{(0)}$. For $\Gamma_{\mathrm{err}} t_\pi^{(0)} \ll 1$, this gives

$$q \simeq \Gamma_{\mathrm{err}} t_\pi^{(0)} = \frac{\pi \Gamma_{\mathrm{err}}}{\widetilde{\eta} \omega_x u}.$$

Although a randomizing event contributes an infidelity of $1/2$ in the noise model of Eq. (S13), we assign unit error to each such event when choosing the drive strength. Combining this conservative treatment of pulse noise with the approximation for the coherent transfer infidelity, we introduce the cost function

$$E(u) = A_{\mathrm{sb}} u^2 + \frac{\pi \Gamma_{\mathrm{err}}}{\widetilde{\eta} \omega_x u}. \tag{S31}$$

Minimizing $E(u)$ with respect to the drive strength gives

$$u_* = \left( \frac{\pi \Gamma_{\mathrm{err}}}{2 A_{\mathrm{sb}} \widetilde{\eta} \omega_x} \right)^{1/3}.$$

The selected drive strength thus increases with the pulse-error rate as $\Gamma_{\mathrm{err}}^{1/3}$, reflecting the competition between the quadratic increase of the coherent infidelity and the inverse dependence of the pulse duration on the drive strength.

For $\omega_x/(2\pi) = 100$ kHz and $\Gamma_{\mathrm{err}} = 10\ \mathrm{s}^{-1}$, we obtain $u_* \simeq 0.0939$. Since $u_*$ lies outside the interval used to determine $A_{\mathrm{sb}}$, we use the fit only to choose the drive strength. To determine the transfer fidelity at $u_*$, we return to the Hamiltonian in Eq. (S27) and calibrate the detuning and duration by maximizing the fidelity in Eq. (S30). The calibration yields a detuning $\Delta_L/\omega_x \simeq -0.9958$ and pulse duration $t_{\mathrm{sb}} \simeq 289.36\ \mu\mathrm{s}$. At the same drive strength, adjusting these two parameters increases the phase-corrected transfer fidelity for ground-state motion and in the absence of pulse noise from 0.9794 for the nominal pulse to 0.9985 for the calibrated pulse [Fig. S4(a)].

We use the drive strength, detuning and duration determined above for all calculations in Figs. 3 and 4 of the Letter and Fig. S4(b), including those in the absence of pulse noise. Keeping these parameters fixed allows us to compare the effects of imperfect cooling and pulse noise for the same sideband pulse. For each initial motional occupation, however, we recalculate the coherence matrix element $z_{\mathcal{S}}$ using Eq. (S11) for the corresponding thermal state and adjust the spin rotation in $U_c$ to compensate its phase. With this phase correction fixed, we include pulse noise through the transfer map in Eq. (S13) when evaluating the fidelities of the different protocols.

Table S2. Effect of spin-to-motion transfer imperfections on the conditional fidelities of photon-to-motion transfer and remote motional entanglement generation via a photonic singlet projection or sequential reflection. All calculations use the optical parameters and axial motional occupation in Table S1. The first two rows compare the ideal spin-to-motion isometry with the calibrated sideband pulse for ground-state motion of the encoded mode and in the absence of pulse noise. The third row includes imperfect cooling ($\bar{n}_x = 0.02$), whereas the fourth additionally includes pulse noise ($\Gamma_{\mathrm{err}} = 10\ \mathrm{s}^{-1}$ at each node), without changing the pulse detuning or duration. For remote entanglement generation, we neglect imperfections of the optical link and assume unit two-photon interference visibility in the Bell-state measurement.

| Transfer | Photon-to-motion | Singlet | Sequential |
| --- | --- | --- | --- |
| | $1 - \overline{\mathcal{F}}_{\mathrm{W}}$ | $1 - F_-$ | $1 - F_{\mathrm{seq}}$ |
| Ideal isometry | $4.51 \times 10^{-4}$ | $3.18 \times 10^{-6}$ | $1.77 \times 10^{-3}$ |
| Calibrated | $1.91 \times 10^{-3}$ | $9.95 \times 10^{-5}$ | $3.11 \times 10^{-3}$ |
| Thermal | $9.16 \times 10^{-3}$ | $1.55 \times 10^{-2}$ | $1.82 \times 10^{-2}$ |
| Thermal, noisy | $1.06 \times 10^{-2}$ | $1.98 \times 10^{-2}$ | $2.24 \times 10^{-2}$ |

For a thermal motional state, the probability of finding the oscillator outside its ground state is $\bar{n}_x/(1 + \bar{n}_x)$, amounting to only 1.96% at the design occupation $\bar{n}_x = 0.02$. Yet this small population of excited motional levels increases the photon-to-motion transfer infidelity by $7.24 \times 10^{-3}$ relative to ground-state motion for the same calibrated pulse. This increase is approximately five times larger than that introduced by pulse noise at $\Gamma_{\mathrm{err}} = 10\ \mathrm{s}^{-1}$ [Table S2 and Fig. S4(b)]. As discussed in Sec. SV.1, the sideband pulse does not implement the desired isometry for initially excited motion even in the absence of off-resonant excitation. At the chosen operating point, improving ground-state initialization therefore offers a greater reduction in transfer infidelity than suppressing pulse noise.

### SV.3. Effect of confinement on transfer fidelity and pulse duration

Having established a procedure for choosing and calibrating the sideband pulse at a given trap frequency, we now examine how the confinement affects the achievable transfer fidelity and pulse duration. For this comparison we use the fidelity of the photon–motion Bell pair in Fig. 2(b) of the Letter, which also depends on the optical state prepared by reflection. In this protocol, we leave the reflected photon un-measured and use the sideband pulse to transfer its correlations with the spin to the oscillator. At the design trap frequency $\omega_x/(2\pi) = 100$ kHz and for the remaining parameters in Table S1, the conditional photon–spin Bell fidelity is $\mathcal{F}_{\mathrm{ps}} = 0.999323$. Applying the calibrated sideband pulse of duration $t_{\mathrm{sb}} = 289.36\ \mu\mathrm{s}$ yields a photon–motion Bell fidelity of $\mathcal{F}_{\mathrm{pm}} = 0.98897$, evaluated using Eqs. (S16) and (S17).

Tighter confinement increases the frequency spacing between motional sidebands, allowing us to use a larger carrier Rabi frequency $\Omega$ at fixed $\Omega/\omega_x$. At the same time, however, the motional ground state becomes narrower, reducing the drive Lamb–Dicke parameter $\eta_{\mathrm{dr}}$. In the Lamb–Dicke regime, the Rabi frequency $\widetilde{\eta}\Omega$ of the desired red-sideband transition [Eq. (S28)] therefore decreases at fixed $\Omega$. These two effects compete in setting the pulse duration.

To examine the dependence of the pulse duration and transfer fidelity on confinement, we vary $f = \omega_x/(2\pi)$ from 50 to 500 kHz while keeping the trap-frequency ratio $\omega_y/\omega_x = 1.43$ and the mean occupations $\bar{n}_x = 0.02$ and $\bar{n}_y = 0.10$ fixed. At fixed trap-frequency ratio, both Lamb–Dicke parameters scale as $f^{-1/2}$, giving

$$(\eta_{\mathrm{dr}}, \eta_y) = (0.187, 0.065)\sqrt{\frac{100\ \mathrm{kHz}}{f}}.$$

For each pair $(f, \Gamma_{\mathrm{err}})$, we first select the drive strength by minimizing the cost function in Eq. (S31), retaining the coefficient $A_{\mathrm{sb}}$ determined at the design trap frequency. At the selected drive strength, we then use the corresponding value of $\eta_{\mathrm{dr}}$ in the Hamiltonian in Eq. (S27) and recalibrate the detuning and pulse duration by maximizing the fidelity in Eq. (S30). For each trap frequency we calculate the photon–spin state after reflection. We then apply the calibrated spin-to-motion transfer map, including imperfect cooling and pulse noise, and evaluate the photon–motion Bell fidelity $\mathcal{F}_{\mathrm{pm}}$. Figures S4(c) and S4(d) show the resulting photon–motion Bell infidelity and calibrated pulse duration, respectively.

To understand which of the two effects of confinement dominates, we examine the dependence of the nominal pulse duration on the trap frequency for the drive strength selected by minimizing the cost function in Eq. (S31). Substituting the expression for $u_*$ into the nominal pulse duration, we obtain

$$t_\pi^{(0)} = \frac{\pi}{\widetilde{\eta}\omega_x u_*} = \left[\frac{2\pi^2 A_{\mathrm{sb}}}{\Gamma_{\mathrm{err}}(\widetilde{\eta}\omega_x)^2}\right]^{1/3}.$$

For small $\eta_{\mathrm{dr}}$, we have $\widetilde{\eta} \simeq \eta_{\mathrm{dr}} \propto \omega_x^{-1/2}$. At fixed $A_{\mathrm{sb}}$, the nominal pulse duration therefore scales as

$$t_\pi^{(0)} \propto \Gamma_{\mathrm{err}}^{-1/3}\omega_x^{-1/3}.$$

The increase in the selected drive strength with the trap frequency thus more than compensates for the reduction of the sideband matrix element. This allows us to shorten the pulse by increasing the confinement, as also observed for the numerically calibrated pulses in Fig. S4(d).

The reduction in pulse duration, however, is not accompanied by a monotonic increase in the photon–motion Bell fidelity. Changing the confinement modifies both the detunings of the off-resonant transitions and the pulse duration, and hence the phases accumulated during the off-resonant dynamics. The alternating bands of higher and lower infidelity in Fig. S4(c) are therefore consistent with the oscillatory dependence of the residual excitation in Eq. (S29). These variations persist when we refine the numerical calibration at selected points, as discussed in Sec. SVIII.

## SVI. PHOTON–SPIN–MOTION ENTANGLEMENT

So far, we have used the spin–motion interaction to transfer quantum information encoded in the spin to the oscillator. We now examine how this interaction can instead generate entanglement among the photon, spin and motion, as illustrated in Fig. 2(c) of the Letter. Applying an ideal red-sideband $\pi$ pulse to the photon–spin pair in Fig. 2(b) transfers the spin state to the oscillator, leaving the spin in $|{\downarrow}\rangle_s$ and disentangled from the photon–motion pair. To involve all three subsystems in the entangled state, we instead drive both the red and blue sidebands to generate a spin-dependent force. This force displaces the oscillator in opposite directions for the two spin components correlated with the photon.

We examine how the magnitude of the spin-dependent displacement affects both the entanglement of the ideal tripartite state and the fidelity of its preparation. We start from the ideal photon–spin pair prepared by cavity reflection,

$$|B_{\mathrm{ps}}\rangle = \frac{|\mathrm{R}\rangle_p |+\rangle_s + |\mathrm{L}\rangle_p |-\rangle_s}{\sqrt{2}}.$$

The two photon polarizations are correlated with opposite eigenstates of the spin operator

$$X_s = |{\downarrow}\rangle\langle{\uparrow}| + |{\uparrow}\rangle\langle{\downarrow}|.$$

A force proportional to $X_s$ therefore displaces the oscillator in opposite directions for the two components of $|B_{\mathrm{ps}}\rangle$.

Such a force can be realized by simultaneously driving the red and blue motional sidebands. Assuming resolved sidebands and motional states within the Lamb–Dicke regime, balanced resonant drives with appropriately chosen phases give, in the interaction picture, the Hamiltonian [22, 23]

$$\frac{H_F}{\hbar} = \frac{\eta_{\mathrm{dr}}\Omega_F}{2}(a + a^\dagger)X_s, \tag{S32}$$

where $\Omega_F$ characterizes the strength of the bichromatic drive. Since $X_s|\pm\rangle_s = \pm|\pm\rangle_s$, evolution under $H_F$ for a duration $t_F$ implements the conditional displacement

$$\begin{aligned} U_F &= e^{-iH_F t_F/\hbar} \\ &= |+\rangle_s\langle+| \otimes D(\zeta) + |-\rangle_s\langle-| \otimes D(-\zeta), \end{aligned}$$

where $D(\zeta) = \exp\left(\zeta a^\dagger - \zeta^* a\right)$ is the displacement operator and

$$\zeta = -i\frac{\eta_{\mathrm{dr}}\Omega_F t_F}{2}.$$

For an oscillator initially in its ground state, applying $U_F$ to the photon–spin pair $|B_{\mathrm{ps}}\rangle$ thus gives the target tripartite state

$$|B_{\mathrm{psm}}\rangle = \frac{|\mathrm{R}\rangle_p |+\rangle_s |\zeta\rangle_m + |\mathrm{L}\rangle_p |-\rangle_s |-\zeta\rangle_m}{\sqrt{2}}, \tag{S33}$$

where $|\pm\zeta\rangle_m = D(\pm\zeta)|0\rangle_m$ are coherent states of the oscillator.

To characterize the entanglement of $|B_{\mathrm{psm}}\rangle$, we examine its single-subsystem reduced states. Since the target state is pure, it is entangled across a given bipartition if the corresponding reduced state is mixed. Owing to the orthogonality of the photon polarizations and of the spin states $|\pm\rangle_s$, the reduced states of the photon and the spin are both maximally mixed,

$$\rho_p = \frac{\mathbb{I}_p}{2}, \qquad \rho_s = \frac{\mathbb{I}_s}{2},$$

irrespective of the displacement. The photon and the spin are therefore each maximally entangled with the remaining two subsystems.

The reduced state of the oscillator, on the other hand, depends on the displacement and is given by

$$\rho_m = \frac{1}{2}\left(|\zeta\rangle\langle\zeta| + |-\zeta\rangle\langle-\zeta|\right).$$

The eigenvalues of this reduced state depend on the overlap of its two coherent-state components, $\langle-\zeta|\zeta\rangle = e^{-2|\zeta|^2}$. Diagonalizing $\rho_m$ in the subspace spanned by these states gives, for $\zeta \neq 0$, the two nonzero eigenvalues

$$\lambda_\pm = \frac{1 \pm e^{-2|\zeta|^2}}{2}.$$

For $\zeta = 0$, the oscillator remains in its ground state and is disentangled from the photon–spin pair. For any nonzero displacement, however, $\rho_m$ is mixed, so the target state is entangled across all three bipartitions and is therefore genuinely tripartite entangled.

Increasing $|\zeta|$ thus increases the entanglement between the oscillator and the photon–spin pair in the ideal target state. For an ideal force pulse, however, the fidelity of preparing this increasingly entangled target state is independent of $\zeta$, even when the initial photon–spin pair and motional state are prepared imperfectly. To understand this independence, denote the normalized state of the three subsystems before the force pulse by $\rho_{\mathrm{in}}$. The actual state after the pulse is $\rho_{\mathrm{psm}} = U_F \rho_{\mathrm{in}} U_F^\dagger$, whereas the target state is obtained by applying the same unitary $U_F$ to $|B_{\mathrm{ps}}\rangle|0\rangle_m$. The conditional preparation fidelity therefore reduces to

$$\begin{aligned}\mathcal{F}_{\mathrm{psm}} &= \langle B_{\mathrm{psm}}|\,\rho_{\mathrm{psm}}\,|B_{\mathrm{psm}}\rangle \\ &= \langle B_{\mathrm{ps}}, 0|\,\rho_{\mathrm{in}}\,|B_{\mathrm{ps}}, 0\rangle,\end{aligned}$$

where we use the same polarization phase correction as for $\mathcal{F}_{\mathrm{ps}}$.

Neglecting the transverse variation of the cavity field, the state before the force pulse factorizes as $\rho_{\mathrm{in}} = \rho_{\mathrm{ps}} \otimes \rho_x$, where $\rho_{\mathrm{ps}}$ is the normalized photon–spin state and $\rho_x$ is the initial thermal state of the oscillator. The preparation fidelity then factorizes into the photon–spin fidelity and the initial motional ground-state population,

$$\mathcal{F}_{\mathrm{psm}} = \mathcal{F}_{\mathrm{ps}}\,\langle 0|\,\rho_x\,|0\rangle = \frac{\mathcal{F}_{\mathrm{ps}}}{1 + \bar{n}_x}.$$

At the design point, using $\mathcal{F}_{\mathrm{ps}} = 0.999323$ from Eq. (S17) and $\bar{n}_x = 0.02$, we obtain $\mathcal{F}_{\mathrm{psm}} = 0.9797$. Within the ideal-force description, imperfect cooling therefore constitutes the dominant limitation of the preparation fidelity at the chosen operating point, irrespective of the displacement.

## SVII. REMOTE MOTIONAL ENTANGLEMENT VIA TWO-PHOTON INTERFERENCE AND SEQUENTIAL REFLECTION

Having characterized the optical and spin–motion interactions at a single node, we now examine how they can be combined to generate entanglement between oscillators at separate nodes. We compare two protocols in terms of the fidelity of the heralded motional state and the rate of its generation. In the first protocol, we independently prepare a photon–motion pair at each node and perform a joint photonic Bell-state measurement (BSM) to herald entanglement between the oscillators. In the second protocol, a single photon reflects from the two nodes in succession, and its subsequent measurement heralds entanglement between the spins, which is then transferred to the oscillators. We first examine how the two protocols differ in their sensitivity to imperfections of the local optical and spin–motion interactions. We then account for imperfect overlap of the interfering photons and examine how photon loss, motional dephasing and false heralding events affect the performance of the two protocols as the distance between the nodes increases.

Although both protocols employ the same local optical and spin–motion interactions, they differ in their sensitivity to imperfections common to the two nodes. In particular, projecting the two photons onto their antisymmetric Bell state can cancel a common imbalance in the reflection amplitudes, whereas sequential reflection remains sensitive to this imbalance. For identical pure photon–motion pairs within the logical subspace, this cancellation is exact. Imperfect cooling, however, can compromise this advantage, since identical sideband pulses can prepare different local photon–motion states when the initial motional occupations differ.

To quantify this advantage, we compare the two protocols at the cavity parameters marked in Fig. 4 of the Letter, using the calibrated sideband pulse of Sec. SV.2. For ground-state motion of both encoded modes and in the absence of pulse noise, we obtain infidelities of $1 - F_- = 9.95 \times 10^{-5}$ for the singlet protocol and $1 - F_{\mathrm{seq}} = 3.11 \times 10^{-3}$ for sequential reflection [Table S2]. The antisymmetric photonic projection thus reduces the infidelity by more than an order of magnitude compared with sequential reflection. Including imperfect cooling ($\bar{n}_x = 0.02$) and pulse noise ($\Gamma_{\mathrm{err}} = 10\ \mathrm{s}^{-1}$ at each node), however, increases the respective infidelities to $1.98 \times 10^{-2}$ and $2.24 \times 10^{-2}$, so the two infidelities are now comparable.

### SVII.1. Cancellation of common amplitude imbalances by the singlet projection

To understand why the singlet projection is insensitive to certain imperfections common to the two nodes, we first consider ideal spin-to-motion transfer. Suppose that both nodes prepare the same pure photon–motion state,

$$|\psi_{\mathrm{pm}}\rangle = |\mathrm{R}\rangle |u_m\rangle + |\mathrm{L}\rangle |v_m\rangle ,$$

where $|u_m\rangle$ and $|v_m\rangle$ are generally unnormalized and nonorthogonal motional states associated with the two photon polarizations. An imbalance in the reflection amplitudes can modify both the norms and the overlap of these motional components. Projecting the two photons onto the antisymmetric Bell state

$$\left|\Psi^-\right\rangle_p = \frac{|\mathrm{RL}\rangle - |\mathrm{LR}\rangle}{\sqrt{2}}$$

leaves the oscillators in the unnormalized state

$$\left|\widetilde{\psi}_-\right\rangle = \frac{|u_m\rangle |v_m\rangle - |v_m\rangle |u_m\rangle}{\sqrt{2}}.$$

If both motional components belong to the logical subspace, we can write $|u_m\rangle = u_0 |0\rangle + u_1 |1\rangle$ and $|v_m\rangle = v_0 |0\rangle + v_1 |1\rangle$. The heralded state then reduces to

$$\left|\widetilde{\psi}_-\right\rangle = (u_0 v_1 - u_1 v_0) \left|\Psi^-\right\rangle_m ,$$

where $|\Psi^-\rangle_m = (|01\rangle - |10\rangle)/\sqrt{2}$ is the motional singlet. Consequently, any common imbalance that modifies the coefficients $u_i$ and $v_i$ changes only the probability of obtaining the singlet outcome, not the normalized motional state. Whenever the projection succeeds, the heralded state is therefore the ideal motional singlet (App. D). The cancellation follows from the one-dimensionality of the antisymmetric subspace of the two logical motional qubits.

Even in identical cavities, however, the atoms sample the standing wave independently, so the reflection amplitudes can differ between the two nodes. To isolate the effect of these fluctuations, we return to the single-resonant-transition model of Sec. SIV and denote the coupled-cavity reflection amplitudes at the two nodes by

$$R_A = R(Y_A), \qquad R_B = R(Y_B).$$

For identical cavities and independent thermal axial motion, $R_A$ and $R_B$ are independent realizations of the same distribution, with mean $\mu$ and variance $v$. Following cavity reflection and ideal spin-to-motion transfer, the unnormalized photon–motion state at node $j \in \{A, B\}$ has the form introduced above, with motional components

$$\begin{aligned} |u_j\rangle &= \frac{r_0}{2}(|0\rangle + |1\rangle), \\ |v_j\rangle &= \frac{1}{2}(r_0 |0\rangle + R_j |1\rangle). \end{aligned}$$

Projecting the photons onto $|\Psi^-\rangle_p$ now yields the unnormalized motional state

$$\left|\widetilde{\psi}_-\right\rangle = \frac{|u_A\rangle |v_B\rangle - |v_A\rangle |u_B\rangle}{\sqrt{2}}.$$

To identify the contribution of the independent amplitude fluctuations to the infidelity, we introduce the projector onto the subspace orthogonal to the target singlet,

$$P_\perp = \mathbb{I} - \left|\Psi^-\right\rangle_m \left\langle\Psi^-\right| .$$

Applying this projector to $\left|\widetilde{\psi}_-\right\rangle$ gives

$$P_\perp \left|\widetilde{\psi}_-\right\rangle = \frac{r_0(R_B - R_A)}{4\sqrt{2}} \left( \frac{|\Psi^+\rangle_m}{\sqrt{2}} + |11\rangle \right), \tag{S34}$$

where $|\Psi^+\rangle_m = (|01\rangle + |10\rangle)/\sqrt{2}$. The component orthogonal to the target singlet is therefore proportional to the difference $R_B - R_A$ and vanishes whenever the two reflection amplitudes coincide, irrespective of their common value.

Averaging over the independent axial position distributions, we obtain $\langle (R_B - R_A)^2 \rangle = 2v$. The mean probability associated with the component orthogonal to the target singlet and the total heralding probability are thus

$$\begin{aligned} p_\perp &= \left\langle \left\| P_\perp \left|\widetilde{\psi}_-\right\rangle \right\|^2 \right\rangle = \frac{3 r_0^2 v}{32}, \\ p_- &= \left\langle \left\| \left|\widetilde{\psi}_-\right\rangle \right\|^2 \right\rangle = \frac{r_0^2}{16} \left[ (\mu - r_0)^2 + 2v \right]. \end{aligned}$$

Conditioning on successful heralding, we therefore obtain the singlet infidelity (App. D),

$$1 - F_- = \frac{p_\perp}{p_-} = \frac{3v}{2(\mu - r_0)^2 + 4v}.$$

Comparing this result with the optical transfer infidelity in Eq. (S24), we find that the contribution from the squared mean mismatch $(r_0 + \mu)^2$ has been eliminated. Only the fluctuations of the coupled-cavity reflection amplitude contribute to the numerator, although its mean $\mu$ still affects the heralding probability. As established in Sec. SIV, the variance $v$ is fourth order in $\eta_y$ at leading order. Provided that the heralding probability remains nonzero in the limit $\eta_y \to 0$, the singlet infidelity therefore also scales as $\eta_y^4$. Unlike local optical transfer, the singlet protocol retains this quartic scaling even when the reflection amplitudes do not match at the antinode.

We now examine whether the cancellation of a common amplitude imbalance also occurs for the symmetric photonic Bell-state outcome

$$\left|\Psi^+\right\rangle_p = \frac{|\mathrm{RL}\rangle + |\mathrm{LR}\rangle}{\sqrt{2}}.$$

In contrast to the antisymmetric projection, the two contributions to the heralded motional state now add,

$$\left|\widetilde{\psi}_+\right\rangle = \frac{|u_A\rangle |v_B\rangle + |v_A\rangle |u_B\rangle}{\sqrt{2}}.$$

Even for identical reflection amplitudes at the two nodes, $R_A = R_B = R$, the motional state depends on their common value. Substituting the expressions for $|u_j\rangle$ and $|v_j\rangle$, we obtain

$$\begin{aligned}\left|\widetilde{\psi}_+\right\rangle = \frac{r_0}{4\sqrt{2}} \big[ & 2r_0 |00\rangle + 2R |11\rangle \\ & + (r_0 + R)(|01\rangle + |10\rangle) \big].\end{aligned}$$

At amplitude matching, $R = -r_0$, the normalized state is the motional Bell state $|\Phi^-\rangle_m = (|00\rangle - |11\rangle)/\sqrt{2}$. Away from this condition, however, the amplitudes of the two target components generally become unequal in magnitude, and the unwanted components $|01\rangle$ and $|10\rangle$ acquire nonzero amplitudes proportional to $r_0 + R$. Unlike the antisymmetric subspace, the symmetric subspace of two motional qubits contains states other than the desired Bell state, so symmetry alone does not ensure perfect fidelity. Accepting both photonic Bell-state outcomes therefore increases the heralding rate, but sacrifices the insensitivity to common amplitude imbalances provided by the antisymmetric projection alone.

The cancellation of a common amplitude imbalance is also absent in sequential reflection. Here a single photon reflects from both nodes before being measured in the $|\pm\rangle_p$ basis [24, 25]. Since the photon retains its polarization between the two reflections, the corresponding reflection amplitudes multiply before the photonic measurement combines the two polarization components. To illustrate the effect of a common amplitude imbalance, we again consider identical reflection amplitudes at the two nodes, $R_A = R_B = R$. Preparing the photon and both spins in their respective $|+\rangle$ states, the photonic measurement outcome $|+\rangle_p$ heralds the unnormalized spin state

$$\begin{aligned}\left|\widetilde{\psi}_{\mathrm{seq},+}\right\rangle = \frac{1}{4} \big[ & 2r_0^2 |{\downarrow\downarrow}\rangle + (r_0^2 + R^2) |{\uparrow\uparrow}\rangle \\ & + r_0(r_0 + R)(|{\downarrow\uparrow}\rangle + |{\uparrow\downarrow}\rangle) \big],\end{aligned}$$

as follows from the general description in Sec. SVII.3.

At amplitude matching, $R = -r_0$, the antiparallel spin components vanish and the parallel components have equal amplitudes. An ideal spin-to-motion transfer then maps the heralded spin state onto the motional Bell state $|\Phi^+\rangle_m = (|00\rangle + |11\rangle)/\sqrt{2}$. Away from amplitude matching, however, both the relative amplitudes of the target components and the population of the unwanted components generally depend on the common reflection amplitude $R$. Using the antinode-matching condition of Sec. SIV, we obtain

$$C_{\mathrm{match}} = \frac{2\chi - 1}{2(1 - \chi)}.$$

For $\chi = 0.85$, this gives $C_{\mathrm{match}} = 7/3$, explaining the location of the low-infidelity region in Fig. 4(b) of the Letter.

While the two protocols differ in their sensitivity to a common imbalance in the reflection amplitudes, they are affected to a comparable extent by imperfect cooling. As discussed in Sec. SV.1, the action of the sideband pulse depends on the initial motional occupation and can populate levels outside the logical subspace. Since the initial occupations fluctuate independently at the two nodes, identical sideband pulses need not prepare identical photon–motion states. The two conditions underlying the exact cancellation derived above, namely identical pure local photon–motion states and confinement to the logical motional subspace, are therefore no longer guaranteed. The antisymmetric photonic projection can consequently yield motional states other than the desired singlet.

Keeping the sideband pulse parameters fixed and neglecting pulse noise, increasing the initial mean occupation from $\bar{n}_x = 0$ to $\bar{n}_x = 0.02$ at both nodes increases each infidelity by approximately $0.015$ [Table S2]. The additional infidelity due to imperfect cooling exceeds the infidelity of either protocol for ground-state motion. Thus, although the singlet projection still suppresses common optical imperfections, the relative reduction in infidelity becomes much smaller once imperfect cooling dominates.

## SVII.2. Effect of photon distinguishability on remote entanglement

The cancellation of common amplitude imbalances discussed above relies on interference between indistinguishable photons. We now examine how distinguishability of the photon wave packets affects the heralded motional state. A detection event involving opposite photon polarizations can arise from two alternatives: the $\mathrm{R}$ photon originates from node $A$ and the $\mathrm{L}$ photon from node $B$, or vice versa. For indistinguishable wave packets, the symmetric and antisymmetric Bell-state projections combine the amplitudes of these alternatives with a relative sign of $+$ or $-$, respectively. If the photon wave packets differ, however, their unresolved degrees of freedom can retain information about the origin of each detected photon. Tracing over these degrees of freedom then reduces the coherence between the two detection alternatives and hence their interference.

To describe the heralded motional state, we first calculate the unnormalized photon–motion state $\widetilde{\rho}_{\mathrm{pm}}^{(j)}$ at each node $j \in \{A, B\}$ using Eq. (S16). We use the carrier reflection matrix $G$ in Eq. (S5), treating the imperfect overlap of the photon wave packets separately in the description of the BSM. To distinguish the contributions of the individual detection alternatives from their interference, we decompose each local state into blocks in the photon polarization basis,

$$\widetilde{\rho}_{\mathrm{pm}}^{(j)} = \sum_{p,p'} |p\rangle_p \langle p'| \otimes B_{pp'}^{j},$$

where $p, p' \in \{\mathrm{R}, \mathrm{L}\}$ and

$$B_{pp'}^{j} = {}_p\langle p| \, \widetilde{\rho}_{\mathrm{pm}}^{(j)} \, |p'\rangle_p$$

are operators acting on the oscillator at node $j$.

Each diagonal block $B_{pp}^{j}$ gives the unnormalized motional state that would result from projecting the photon onto polarization $p$. The off-diagonal blocks $B_{pp'}^{j}$ with $p \neq p'$ describe the coherences between the two polarization components. Each of the two detection alternatives therefore contributes a tensor product of diagonal blocks, one from each node. The interference between these alternatives, however, involves tensor products of the off-diagonal blocks. Assuming that the photon wave packets are independent of polarization and motion, their partial overlap reduces only the interference terms, leaving the contributions of the individual detection alternatives unchanged.

Let $|f_A\rangle$ and $|f_B\rangle$ denote the normalized pure wave packets of the photons originating from nodes $A$ and $B$, respectively. The two detection alternatives differ by an exchange of these wave packets between the two detected polarizations. Their interference is therefore weighted by the overlap of the corresponding joint wave-packet states, which defines the visibility [26, 27]

$$\mathcal{V} = \langle f_B | f_A \rangle \langle f_A | f_B \rangle = |\langle f_A | f_B \rangle|^2.$$

Thus, $\mathcal{V} = 1$ corresponds to indistinguishable wave packets, whereas $\mathcal{V} = 0$ corresponds to completely distinguishable wave packets.

Multiplying the interference terms between the two detection alternatives by $\mathcal{V}$, we obtain the unnormalized motional state heralded by the symmetric or antisymmetric photonic Bell-state outcome,

$$\begin{aligned} \widetilde{\rho}_{\pm} = {} & \tfrac{1}{2}\big(B_{\mathrm{RR}}^{A} \otimes B_{\mathrm{LL}}^{B} + B_{\mathrm{LL}}^{A} \otimes B_{\mathrm{RR}}^{B}\big) \\ & \pm \tfrac{\mathcal{V}}{2}\big(B_{\mathrm{RL}}^{A} \otimes B_{\mathrm{LR}}^{B} + B_{\mathrm{LR}}^{A} \otimes B_{\mathrm{RL}}^{B}\big). \end{aligned} \tag{S35}$$

For $\mathcal{V} = 1$, Eq. (S35) recovers the ideal Bell-state projections considered above. For $\mathcal{V} = 0$, however, the interference terms vanish, and the two measurement outcomes herald the same motional state.

The probability of successful reflection at both nodes followed by the corresponding photonic Bell-state outcome is

$$p_{\pm} = \operatorname{Tr} \widetilde{\rho}_{\pm}.$$

Since the photonic measurement does not resolve the motional occupation, the trace extends over the entire motional Hilbert space, including levels outside the logical subspace.

Conditioning on the antisymmetric photonic outcome, we obtain the normalized motional state $\rho_- = \widetilde{\rho}_-/p_-$. We characterize this state by its fidelity with the motional singlet $|\Psi^-\rangle_m = (|01\rangle - |10\rangle)/\sqrt{2}$. Writing its matrix elements as $\rho_{ij,kl} = \langle ij| \, \rho_- \, |kl\rangle$, we compensate the phase of the averaged coherence $\rho_{01,10}$ by a relative phase rotation of the logical states at one node. The resulting phase-corrected singlet fidelity is

$$F_- = \frac{\rho_{01,01} + \rho_{10,10}}{2} + |\rho_{01,10}|. \tag{S36}$$

The phase correction compensates a known relative phase but cannot restore coherence lost through imperfect photon interference.

To isolate the effect of photon distinguishability, we now consider ideal local photon–motion pairs. Equation (S35) then gives the normalized state

$$\begin{aligned} \rho_-^{\mathrm{ideal}} = {} & \frac{1 + \mathcal{V}}{2} \left|\Psi^-\right\rangle_m \left\langle\Psi^-\right| \\ & + \frac{1 - \mathcal{V}}{2} \left|\Phi^-\right\rangle_m \left\langle\Phi^-\right|, \end{aligned}$$

where $|\Phi^-\rangle_m$ is the target of the symmetric photonic projection discussed in Sec. SVII.1. Since the two Bell states are orthogonal, the singlet fidelity reduces to

$$F_- = \frac{1 + \mathcal{V}}{2}.$$

Even for ideal local interfaces, a visibility deficit $1 - \mathcal{V}$ therefore introduces a singlet infidelity of $(1 - \mathcal{V})/2$.

### SVII.3. Remote motional entanglement via sequential reflection

In contrast to the two-photon protocol considered above, in sequential reflection the photonic measurement precedes the local spin-to-motion transfer. A single photon reflects successively from both nodes, and its subsequent measurement heralds a two-spin state. Following a spin correction determined by the measurement outcome, the local sideband pulses transfer the spin correlations to the oscillators. To determine the fidelity and heralding probability of the resulting motional state, we therefore first derive the measurement operators acting on the two spins and then apply the spin-to-motion transfer maps.

To describe the conditional operation on the two spins, we first consider reflection at a given axial position $Y_j$ of the atom at node $j \in \{A, B\}$. Using the carrier reflection amplitudes of Sec. SI, we describe successful reflection of a photon with polarization $p$ by the spin operator

$$D_p^j = \sum_{s=\downarrow,\uparrow} r_{ps}(Y_j) \, |s\rangle \langle s| \,.$$

In our model, reflection induces no transitions between the two spin basis states, so $D_p^j$ is diagonal. It is generally nonunitary, however, because the reflection amplitudes need not have unit magnitude. Since the photon retains its polarization between the two reflections, the corresponding joint operation on the spins is $D_p^A \otimes D_p^B$. The subsequent photonic measurement then coherently combines the joint spin operations associated with the two polarization components of the incident photon.

We prepare the photon in $|+\rangle_p$ and each spin in $|+\rangle_s$. Following the two reflections, we measure the photon in the basis

$$|m\rangle_p = \frac{|\mathrm{R}\rangle_p + m\,|\mathrm{L}\rangle_p}{\sqrt{2}}, \qquad m = \pm 1.$$

The measurement operator acting on the two spins is then

$$K_m = \tfrac{1}{2}(D_{\mathrm{R}}^A \otimes D_{\mathrm{R}}^B + m D_{\mathrm{L}}^A \otimes D_{\mathrm{L}}^B). \tag{S37}$$

The physical meaning of these measurement operators becomes particularly transparent at amplitude matching in the resonant model, where $D_{\mathrm{R}}^j = r_0 \mathbb{I}_s$ and $D_{\mathrm{L}}^j = r_0 Z_s$. For identical nodes, Eq. (S37) then reduces to

$$K_m = \frac{r_0^2}{2}(\mathbb{I}_{ss} + m Z_A Z_B).$$

The photonic measurement thus distinguishes the two spin-parity subspaces: the plus outcome selects parallel spins, whereas the minus outcome selects antiparallel spins. Within each subspace, the measurement preserves the coherence between the two spin configurations. For the initial spin state $|{+}{+}\rangle_s$, the two outcomes therefore herald the spin Bell states

$$\left|\Phi^+\right\rangle_s = \frac{|\downarrow\downarrow\rangle + |\uparrow\uparrow\rangle}{\sqrt{2}},$$

$$\left|\Psi^+\right\rangle_s = \frac{|\downarrow\uparrow\rangle + |\uparrow\downarrow\rangle}{\sqrt{2}},$$

respectively. Since $X_A\,|\Psi^+\rangle_s = |\Phi^+\rangle_s$, flipping spin $A$ after the minus outcome allows us to accept both outcomes while targeting the same spin Bell state.

To describe the protocol away from amplitude matching, we retain the general measurement operators in Eq. (S37) and define the outcome-dependent spin corrections as

$$Q_+ = \mathbb{I}, \qquad Q_- = X_A.$$

For each outcome, we average the conditional spin state over the axial positions of the two atoms and apply the corresponding spin correction. We then sum the corrected, unnormalized spin states and apply the local spin-to-motion transfer map $\mathcal{S}_\Gamma$ of Eq. (S13) at each node. With $\rho_{++} = |{+}{+}\rangle_s \langle{+}{+}|$, the resulting unnormalized motional state is

$$\widetilde{\rho}_{\mathrm{seq}} = \mathcal{S}_\Gamma^{\otimes 2} \left( \sum_m Q_m \langle K_m \rho_{++} K_m^\dagger \rangle_y Q_m^\dagger \right). \tag{S38}$$

For ideal reflection and spin-to-motion transfer, both photonic outcomes thus lead to the motional Bell state $|\Phi^+\rangle_m = (|00\rangle + |11\rangle)/\sqrt{2}$.

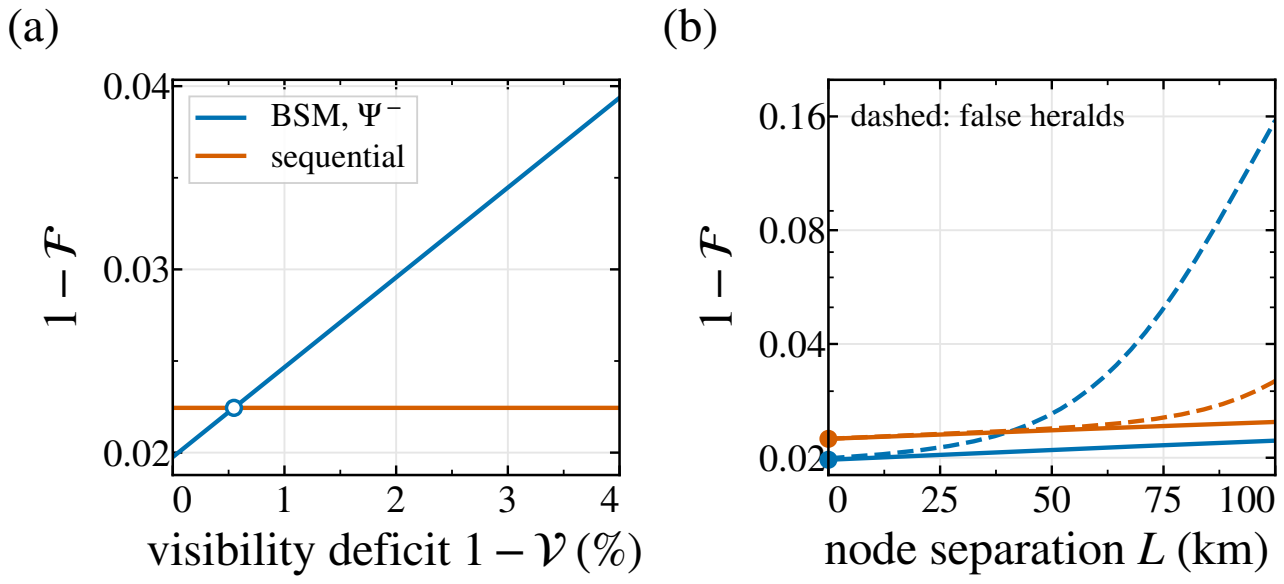

Fig. S5. *Effect of photon distinguishability and node separation on remote motional entanglement.* Both protocols assume imperfect cooling ($\bar{n}_x = 0.02$) and pulse noise ($\Gamma_{\mathrm{err}} = 10\ \mathrm{s}^{-1}$) at each node, with the remaining parameters and the calibrated sideband pulse given in Table S1. (a) Conditional motional Bell infidelities $1 - F_-$ and $1 - F_{\mathrm{seq}}$ as functions of the photon visibility deficit $100(1 - \mathcal{V})$ in percent, before including distance-dependent imperfections. The open circle marks the crossover at $\mathcal{V} \simeq 0.9945$, below which sequential reflection yields a higher fidelity. (b) Conditional motional Bell infidelities as functions of the node separation $L$ at unit photon visibility. The solid curves include only genuine heralds and account for motional dephasing during the heralding delay, whereas the dashed curves also include false heralds. We assume a motional Bell coherence time $T_{2,m} = 0.10$ s and a false-herald probability $p_f = 10^{-6}$ per attempt.

To evaluate the axial position average in Eq. (S38), we note that each matrix element of the conditional spin state contains products of reflection amplitudes from both nodes and their complex conjugates. Within the carrier approximation, the independence of the initial axial position distributions allows us to factorize their averages as

$$\langle r_i^A r_j^{A*} r_k^B r_l^{B*} \rangle_y = G_{ij}^A G_{kl}^B,$$

where $i, j, k, l$ label photon–spin basis states and the local Gram matrices are defined in Eq. (S5). The same local Gram matrices used to describe the two-photon protocol therefore also determine the optical contribution to the heralded state in sequential reflection.

Since we accept both photonic measurement outcomes, the total heralding probability is

$$p_{\mathrm{seq}} = \mathrm{Tr}\,\widetilde{\rho}_{\mathrm{seq}}.$$

The subsequent spin-to-motion transfer is trace preserving and therefore does not change this probability, even when it populates motional levels outside the logical subspace. Conditioning on successful heralding, we obtain the normalized motional state $\rho_{\mathrm{seq}} = \widetilde{\rho}_{\mathrm{seq}}/p_{\mathrm{seq}}$. As for the singlet protocol, we compensate the phase of the averaged coherence between the two target components, here $|00\rangle$ and $|11\rangle$. The resulting fidelity with the motional Bell state $|\Phi^+\rangle_m$ is

$$F_{\mathrm{seq}} = \frac{\rho_{00,00} + \rho_{11,11}}{2} + |\rho_{00,11}|,$$

where $\rho_{ij,kl} = \langle ij|\,\rho_{\mathrm{seq}}\,|kl\rangle$.

As shown in Sec. SVII.1, imperfect cooling can obscure the difference in sensitivity of the two protocols to common optical imperfections. To examine this difference, we assume ground-state motion of the encoded modes ($\bar{n}_x = 0$), neglect pulse noise ($\Gamma_{\mathrm{err}} = 0$) and consider perfectly indistinguishable photons in the two-photon protocol ($\mathcal{V} = 1$). Figures 4(a) and 4(b) of the Letter show the resulting motional Bell infidelities $1 - F_-$ and $1 - F_{\mathrm{seq}}$, respectively, as functions of the cooperativity $C$ and the axial Lamb–Dicke parameter $\eta_y$, at fixed escape efficiency $\chi = 0.85$.

We now return to the optical model that includes both excited hyperfine levels and assume thermal axial motion with mean occupation $\bar{n}_y = 0.10$. Varying $\eta_y$ changes the distribution of atom–cavity couplings sampled by the atom during reflection, without changing the parameters of the calibrated transverse sideband pulse in Table S1. The calculated infidelities therefore include both optical imperfections and coherent imperfections of the spin-to-motion transfer.

### SVII.4. Photon distinguishability and distance-dependent imperfections

With imperfect cooling and pulse noise, the singlet protocol reduces the infidelity by a much smaller fraction than it does for ground-state motion and noiseless pulses (Sec. SVII.1). The absolute difference between the two fidelities, however, changes little. It is this difference that sets the additional error the singlet protocol can tolerate before sequential reflection gives the higher fidelity. We first examine the sensitivity of the singlet protocol to photon distinguishability at fixed temporal acceptance. We then compare the two protocols as a function of node separation, accounting for transmission losses, motional dephasing during the heralding delay and false heralding events.

Using the cavity parameters marked in Fig. 4 of the Letter and including imperfect cooling ($\bar{n}_x = 0.02$) and pulse noise ($\Gamma_{\mathrm{err}} = 10\ \mathrm{s}^{-1}$) at each node, we obtain fidelities of $F_- = 0.98024$ and $F_{\mathrm{seq}} = 0.97756$ at unit photon visibility. Unlike sequential reflection, however, the singlet protocol relies on interference between two photons. For ideal local pairs, $F_- = (1 + \mathcal{V})/2$ (Sec. SVII.2), so a visibility deficit $1 - \mathcal{V}$ lowers the singlet fidelity by $(1 - \mathcal{V})/2$. If the fidelity decreases at the same rate for our imperfect pairs, a visibility deficit of $2[F_-(1) - F_{\mathrm{seq}}] \simeq 0.0054$ suffices to eliminate the advantage at unit visibility.

To examine this prediction for imperfect local pairs, we vary $\mathcal{V}$ independently of the temporal acceptance, which we keep fixed at $\eta_t = 0.50$ per photon [28, 29]. Evaluating the heralded state using Eq. (S35), we find that the fidelities coincide at $\mathcal{V} \simeq 0.9945$, in agreement with the above estimate [Fig. S5(a)]. At $\mathcal{V} = 0.99$, for example, the singlet fidelity decreases to $F_- = 0.97534$, falling below the unchanged sequential fidelity of $F_{\mathrm{seq}} = 0.97756$.

Even for perfectly indistinguishable photons, the fidelity advantage of the singlet protocol can be lost as the separation between the nodes increases. Although transmission losses alone reduce the heralding probability rather than the conditional fidelity, they increase the relative contribution of false heralds among accepted events, assuming a fixed probability of false heralding per attempt. The resulting reduction in fidelity is more pronounced for the protocol with the lower probability of genuine heralding. To quantify this effect, we first determine the distance dependence of the heralding probabilities of both protocols.

For an optical fiber of length $L$ km and attenuation coefficient $\alpha$ in dB/km, the photon transmission probability is

$$T(L) = 10^{-\alpha L/10}.$$

In the two-photon protocol, each photon travels half the distance between the nodes to the site of the BSM, whereas in sequential reflection a single photon travels the entire distance. The probability that both photons reach the BSM is therefore $T(L/2)^2 = T(L)$, equal to the transmission probability in sequential reflection.

In addition to transmission losses, we account for a combined collection and routing efficiency $\eta_c$ at each node. The heralding probabilities of both protocols therefore contain a factor $\eta_c^2$. The BSM, however, requires the detection of two photons, each with detection efficiency $\eta_d$ and temporal acceptance $\eta_t$, whereas sequential reflection requires only one photon detection and, in our model, no temporal filtering. The probabilities $p_-$ and $p_{\mathrm{seq}}$ derived in Secs. SVII.2 and SVII.3 already account for successful reflection at both nodes and the accepted photonic measurement outcomes. Including the additional optical efficiencies listed in Table S1, we obtain the probabilities of genuine heralding per attempt,

$$\begin{aligned} p_{\mathrm{sig}}^{(-)} &= \eta_c^2 \eta_d^2 \eta_t^2 T(L) p_-, \\ p_{\mathrm{sig}}^{(\mathrm{seq})} &= \eta_c^2 \eta_d T(L) p_{\mathrm{seq}}. \end{aligned} \tag{S39}$$

Taking the ratio of these probabilities,

$$\frac{p_{\mathrm{sig}}^{(-)}}{p_{\mathrm{sig}}^{(\mathrm{seq})}} = \eta_d \eta_t^2 \frac{p_-}{p_{\mathrm{seq}}},$$

we see that their relative magnitude is independent of the node separation. For the assumed detection efficiency and temporal acceptance, the additional photon detection and temporal filtering multiply the intrinsic probability ratio $p_-/p_{\mathrm{seq}}$ by $\eta_d \eta_t^2 = 0.175$. For an attempt rate $R_0$, the corresponding heralding rates are $R_0 p_{\mathrm{sig}}$, as shown in Fig. 4(c) of the Letter. To calculate the heralding rate of the two-photon protocol when both symmetric and antisymmetric Bell outcomes are accepted, we replace $p_-$ by $p_- + p_+$ in Eq. (S39).

To isolate the distance-dependent imperfections from those due to photon distinguishability, we set $\mathcal{V} = 1$ in both Figs. 4(d) and S5(b), accepting only the singlet outcome of the BSM. For Fig. 4(d) of the Letter, we use the heralded motional states obtained at the marked points of Figs. 4(a,b), with the optical parameters in Table S1, ground-state motion of the encoded modes ($\bar{n}_x = 0$) and no pulse noise ($\Gamma_{\mathrm{err}} = 0$). In Fig. S5(b), however, we additionally account for imperfect cooling ($\bar{n}_x = 0.02$) and pulse noise ($\Gamma_{\mathrm{err}} = 10\ \mathrm{s}^{-1}$) at each node, keeping the optical parameters and the calibrated sideband pulse unchanged.

In addition to reducing the heralding probability, increasing the node separation introduces a longer delay before successful entanglement generation can be confirmed. The oscillators must retain their coherence during this delay. For both protocols, we assume an effective heralding delay $\tau = L/v_f$, where $v_f = 2.0 \times 10^5$ km/s is the propagation speed of light in the optical fiber.

We model motional decoherence during this delay as pure dephasing, which leaves the populations of the two target components $|a\rangle$ and $|b\rangle$ unchanged while reducing their mutual coherence according to

$$\rho_{ab}(\tau) = \rho_{ab}(0)e^{-\tau/T_{2,m}},$$

where $(a, b) = (01, 10)$ for the singlet protocol and $(a, b) = (00, 11)$ for sequential reflection. Guided by measurements of local motional coherence [20], we assume the same effective pair coherence time $T_{2,m} = 0.10$ s for both protocols.

Motional dephasing reduces the fidelity even when entanglement generation is genuinely heralded. An accepted photonic measurement event, however, can also constitute a false herald. For such events, we model the motional state as maximally mixed within the two logical motional qubits, giving a fidelity of $1/4$ with either target Bell state. We denote by $F_{\mathrm{sig}}$ the fidelity conditioned on a genuine herald and by $F_{\mathrm{acc}}$ the fidelity conditioned on any accepted herald. With $\rho$ denoting the normalized motional state before dephasing and $p_{\mathrm{sig}}$ and $p_f$ the respective probabilities of genuine and false heralds per attempt, we obtain

$$\begin{aligned} F_{\mathrm{sig}} &= \tfrac{1}{2}(\rho_{aa} + \rho_{bb}) + |\rho_{ab}|e^{-\tau/T_{2,m}}, \\ F_{\mathrm{acc}} &= \frac{p_{\mathrm{sig}}F_{\mathrm{sig}} + p_f/4}{p_{\mathrm{sig}} + p_f}. \end{aligned} \tag{S40}$$

The additional reduction in fidelity due to false heralds is therefore

$$F_{\mathrm{sig}} - F_{\mathrm{acc}} = f_f(F_{\mathrm{sig}} - 1/4), \qquad f_f = \frac{p_f}{p_{\mathrm{sig}} + p_f},$$

where $f_f$ is the fraction of false heralds among all accepted events.

At a node separation of $100$ km, the singlet protocol retains a small fidelity advantage after accounting for motional dephasing during the heralding delay, with $F_{\mathrm{sig}} = 0.9778$ compared with $0.9751$ for sequential reflection [Fig. S5(b)]. The probability of genuine heralding, however, is much smaller for the singlet protocol. For the same false-herald probability $p_f = 10^{-6}$ per attempt, false heralds therefore account for $18.4\%$ of accepted events in the singlet protocol and only $0.975\%$ in sequential reflection. This difference reverses the fidelity advantage, with $F_{\mathrm{acc}} = 0.8438$ and $0.9681$, respectively. The singlet projection thus suppresses common optical errors, but imperfect photon overlap can offset this advantage. Even at unit visibility, the lower heralding probability of the singlet protocol makes it more sensitive to false heralds.

## SVIII. NUMERICAL METHODS AND CONVERGENCE

Here we provide the numerical details necessary to reproduce the results, including the evaluation of thermal and spectral averages, the truncation of the motional Hilbert spaces, and the calibration of the sideband pulse. We also examine the sensitivity of the results to these numerical choices, which is particularly important when evaluating the small disturbance of a stored motional qubit and resolving the nonmonotonic dependence of the transfer fidelity on the physical parameters. The convergence tests are performed at the design point and at selected points in the parameter scans, with the largest observed changes summarized in Table S3.

*Thermal averages of reflection amplitudes.*—To calculate the carrier Gram matrix in Eq. (S5), we integrate products of reflection amplitudes over the Gaussian distribution of the axial coordinate $Y$. For $\eta_y < 0.20$, we evaluate these integrals using 48-point Gauss–Hermite quadrature. At larger $\eta_y$, the axial position distribution extends closer to the nodes of the standing wave. The reflection amplitudes vary rapidly there, so we need finer spatial resolution in the integration. Introducing $\theta = \eta_y Y$, we note that the reflection amplitudes depend on $\theta$ only through $\cos^2\theta$ and are therefore periodic with period $\pi$. We can thus restrict the integration to a single period by replacing the Gaussian probability density $P_\theta(\theta)$, with variance $\eta_y^2(2\bar{n}_y + 1)$, by the wrapped Gaussian density

$$P_{\mathrm{w}}(\theta) = \sum_{k=-\infty}^{\infty} P_\theta(\theta + k\pi).$$

In the numerical calculation, we retain the terms with $k = -4, \ldots, 4$ and integrate over $[-\pi/2, \pi/2]$ using 160-point Gauss–Legendre quadrature. For the single-transition model used in Fig. S3, we evaluate all thermal averages using 96-point Gauss–Hermite quadrature.

*Storage and writing.*—To compare transverse and axial storage under identical confinement conditions in Fig. S1, we set $\omega_x = \omega_y$ and use an atomic mass $M_a = 171\,\mathrm{u}$. To construct the reflection operators of Sec. SII.1, we diagonalize the position operator of the stored mode in a basis of $20$ oscillator levels and evaluate the spatial dependence of the reflection amplitudes in its eigenbasis. For the unencoded mode, we evaluate the thermal position average using 48-point Gauss–Hermite quadrature. For the storage calculation at finite photon bandwidth in Sec. SIII.3, we retain $16$ oscillator levels of the stored mode and use quadratures with $32$ points for the position of the unencoded mode and $48$ points for the photon frequency. In both calculations, we evaluate the identity infidelity directly as the ratio $\mathcal{N}_{\mathrm{id}}/\mathcal{D}_{\mathrm{id}}$ in Eq. (S8). Since $\mathcal{N}_{\mathrm{id}}$ is expressed as a sum of nonnegative contributions, this formulation avoids the loss of numerical precision associated with subtracting a fidelity close to unity from one.

For the joint writing map of Sec. SII.3, we use 16 oscillator levels of the encoded mode and 48 Gauss–Hermite quadrature points for the position of the unencoded mode, with $\eta_y = 0.065$ at the design point as in Fig. 3 of the Letter. To check the consistency of the two numerical implementations, we neglect the transverse field variation, in which case the joint writing map reduces to the factorized map. The writing fidelities obtained from the two maps then agree to within $5 \times 10^{-13}$.

*Finite-bandwidth reflection.*—For the spectral averages in Eqs. (S19) and (S22), we use 80-point Gauss–Hermite quadrature. The photon bandwidths in Fig. S2 are $\sigma_f = 0.02$, $0.05$, $0.10$, $0.20$, $0.30$ and $0.50$ MHz, with the monochromatic results obtained directly at $\nu = 0$. Within the frozen-atom approximation, we perform the thermal average over the axial position using 48-point Gauss–Hermite quadrature. When accounting for axial motion during reflection, we represent the reflection operators in Eq. (S21) in a basis of 16 axial oscillator levels. We normalize the initial thermal populations within this basis and omit contributions from initial levels with populations below $10^{-13}$ in the thermal average of Eq. (S22).

Table S3. Numerical convergence and consistency tests at the design point and selected points in the parameter scans. We report the largest absolute changes in the indicated quantities, except for the stored motional qubit, for which we report relative changes in the infidelity. Unless otherwise specified, pairs of numbers denote the number of retained oscillator levels and quadrature points, respectively.

| Numerical test | Largest change |
| --- | --- |
| Factorized writing, $N = 8 \to 14$ | $\Delta\overline{\mathcal{F}}_{\mathrm{W}} = 2.1 \times 10^{-14}$ |
| Joint writing, $(10, 48) \to (24, 80)$ | $\Delta\overline{\mathcal{F}}_{\mathrm{W}} < 5 \times 10^{-15}$ |
| Confinement scan: basis truncation at scan corners, $N = 10 \to 14$ | $\Delta\mathcal{F}_{\mathrm{pm}} = 8.4 \times 10^{-15}$ |
| Axial position quadrature: Gauss–Hermite $48 \to 80$; wrapped Gaussian $160 \to 320$ | $\Delta G_{ij} = 6.5 \times 10^{-15}$, $\Delta\mathcal{F}_{\mathrm{pm}} = 4.5 \times 10^{-16}$ (wrapped) |
| Pulse calibration at scan corners, $15 \times 17 \to 29 \times 33$ | $\Delta\mathcal{F}_{\mathrm{pm}} = 6.0 \times 10^{-5}$, $\Delta t_{\mathrm{sb}} = 0.014\ \mu\mathrm{s}$ |
| Finite-bandwidth reflection: static (position, frequency) $(48, 80) \to (80, 160)$; dynamical (levels, frequency) $(16, 80) \to (24, 160)$ | $\Delta G_{ij} = 2.4 \times 10^{-15}$ (static), $6.7 \times 10^{-16}$ (dynamical) |
| Stored motional qubit, $(N, \mathrm{order}) = (20, 48) \to (32, 80)$ | Relative change in $1 - \mathcal{F}_{\mathrm{id}}$: $1.5 \times 10^{-8}$ ($x$), $1.3 \times 10^{-11}$ ($y$) |
| Remote motional states: logical blocks versus full density matrices | $1.0 \times 10^{-15}$ in fidelity or probability |

*Spin-to-motion transfer.*—To construct the transfer map in Eq. (S13), we truncate the motional Hilbert space to $N = 10$ oscillator levels. We include all retained motional levels in the output trace, so that population outside the logical subspace contributes to the transfer infidelity. To represent the initial thermal state of mean occupation $\bar{n}$, we normalize the populations proportional to $[\bar{n}/(1 + \bar{n})]^n$ over $0 \leq n < N$. We construct the operator $e^{i\eta_{\mathrm{dr}} X}$ entering Eq. (S27) in the eigenbasis of the truncated position operator $X$. Diagonalizing the resulting spin–motion Hamiltonian $H_{\mathrm{sb}}$ then gives the pulse propagator $U(t) = e^{-iH_{\mathrm{sb}}t/\hbar}$.

*Pulse calibration.*—For each relative drive strength $u = \Omega/\omega_x$, we optimize the detuning $\Delta_L$ and pulse duration $t$ by maximizing the transfer fidelity $\overline{\mathcal{F}}_{\mathrm{sb}}^{(0)}$ defined in Eq. (S30). The initial search uses a uniform grid of 15 detunings satisfying $|\Delta_L/\omega_x + 1| \leq \max(0.0005, 0.55u^2)$ and 17 pulse durations between $0.90t_\pi^{(0)}$ and $1.10t_\pi^{(0)}$. We then perform four successive refinements, each using a $7 \times 7$ grid centered at the maximum found in the preceding iteration and with one third of the preceding grid spacing along each axis.

For Figs. S4(c,d), we sample 161 logarithmically spaced trap frequencies $\omega_x/(2\pi)$ between 50 and 500 kHz and 141 logarithmically spaced pulse-error rates $\Gamma_{\mathrm{err}}$ between 1 and $100\ \mathrm{s}^{-1}$. The numerical results are plotted without smoothing. The markers indicate the design point, for which we calculate the fidelity and calibrated pulse duration separately at $\omega_x/(2\pi) = 100$ kHz and $\Gamma_{\mathrm{err}} = 10\ \mathrm{s}^{-1}$.

To examine whether the alternating bands of high and low infidelities in Fig. S4(c) originate from the finite resolution of the pulse calibration, we refine the initial detuning–duration grid from $15 \times 17$ to $29 \times 33$. We repeat the calibration at the sampled point nearest the design point and at three pairs of neighboring points near trap frequencies of 70, 140 and 280 kHz. The refinement preserves the ordering of the infidelities within each pair, with differences between neighboring points ranging from 0.0045 to 0.0060. The largest changes upon refinement are $5.7 \times 10^{-5}$ in fidelity and $0.023\ \mu\mathrm{s}$ in pulse duration. Since the changes in fidelity are approximately two orders of magnitude smaller than the differences between neighboring bands, these tests support the numerical stability of the observed nonmonotonic dependence.

*Remote motional states.*—Since the target Bell states lie entirely within the logical subspaces of the two oscillators, their overlaps with the heralded states depend only on the corresponding blocks of the motional density matrices. We nevertheless retain all motional levels when calculating the heralding probabilities, so that population outside the logical subspaces contributes to the conditional infidelities. As a consistency check, we repeat the calculations using the full motional density matrices and find agreement within $10^{-15}$ in both the fidelities and the heralding probabilities (Table S3).

---

[*] piotr@cft.edu.pl
[†] bruno@lens.unifi.it
[‡] stephan.welte@pi5.uni-stuttgart.de
[§] filip@optics.upol.cz
[¶] emanuele.distante@unifi.it